\documentclass[twocolumn,twocolappendix,dvipsnames]{aastex701}
\usepackage{xspace}  

\usepackage[dvipsnames]{xcolor}
\usepackage{textgreek}
\usepackage{amsmath}
\usepackage{enumitem}
\usepackage{graphicx}

\newcommand\ngrom{{Roman}\xspace} 
\newcommand\euclid{{Euclid}\xspace}

\newcommand\sqdeg{\ensuremath{\,\mathrm{deg}^2}\xspace}
\newcommand\Mpc{\,\mathrm{Mpc}}

\newcommand\neff{\ensuremath{n_{\mathrm {eff}}}}
\newcommand\EL{\ensuremath{\mathrm{EL}}}
\newcommand\texp{\ensuremath{t_{\rm exp}}}
\newcommand{\Nexp}{\ensuremath{N_{\mathrm{exp}}}}
\newcommand{\SNR}{\ensuremath{\mathrm{SNR}}\xspace}
\newcommand{\css}{\ensuremath{C^{\mathrm{ss}}(\ell)}}
\newcommand{\cgs}{\ensuremath{C^{\mathrm{gs}}(\ell)}}
\newcommand{\cgg}{\ensuremath{C^{\mathrm{gg}}(\ell)}}
\newcommand\lcdm{{\scalebox{0.75}{\textLambda}\sc cdm}\xspace}
\newcommand\rhalf{r_{\rm 1/2}}

\newcommand{\ppar}[1]{\vskip 0.1in\noindent{\bfseries{\slshape #1.}}}

\defcitealias{rotac2025}{ROTAC25}
\defcitealias{NWNH}{NWNH}

\begin{document}

\title{The High-Latitude Wide-Area Imaging Survey of the Nancy Grace Roman Space Telescope}

\author[orcid=0000-0003-3312-909X, gname=Dhayaa, sname=Anbajagane]{Dhayaa Anbajagane}
\affiliation{Kavli Institute for Particle Astrophysics \& Cosmology, P. O. Box 2450, Stanford University, Stanford, CA 94305, USA}
\email{dhayaacosmo@gmail.com}

\author[orcid=0000-0001-8085-5890, gname=Brett, sname=Andrews]{Brett H.~Andrews}
\affiliation{Department of Physics and Astronomy, University of Pittsburgh, Pittsburgh, PA 15260, USA}
\affiliation{Pittsburgh Particle Physics, Astrophysics, and Cosmology Center (PITT PACC), University of Pittsburgh, Pittsburgh, PA 15260, USA}
\email{andrewsb@pitt.edu}

\author[0000-0002-9921-9218, gname=Micaela, sname=Bagley]{Micaela B. Bagley}
\affiliation{Southeastern Universities Research Association, Washington, DC 20005, USA}
\affiliation{NASA Goddard Space Flight Center, 8800 Greenbelt Rd, Greenbelt, MD 20771, USA}
\affiliation{Department of Astronomy, The University of Texas at Austin, Austin, TX 78712, USA}
\email{micaela.b.bagley@nasa.gov}

\author[orcid=0000-0001-8156-0429, gname=Keith, sname=Bechtol]{Keith Bechtol}
\affiliation{Department of Physics, University of Wisconsin-Madison, 1150 University Avenue, Madison, WI 53706, USA}
\email{kbechtol@wisc.edu}

\author[orcid=0000-0001-8821-5927, gname=Susan, sname=Benecchi]{Susan D. Benecchi}
\affiliation{Planetary Science Institute, 1700 East Fort Lowell, Suite 106, Tucson, AZ 85719, USA}
\email{susank@psi.edu}

\author[orcid=0009-0004-4113-9938,gname=Federico, sname=Berlfein]{Federico Berlfein}
\affiliation{McWilliams Center for Cosmology and Astrophysics, Department of Physics, Carnegie Mellon University, Pittsburgh, PA 15213, USA}
\email{fberlfei@andrew.cmu.edu}

\author[0000-0003-1641-6222]{Michael R.~Blanton}
\email{mblanton@carnegiescience.edu}
\affiliation{
The Observatories of the Carnegie Institution for Science, 813 Santa Barbara Street, \\
Pasadena, CA, 91101, USA}
\affiliation{Center for Cosmology and Particle Physics,
Department of Physics,
New York University, \\
726 Broadway Rm. 1005,
New York, NY 10003, USA}

\author[0000-0002-4687-4657,gname=Jonathan, sname=Blazek]{Jonathan Blazek} 
\affiliation{Department of Physics, Northeastern University, Boston, MA 02215, USA}
\email{j.blazek@northeastern.edu}

\author[orcid=0009-0006-1916-8550,gname=Haley, sname=Bowden]{Haley Bowden} 
\affiliation{Department of Astronomy, University of Arizona, Tucson, AZ 85721, USA}
\email{hbowden@arizona.edu}

\author[orcid=0000-0002-1699-6944, gname=Kaili, sname=Cao]{Kaili Cao}
\affiliation{Center for Cosmology and AstroParticle Physics, The Ohio State University, 191 W. Woodruff Ave., Columbus, OH 43210}
\affiliation{Department of Physics, The Ohio State University, 191 W. Woodruff Ave., Columbus, OH 43210}
\email{cao.1191@osu.edu}

\author[orcid=0000-0002-7887-0896, gname=Chihway, sname=Chang]{Chihway Chang}
\affiliation{Department of Astronomy and Astrophysics, University of Chicago, Chicago, IL 60637, USA}
\affiliation{Kavli Institute for Cosmological Physics, University of Chicago, Chicago, IL 60637, USA}
\affiliation{NSF-Simons AI Institute for the Sky (SkAI), 172 E. Chestnut St., Chicago, IL 60611, USA}
\email{chihway@uchicago.edu}

\author[orcid=0009-0001-6556-7329, gname=Navin, sname=Chaurasiya]{Navin Chaurasiya}
\affiliation{Department of Physics, Duke University, Durham, NC 27708, USA}
\email{navin.chaurasiya@duke.edu}

\author[orcid=0000-0002-3839-0230, gname=Kai-Feng, sname=Chen]{Kai-Feng Chen}
\affiliation{Kavli Institute for Cosmological Physics, University of Chicago, Chicago, IL 60637, USA}
\email{kfchen@uchicago.edu}

\author[orcid=0000-0002-5636-233X, gname=Ami, sname=Choi]{Ami Choi}
\affiliation{NASA Goddard Space Flight Center, 8800 Greenbelt Rd, Greenbelt, MD 20771 USA}
\email{ami.choi@nasa.gov}

\author[orcid=0000-0003-2177-9407,gname=Nihar, sname=Dalal]{Nihar Dalal}
\affiliation{Center for Cosmology and AstroParticle Physics, The Ohio State University, 191 W. Woodruff Ave., Columbus, OH 43210}
\affiliation{Department of Physics, The Ohio State University, 191 W. Woodruff Ave., Columbus, OH 43210}
\email{dalal.64@osu.edu}

\author[orcid=0000-0003-3242-7052, gname=Gisella, sname=De Rosa]{Gisella De Rosa}
\affiliation{Space Telescope Science Institute, Baltimore, MD 21210, USA}
\email{gderosa@stsci.edu}

\author[orcid=0000-0001-7432-2932, gname=Olivier, sname=Dore]{Olivier Dor\'{e}}
\affiliation{Jet Propulsion Laboratory, California Institute of Technology, 4800 Oak Grove Drive, Pasadena, CA 91109, USA}
\affiliation{California Institute of Technology, 1200 E. California Blvd., Pasdena, CA 91125, USA}
\email{olivier.p.dore@jpl.nasa.gov}

\author[orcid=0000-0001-7531-9815, gname=Meredith, sname=Durbin]{Meredith Durbin}
\affiliation{Department of Astronomy, University of Washington, Box 351580, Seattle, WA 98195-1580, USA}
\email{mdurbin@uw.edu}

\author[orcid=0000-0002-1894-3301, gname=Tim, sname=Eifler]{Tim Eifler}
\affiliation{Department of Astronomy, University of Arizona, Tucson, AZ 85721, USA}
\affiliation{Department of Physics, University of Arizona, Tucson, AZ 85721, USA}
\email{timeifler@arizona.edu}

\author[orcid=0000-0002-0334-6950, gname=Yuedong, sname=Fang]{Yuedong Fang}
\affiliation{Department of Physics, Duke University, Durham, NC 27708, USA}
\email{yuedong.fang@duke.edu}

\author[orcid=0009-0006-0591-0080,gname=Michael, sname=Gabe]{Michael Gabe}
\affiliation{Center for Cosmology and AstroParticle Physics, The Ohio State University, 191 W. Woodruff Ave., Columbus, OH 43210}
\affiliation{Department of Physics, The Ohio State University, 191 W. Woodruff Ave., Columbus, OH 43210}
\email{gabe.7@osu.edu}

\author[orcid=0000-0002-3800-5662,gname=Rafael C. H., sname=Gomes]{Rafael C. H. Gomes}
\affiliation{Department of Physics and Astronomy, University of Pennsylvania, Philadelphia, PA 19104}
\email{rchgomes@sas.upenn.edu}

\author[orcid=0000-0002-5068-7918, gname=Axel, sname=Guinot]{Axel Guinot}
\affiliation{McWilliams Center for Cosmology and Astrophysics, Department of Physics, Carnegie Mellon University, Pittsburgh, PA 15213, USA}
\email{aguinot@andrew.cmu.edu}

\author[orcid=0009-0000-7581-9916,gname=Anthony, sname=Harbo Torres]{Anthony Harbo Torres}
\affiliation{Center for Cosmology and AstroParticle Physics, The Ohio State University, 191 W. Woodruff Ave., Columbus, OH 43210}
\affiliation{Department of Physics, The Ohio State University, 191 W. Woodruff Ave., Columbus, OH 43210}
\email{harbotorres.1@osu.edu}

\author[orcid=0000-0003-1468-9526,gname=Ryan, sname=Hickox]{Ryan C.\ Hickox}
\affiliation{Department of Physics and Astronomy, Dartmouth College, 6127 Wilder Laboratory, Hanover, NH 03755, USA}
\email{ryan.c.hickox@dartmouth.edu}

\author[orcid=0000-0002-2951-4932,gname=Christopher,sname=Hirata]{Christopher M. Hirata}
\affiliation{Center for Cosmology and AstroParticle Physics, The Ohio State University, 191 W. Woodruff Ave., Columbus, OH 43210}
\affiliation{Department of Physics, The Ohio State University, 191 W. Woodruff Ave., Columbus, OH 43210}
\affiliation{Department of Astronomy, The Ohio State University, 140 W. 18th Ave., Columbus, OH 43210}\email{hirata.10@osu.edu}

\author[orcid=0000-0002-4982-0208, gname=Yu-Hsiu, sname=Huang]{Yu-Hsiu Huang}
\affiliation{Department of Astronomy, University of Arizona, Tucson, AZ 85721, USA}
\email{yhhuang@arizona.edu}

\author[orcid=0000-0002-2550-5545, gname=Kim, sname=HyeongHan]{Kim HyeongHan} 
\affiliation{Department of Physics, Duke University, Durham, NC 27708, USA}
\email{hyeonghan.kim@duke.edu}

\author[orcid=0000-0002-4179-5175,gname=Mike, sname=Jarvis]{Mike Jarvis}
\affiliation{Department of Physics and Astronomy, University of Pennsylvania, Philadelphia, PA 19104}
\email{mjarvis@physics.upenn.edu}

\author[orcid=0000-0001-8783-6529,gname=Arun,sname=Kannawadi]{Arun Kannawadi}
\affiliation{Department of Physics, Duke University, Durham, NC 27708, USA}
\email{arun.kannawadi@duke.edu}

\author[orcid=0000-0001-8356-2014,gname=Elisabeth,sname=Krause]{Elisabeth Krause}
\affiliation{Department of Astronomy, University of Arizona, Tucson, AZ 85721, USA}
\affiliation{Department of Physics, University of Arizona, Tucson, AZ 85721, USA}
\email{krausee@arizona.edu}

\author[orcid=0000-0002-5861-7236, gname=Jeffrey, sname=Kruk]{Jeffrey W. Kruk}
\affiliation{NASA Goddard Space Flight Center, 8800 Greenbelt Rd, Greenbelt, MD 20771 USA}
\email{jeffrey.w.kruk@nasa.gov}

\author[orcid=0009-0003-3993-8338, gname=Charles-Philippe, sname=Lajoie]{Charles-Philippe Lajoie}
\affiliation{Space Telescope Science Institute, Baltimore, MD 21210, USA}
\email{lajoie@stsci.edu}

\author[orcid=0000-0002-6111-6061, gname=Katherine, sname=Laliotis]{Katherine Laliotis}
\affiliation{Center for Cosmology and AstroParticle Physics, The Ohio State University, 191 W. Woodruff Ave., Columbus, OH 43210}
\affiliation{Department of Physics, The Ohio State University, 191 W. Woodruff Ave., Columbus, OH 43210}
\email{laliotis.2@osu.edu}

\author[orcid=0000-0002-3881-7724,gname=Anja, sname=von der Linden]{Anja von der Linden}
\affiliation{Department of Physics and Astronomy, Stony Brook University, Stony Brook, NY 11794, USA}
\email{anja.vonderlinden@stonybrook.edu}

\author[orcid=0009-0002-7190-9775, gname=Emily, sname=Macbeth]{Emily Macbeth}
\affiliation{Department of Astronomy, University of Arizona, Tucson, AZ 85721, USA}
\email{macbeth@arizona.edu}

\author[orcid=0000-0003-2271-1527, gname=Rachel, sname=Mandelbaum]{Rachel Mandelbaum}
\affiliation{McWilliams Center for Cosmology and Astrophysics, Department of Physics, Carnegie Mellon University, Pittsburgh, PA 15213, USA}
\email{rmandelb@andrew.cmu.edu}

\author[orcid=0000-0001-6764-073X, gname=Katarina, sname=Markovic]{Katarina Markovi\v{c}}
\affiliation{Jet Propulsion Laboratory, California Institute of Technology, 4800 Oak Grove Drive, Pasadena, CA 91109, USA}
\email{katarina.markovic@jpl.nasa.gov}

\author[orcid=0000-0001-5382-6138, gname=Daniel, sname=Masters]{Daniel C.~Masters}
\affiliation{IPAC, California Insitute of Technology, 770 S. Wilson Ave, Pasadena, CA 91125, USA}
\email{dmasters@ipac.caltech.edu}

\author[orcid=0000-0003-3519-4004]{Sidney Mau}
\affiliation{Department of Physics, Duke University, Durham, NC 27708, USA}
\email{sidney.mau@duke.edu}

\author[gname=Julie, sname=McEnery]{Julie E. McEnery}
\affiliation{NASA Goddard Space Flight Center, 8800 Greenbelt Rd, Greenbelt, MD 20771 USA}
\email{julie.e.mcenery@nasa.gov}

\author[orcid=0009-0005-6830-4072]{Clare Meehan}
\affiliation{Department of Physics, Duke University, Durham, NC 27708, USA}
\email{clare.meehan@duke.edu}

\author[orcid=0000-0003-4776-0333, gname=Vivian, sname=Miranda]{Vivian Miranda}
\affiliation{C.N. Yang Institute for Theoretical Physics, Stony Brook University, Stony Brook, NY 11794, USA}
\email{vivian.miranda@stonybrook.edu}

\author[orcid=0000-0001-7964-9766, gname=Hironao, sname=Miyatake]{Hironao Miyatake}
\affiliation{Kobayashi-Maskawa Institute for the Origin of Particles and the Universe (KMI), Nagoya University, Furo-cho, Chikusa-ku, Nagoya, Aichi 464-8602, Japan}
\affiliation{Institute for Advanced Research, Nagoya University, Furo-cho, Chikusa-ku, Nagoya, Aichi 464-8601, Japan}
\affiliation{Kavli IPMU (WPI), UTIAS, The University of Tokyo, 5-1-5 Kashiwanoha, Kashiwa, Chiba 277-8583, Japan}

\email{hironao.miyatake@nagoya-u.jp}

\author[orcid=0009-0006-9202-2734, gname=Elise, sname=Moore]
{Elise Moore}
\affiliation{Center for Cosmology and AstroParticle Physics, The Ohio State University, 191 W. Woodruff Ave., Columbus, OH 43210}
\affiliation{Department of Physics, The Ohio State University, 191 W. Woodruff Ave., Columbus, OH 43210}
\affiliation{Department of Astronomy, The Ohio State University, 140 W. 18th Ave., Columbus, OH 43210}\email{moore.5248@osu.edu}

\author[orcid=0000-0002-7805-2500, gname=Charlie, sname=Mpetha]{Charlie T. Mpetha}
\affiliation{NASA Goddard Space Flight Center, 8800 Greenbelt Rd, Greenbelt, MD 20771 USA}
\email{charlie.mpetha@nasa.gov}

\author[orcid=0000-0001-8684-2222, gname=Jeffrey, sname=Newman]{Jeffrey A.~Newman}
\affiliation{Department of Physics and Astronomy, University of Pittsburgh, Pittsburgh, PA 15260, USA}
\affiliation{Pittsburgh Particle Physics, Astrophysics, and Cosmology Center (PITT PACC), University of Pittsburgh, Pittsburgh, PA 15260, USA}
\email{janewman@pitt.edu}

\author[orcid=0000-0002-2885-8602]{Nikhil Padmanabhan}
\affiliation{Dept. of Physics, Yale University, New Haven, CT 06511, USA}
\email{nikhil.padmanabhan@yale.edu}

\author[0000-0002-7517-9223]{Jennie Paine}
\affiliation{Center for Space Sciences and Technology, University of Maryland, Baltimore County, Baltimore, MD 21250, USA}
\affiliation{NASA Goddard Space Flight Center, 8800 Greenbelt Rd, Greenbelt, MD 20771 USA}
\affiliation{Center for Research and Exploration in Space Science and Technology, NASA/GSFC, Greenbelt, MD 20771, USA}
\email{jennie.paine@umbc.edu}

\author[0000-0003-4797-5262]{Rosemary~E. Pike} 
\affiliation{Center for Astrophysics | Harvard \& Smithsonian; 60 Garden Street, Cambridge, MA, 02138, USA}
\email{rosemary.pike@cfa.harvard.edu}

\author[orcid=0000-0002-1667-6019, gname=Joao, sname=Reboucas]{João Rebouças}
\affiliation{Department of Astronomy, University of Arizona, Tucson, AZ 85721, USA}
\email{joaoreboucas1@arizona.edu}

\author[orcid=0000-0002-4271-0364, gname=Brant, sname=Robertson]{Brant Robertson}
\affiliation{Department of Astronomy and Astrophysics, University of California, Santa Cruz, 1156 High St., Santa Cruz, CA 95060, USA}
\affiliation{Institute of Astronomy, University of Cambridge, Madingley Road, Cambridge CB3 0HA, UK}
\email{brant@ucsc.edu}

\author[orcid=0000-0003-3714-2574, gname=Pranjal, sname=R. S.]{R.S. Pranjal}
\affiliation{Jet Propulsion Laboratory, California Institute of Technology, 4800 Oak Grove Drive, Pasadena, CA 91109, USA}
\email{prasingh@jpl.nasa.gov}

\author[orcid=0000-0003-1420-527X, gname=Andr\'{e}s, sname=Salcedo]{Andr\'{e}s N. Salcedo}
\affiliation{Department of Astronomy, University of Arizona, Tucson, AZ 85721, USA}
\affiliation{Department of Physics, University of Arizona, Tucson, AZ 85721, USA}
\email{ansalcedo@arizona.edu}

\author[0000-0001-9897-576X, gname='Yoquelbin ', sname='Salcedo Hernandez']{Yoquelbin~Salcedo Hernandez}
\affiliation{Department of Physics and Astronomy, University of Pittsburgh, Pittsburgh, PA 15260, USA}
\affiliation{Pittsburgh Particle Physics, Astrophysics, and Cosmology Center (PITT PACC), University of Pittsburgh, Pittsburgh, PA 15260, USA}
\email{yos47@pitt.edu}

\author[orcid=0000-0003-3136-9532, gname=Javier, sname=S\'{a}nchez]{Javier S\'{a}nchez}
\affiliation{Space Telescope Science Institute, Baltimore, MD 21210, USA}
\email{jsanchez@stsci.edu}

\author[orcid=0000-0003-3939-3297, gname=Robyn, sname=Sanderson]{Robyn E. Sanderson}
\affiliation{Department of Physics and Astronomy, University of Pennsylvania, Philadelphia, PA 19104}
\email{robynes@sas.upenn.edu}

\author[orcid=0000-0001-7301-6415, gname=Nikolina, sname=\v{S}ar\v{c}evi\'{c}]{Nikolina \v{S}ar\v{c}evi\'{c}}
\affiliation{Department of Physics, Duke University, Durham, NC 27708, USA}
\email{nikolina.sarcevic@gmail.com}

\author[0000-0002-0364-1159]{Zahra Sattari}
\affiliation{IPAC, California Insitute of Technology, 770 S. Wilson Ave, Pasadena, CA 91125, USA}
\email{zsattari@ipac.caltech.edu}

\author[0000-0002-3569-7421]{Edward F. Schlafly}
\affiliation{Space Telescope Science Institute, Baltimore, MD 21210, USA}
\email{eschlafly@stsci.edu}

\author[orcid=0000-0002-6389-5409, gname=Tae-hyeon, sname=Shin]{Tae-hyeon Shin}
\affiliation{McWilliams Center for Cosmology and Astrophysics, Department of Physics, Carnegie Mellon University, Pittsburgh, PA 15213, USA}
\email{taehyeos@andrew.cmu.edu}

\author[orcid=0000-0001-8450-7885, gname=Diana, sname=Scognamiglio]{Diana Scognamiglio}
\affiliation{Department of Physics, Duke University, Durham, NC 27708, USA}
\email{dia.scognamiglio@gmail.com}

\author[orcid=0000-0002-9387-1117]{Diogo H. F. de Souza}
\affiliation{Jet Propulsion Laboratory, California Institute of Technology, 4800 Oak Grove Drive, Pasadena, CA 91109, USA}
\email{Diogo.Henrique.Francis.de.Souza@jpl.nasa.gov}

\author[orcid=0000-0002-5279-0230,gname=Raul, sname=Teixeira]{Raul  Teixeira} 
\affiliation{Department of Physics, Duke University, Durham, NC 27708, USA}
\email{raul.teixeira@duke.edu}

\author[0000-0002-4537-6218, gname=Ismael, sname=Tereno]{Ismael Tereno}
\affiliation{Instituto de Astrof\'isica e Ci\^encias do Espa\c{c}o, Faculdade de Ci\^encias,
Universidade de Lisboa, Tapada da Ajuda, PT-1349-018 Lisboa, Portugal}
\affiliation{Departamento de F\'isica, Faculdade de Ci\^encias, Universidade de Lisboa, Edif\'icio C8, Campo Grande, PT1749-016 Lisboa, Portugal}
\email{iatereno@ciencias.ulisboa.pt}

\author[0000-0001-7928-1973,gname=Adrien, sname=Thob]{Adrien C.R. Thob} 
\affiliation{Department of Physics and Astronomy, University of Pennsylvania, Philadelphia, PA 19104}
\email{athob@sas.upenn.edu}

\author[orcid=0000-0001-7836-2261, gname=Chun-Hao, sname=To]{Chun-Hao To}
\affiliation{Department of Astronomy and Astrophysics, University of Chicago, Chicago, IL 60637, USA}
\affiliation{Kavli Institute for Cosmological Physics, University of Chicago, Chicago, IL 60637, USA}
\affiliation{NSF-Simons AI Institute for the Sky (SkAI), 172 E. Chestnut St., Chicago, IL 60611, USA}
\email{chto@uchicago.edu}
\author[orcid=0000-0002-5622-5212,gname=Michael, sname=Troxel]{M.~A.~Troxel} 
\affiliation{Department of Physics, Duke University, Durham, NC 27708, USA}
\email{michael.troxel@duke.edu}

\author[orcid=0000-0002-3949-3063, gname=Matthijs, sname=van der Wild]{Matthijs van der Wild}
\affiliation{Department of Physics, Duke University, Durham, NC 27708, USA}
\email{matthijs@vanderwild.com}

\author[0000-0003-2229-011X]{Risa H. Wechsler}
\affiliation{Kavli Institute for Particle Astrophysics \& Cosmology, P. O. Box 2450, Stanford University, Stanford, CA 94305, USA}
\affiliation{Department of Physics, Stanford University, 382 Via Pueblo Mall, Stanford, CA 94305, USA}
\affiliation{SLAC National Accelerator Laboratory, Menlo Park, CA 94025, USA}
\email{rwechsler@stanford.edu}
\author[orcid=0000-0001-7775-7261,gname=David, sname=Weinberg]{David H. Weinberg} 
\affiliation{Department of Astronomy, The Ohio State University, 140 W. 18th Ave., Columbus, OH 43210}
\affiliation{Center for Cosmology and AstroParticle Physics, The Ohio State University, 191 W. Woodruff Ave., Columbus, OH 43210}
\email{weinberg.21@osu.edu}

\author[orcid=0000-0002-5087-8183, gname=Brenna, sname=Wells]{Brenna Wells}
\affiliation{Department of Physics, Duke University, Durham, NC 27708, USA}
\email{brenna.wells@duke.edu}

\author[0000-0002-7502-0597,gname=Benjamin, sname=Williams]{Benjamin F. Williams} 
\affiliation{Department of Astronomy, University of Washington, Box 351580, Seattle, WA 98195-1580, USA}
\email{ben@astro.washington.edu}

\author[0000-0003-0871-8941,gname=Jiachuan, sname=Xu]{Jiachuan Xu} 
\affiliation{Department of Physics, Northeastern University, Boston, MA 02215, USA}
\email{jiac.xu@northeastern.edu}

\author[orcid=0000-0003-1585-997X,gname=Masaya, sname=Yamamoto]{Masaya Yamamoto} 
\affiliation{Department of Astrophysical Sciences, Princeton University, Peyton Hall, Princeton, NJ 08544, USA}
\email{masaya.yamamoto@princeton.edu}

\author[orcid=0009-0006-5604-9980, gname=Boyan, sname=Yin]{Boyan Yin}
\affiliation{Department of Physics, Duke University, Durham, NC 27708, USA}
\email{boyan.yin@duke.edu}

\author[0000-0003-3466-035X, gname=L. Y. Aaron, sname=Yung]{{L. Y. Aaron} {Yung}}
\affiliation{Space Telescope Science Institute, 3700 San Martin Drive, Baltimore, MD 21218, USA}
\affiliation{Institute of Astronomy and Department of Physics, National Tsing Hua University, Hsinchu 30013, Taiwan}
\email{l.y.aaronyung@gmail.com}

\author[orcid=0009-0000-3461-4041, gname=Junzhou, sname=Zhang]{Junzhou Zhang}
\affiliation{Department of Physics, University of Chicago, Chicago, IL 60637, USA}
\email{junzhou@uchicago.edu}

\author[orcid=0000-0002-5596-198X, gname=Tianqing, sname=Zhang]{Tianqing Zhang}
\affiliation{Pittsburgh Particle Physics, Astrophysics, and Cosmology Center (PITT PACC), University of Pittsburgh, Pittsburgh, PA 15260, USA}
\email{tq.zhang@pitt.edu}
\author[orcid=0009-0006-4143-1159, gname=Yifan Megan, sname=Zhao]{Yifan Megan Zhao}
\affiliation{Department of Physics and Astronomy, University of Pennsylvania, Philadelphia, PA 19104}
\email{zhaoyif@sas.upenn.edu}

\author[orcid=0009-0006-1726-0150, gname=Yufei, sname=Zhen]{Yufei Zhen}
\affiliation{Data Science Institute, University of Chicago, Chicago, IL 60615, USA}
\email{yzhen27@uchicago.edu}

\collaboration{all}{The Roman High Latitude Imaging Survey Cosmology Project Infrastructure Team}

\correspondingauthor{weinberg.21@osu.edu, hirata.10@osu.edu}



\begin{abstract}
During its five-year prime mission, the Nancy Grace Roman Space Telescope (\ngrom) will devote 520 days to a high-latitude wide-area survey, with applications that include cosmology, galaxy and quasar evolution, the structure and stellar populations of the Milky Way and nearby galaxies, and bodies in the outer solar system. 
We describe the imaging component of this survey (HLIS, for high-latitude imaging survey), discussing the motivating factors for the design, the adopted footprint and exposure times, and forecasts of the survey performance. 
The full survey comprises a medium tier of 2283 \sqdeg, imaged in Y106, J129, and H158 and also observed with slitless spectroscopy, a wide tier of an additional 2199 \sqdeg imaged in H158 only, and a deep calibration tier of two 9.6 \sqdeg fields imaged in seven filters and slitless spectroscopy with exposure times $\approx 8\times$ those of the medium tier.
A 5\sqdeg subset of the deep tier will be imaged in YJH with $\approx 21\times$ the exposure time of the medium tier. Calibrated images and catalogs derived from those images will be released within a few days of observations by the Science Operations Center at the Space Telescope Science Institute.  The HLIS Project Infrastructure Team (PIT) is developing advanced tools for image combination and measurement that can meet the stringent demands of weak lensing cosmology in a survey of unprecedented data volume and statistical power. PIT data products will be made public after processing and validation.
\end{abstract}



\section{Introduction} \label{sec:intro}

The 300-Megapixel camera and wide-field optical design of the Nancy Grace Roman Space Telescope enable astronomical surveys of unprecedented precision and scope, taking full advantage of the near-IR sensitivity of H4RG-10 detectors \citep{Mosby2025} and the superb image quality afforded by a space-based, 2.4-meter primary mirror.
During its 5-year prime mission, \ngrom will devote about 75\% of its observing time to three Core Community Surveys (CCS): the Galactic Bulge Time Domain Survey (GBTDS), the High Latitude Time Domain Survey (HLTDS), and the High Latitude Wide Area Survey (HLWAS). 
The Roman Time Allocation Committee report \citepalias{rotac2025} provides a description of all three core community surveys and an overview of the \ngrom observing program.  The HLWAS includes multi-band imaging, with weak lensing cosmology as the most demanding science driver, and grism spectroscopy, with an emission-line galaxy redshift survey as the primary science driver.  

This paper describes the imaging component of the HLWAS, which for brevity we refer to as the High-Latitude Imaging Survey (HLIS).  Relative to the \citetalias{rotac2025} report, we provide greater technical detail about the survey design and expected performance, and we focus our attention on the approved final design of the HLIS.  Many aspects of the survey footprint, observing strategy, and data products are documented on the Roman User Documentation page\footnote{\url{https://roman-docs.stsci.edu/}} maintained by the Science Operations Center (SOC) at the Space Telescope Science Institute.  That documentation will evolve as the Roman observing program progresses; this paper provides a snapshot of the detailed HLIS plan at the commencement of Roman science operations.  \cite{Wang2022} provide a recent overview of the galaxy redshift survey component of the HLWAS, and \cite{Kessler2025} provide a summary and cosmological performance forecast of the ROTAC-approved version of the HLTDS.  

\begin{figure*}
\plotone{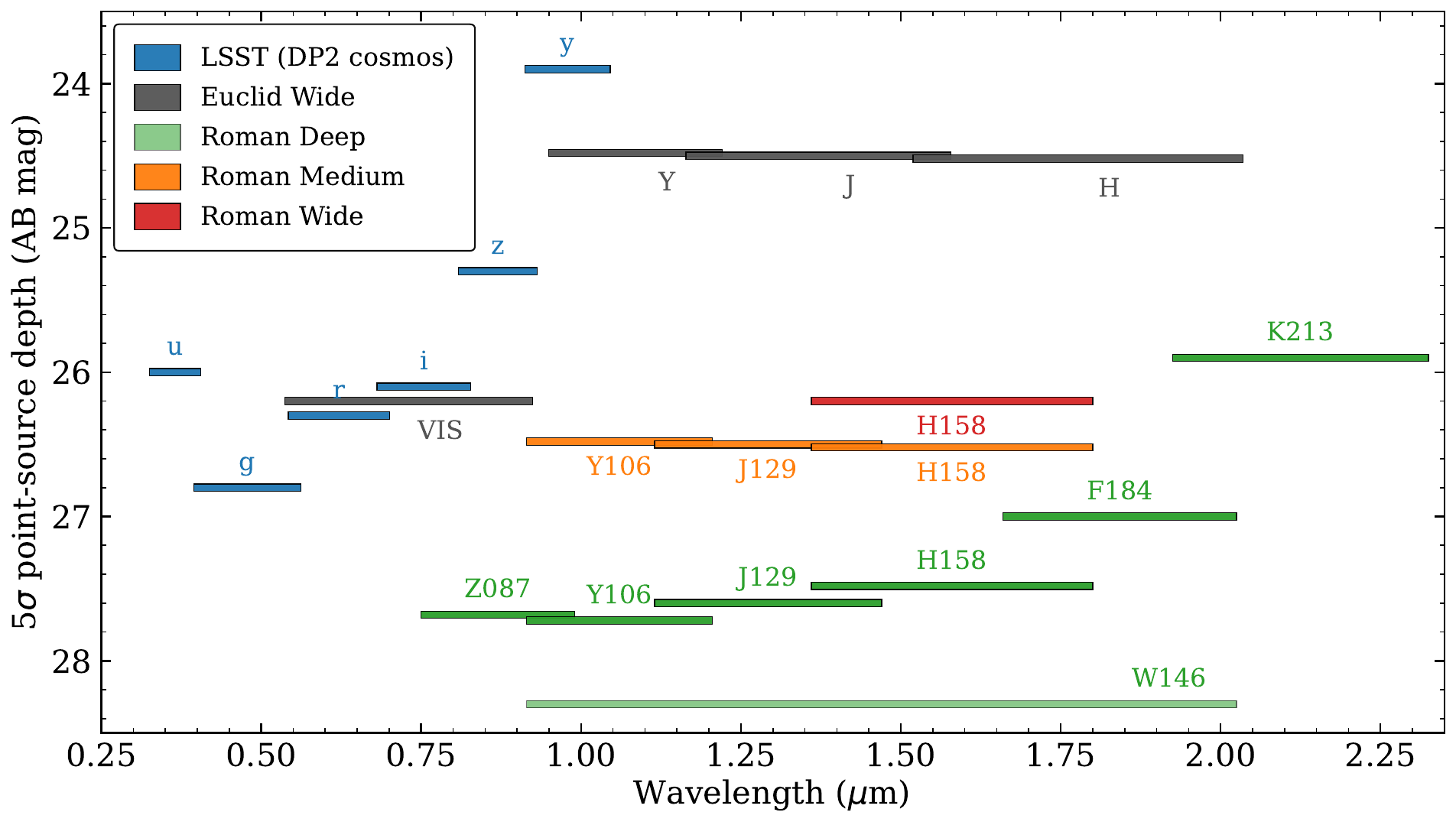}
\caption{AB magnitude limits of the HLIS medium tier in Y, J, and H bands (orange horizontal bands) compared to the expected 10-year depth of LSST in $ugrizy$ (blue bands) and the AB magnitude limits for \euclid in the wide VIS band and in YJH (gray bands).   All magnitude limits are for a $5\sigma$ point source, and the HLIS limits are computed for $5\times 107$ sec exposure depth at ecliptic latitudes of $30^\circ$ for the medium tier and $0^\circ$ for the wide tier.  The H-band magnitude limit for the wide tier (red band) is slightly shallower because of the lower ecliptic latitude.  Green bands show the expected depth of the HLIS deep tier in all seven of the planned filters, for $15\times 295$ sec exposure depth.
}
\label{fig:maglims}
\end{figure*}

The era of large area, digital sky surveys at near-IR and optical wavelengths begins with the 2-Micron All-Sky Survey (2MASS; \citealt{Skrutskie2006}) and the Sloan Digital Sky Survey (SDSS; \citealt{York2000}).  Each of these surveys has been the basis for a staggering range of scientific investigations, from the solar system to the epoch of reionization.  Catalogs derived from the imaging surveys also provided the basis for large spectroscopic surveys, both galaxy redshift surveys \citep{Eisenstein2001,Strauss2002,Huchra2012,Dawson2013} and stellar radial velocity and chemical abundance surveys \citep{Yanny2009,Majewski2017,Kollmeier2026}.  The SDSS enabled some of the first high-precision measurements of weak gravitational lensing, mapping the dark matter halos and extended dark matter environments of low redshift galaxies (e.g., \citealt{Fischer2000,Sheldon2004,Mandelbaum2006}).

The SDSS and 2MASS have inspired many successors, several of which have weak lensing as a primary scientific goal.\footnote{For brevity, we translate the many new acronyms of this paragraph in this footnote.  Pan-STARRS = Panoramic Survey Telescope and Rapid Response System.  KiDS = Kilo-Degree Survey.  DES = Dark Energy Survey. HSC = Hyper-Suprime Camera.  PTF = Palomar Transient Factory.  ZTF = Zwicky Transient Facility.  ASAS-SN = All-Sky Automated Survey for Supernovae.  DESI = Dark Energy Spectroscopic Instrument.  DECADE = Dark Energy Camera All Data Everywhere.  GALEX = Galaxy Evolution Explorer.  WISE = Wide-field Infrared Survey Explorer.} 
Prominent among these are Pan-STARRS \citep{Chambers2016} and the ``Stage III'' weak lensing surveys\footnote{``Stage III'' as defined by the Dark Energy Task Force (DETF) report, \citealt{Albrecht2006}.} KiDS \citep{deJong2013}, DES \citep{DES2018}, and HSC \citep{Aihara2018}, each of which used purpose-built, large format, mosaic CCD cameras.  Other large area surveys have had transient discovery and time domain astronomy as primary objectives, e.g., PTF \citep{Law2009}, ASAS-SN \citep{Kochanek2017}, and ZTF \citep{Bellm2019}.  The DESI Legacy Imaging Survey \citep{Dey2019}, designed to enable spectroscopic selection for the DESI redshift surveys \citep{DESI2016}, combines imaging from multiple telescopes, while the DECADE compilation \citep{Anbajagane2025} provides a homogeneous treatment of surveys with the Dark Energy Camera to create a single, large area weak lensing data set.  The space missions GALEX \citep{Martin2005} and WISE \citep{Wright2010} provide all-sky imaging at near-UV and near-IR wavelengths, respectively, and SPHEREX \citep{Bock2026} provides all-sky spectrophotometry from 0.38 \textmu{}m -- 5.0 \textmu{}m, though these missions have angular resolution of several arcsec.

The \ngrom HLIS is one of three ``Stage IV'' weak lensing surveys.\footnote{Two decades onward, the DETF terminology remains impressively useful, despite some unavoidable ambiguities.  In addition to the three weak lensing surveys, DESI is considered a Stage IV baryon acoustic oscillation (BAO) survey, \euclid and \ngrom will also carry out Stage IV BAO surveys, and Rubin and \ngrom will both carry out Stage IV supernova surveys.}  First out of the gate is the ESA-led \euclid mission \citep{Mellier2025}, launched in July 2023, which is using a 610-Megapixel camera on a 1.2-meter telescope to image about 14,000\sqdeg 
through a wide optical filter, with a point-spread function (PSF) size of $\sim 0.16$ arcsec.\footnote{We refer to the PSF size in terms of the full-width at half-maximum (FWHM).} 
 Euclid is also carrying out imaging and slitless spectroscopy at near-IR wavelengths, though the 0.3-arcsec pixel scale of the near-IR camera limits the imaging sensitivity and angular resolution.  The Vera C. Rubin Observatory's Legacy Survey of Space and Time (LSST; \citealt{Ivezic2019}), which began science operations in June 2026, uses a 3.2-Gigapixel CCD camera to image 18,000\sqdeg in six optical and near-IR filters, with the $\sim 0.7$-arcsec PSF typical of excellent ground-based imaging.   The \ngrom HLIS will begin in January 2027, with its observations interleaved with those of other programs throughout \ngrom's five-year prime mission.  Relative to other large area surveys, the unique features of the HLIS are its angular resolution ($\sim 0.13$-arcsec PSF) and sensitivity at near-IR wavelengths.  Figure~\ref{fig:maglims} compares the expected imaging depths of the HLIS to those of \euclid and LSST.\footnote{HLIS depths are tabulated at \url{https://roman-docs.stsci.edu/roman-community-defined-surveys/high-latitude-wide-area-survey\#HighLatitudeWideAreaSurvey-Wide-Tier-Summary}.}

To begin with a high-level overview, the HLIS itself has three main components, a medium tier, a deep tier, and a wide tier.  The medium tier covers $2283\sqdeg$ in {\ngrom}'s F106, F129, and F158 filters, with a typical total exposure time of 535 s in each filter.\footnote{Because of chip gaps, a median point in the survey area appears in five rather than six exposures; see Section~\ref{sec:medium}.}  The deep tier covers two $9.6\sqdeg$ fields with an exposure time that is about $8\times$ that of the medium tier, with imaging in the F089, F184, and F213 filters and the wide F146 filter, in addition to F106, F129, and F158. The wide tier covers an additional $2199\sqdeg$ in F158 only, with the same exposure time as the medium tier.   The medium and wide tier areas are smaller than those in the \citetalias{rotac2025} report, by 5\% and 19\%, respectively, because the observing overheads are slightly higher than those assumed in the CCS design and because the CCS survey areas referred to the total area of exposures and double-counted area in which survey stripes overlapped.  The deep tier, which will be observed early in the survey, provides essential calibration information for the other tiers, and its greater depth and filter coverage will enable many investigations that are not possible with medium-tier data.  A subset of $5\sqdeg$ of the deep tier will be imaged to a still greater depth in F106, F129, and F158, going about 1.7 mag fainter than the medium tier.  The deep and medium tiers include grism spectroscopy in addition to imaging, while the wide tier has only imaging.  We refer to the grism components of the HLWAS as the HLSS (High-Latitude Spectroscopic Survey).  A summary of the three tiers is provided in Table~\ref{tbl:overview}.

\begin{deluxetable*}{|l|l|l|l|l|}
\tablecaption{Overview of the HLWAS. Exposure times are described in the format of (number of passes) $\times$ (number of dither positions per pass) $\times$ (live time at each dither position). The ``$+$" for the Deep and Ultra Deep indicate that these are additions on top of the shallower tiers. The total exposure time on each object is somewhat lower and spatially variable due to chip gaps (limiting magnitudes in the Wide and Medium tiers are at 5 exposure depth, see Section~\ref{sec:medium} and Figure~\ref{fig:nexp}). Depths are quoted as $5\sigma$ point source detection thresholds in AB magnitudes ($r_{1/2}=0.3$ arcsec extended source thresholds are typically $\approx 1.1$ mag brighter); or $5\sigma$ extended source ($r_{1/2}=0.3$ arcsec) line thresholds in erg$\,$cm$^{-2}\,$s$^{-1}$ for the grism. Yields for weak lensing shapes, in galaxies per arcmin$^2$ and total galaxies, are computed for $\SNR\geq 18$ in Y+J+H (medium) or H (wide). For the medium tier we quote an estimate of total spectroscopic redshifts in specified ranges of $z$ and the comoving density at $z=1.5$. Values are quoted at ecliptic latitude $\pm 30^\circ$ for the medium surveys, in the Ecliptic for the wide tier, and in the Equatorial deep fields for the Deep surveys. Areas including overlaps of the tiling pattern are also indicated (these are larger than the total area quoted in the table because some regions are covered more than once). \label{tbl:overview}}
\tablehead{
  \multicolumn{1}{|l|}{\textbf{Name}} &
  \multicolumn{1}{|l|}{\textbf{Area \& Filters}} &
  \multicolumn{1}{|l|}{\textbf{Exposure times}} &
  \multicolumn{1}{|l|}{\textbf{Depth}} &
  \multicolumn{1}{|l|}{\textbf{Survey yields}}
}
\startdata
\textbf{Wide} &
  \begin{tabular}[t]{@{}l@{}}
    2199 deg$^2$ \\
    H \\
    (2525 deg$^2$ with \\
    overlaps)
  \end{tabular} &
  $2 \times 3 \times 107$ s (H) &
  26.2 (H) &
  \begin{tabular}[t]{@{}l@{}}
    $n_{\mathrm{eff}} = 26.7$ arcmin$^{-2}$ \\
    $N_{\mathrm{shape}} = 210$M
  \end{tabular} \\ \hline
\textbf{Medium} &
  \begin{tabular}[t]{@{}l@{}}
    2283 deg$^2$ \\
    YJH + Grism \\
    (2356 deg$^2$ with \\
    overlaps)
  \end{tabular} &
  \begin{tabular}[t]{@{}l@{}}
    $2 \times 3 \times 107$ s (YJH) \\
    $4 \times 2 \times 190$ s (Grism)
  \end{tabular} &
  \begin{tabular}[t]{@{}l@{}}
    26.5 (Y) / 26.4 (JH) \\
    $1.5\times10^{-16}$ (Grism)
  \end{tabular} &
  \begin{tabular}[t]{@{}l@{}}
    $n_{\mathrm{eff}} = 41.3$ arcmin$^{-2}$ \\
    $N_{\mathrm{shape}} = 340$M \\
    $N_{\mathrm{spec}} = 18.0$M (total) \\
    \hspace*{1.1cm} 8.8M ($z=1-2$) \\
    \hspace*{1.1cm} 1.6M ($z=2-3$) \\
    $n_{\mathrm{spec}}=9.8\times10^{-4}h^3\mathrm{Mpc}^{-3}$
  \end{tabular} \\ \hline
\textbf{Deep} &
  \begin{tabular}[t]{@{}l@{}}
    19.2 deg$^2$ \\
    WZYJHFK$+$Grism
  \end{tabular} &
  \begin{tabular}[t]{@{}l@{}}
    +$5 \times 3 \times 295$ s \\
    (WZYJHFK) \\
    +$36 \times 2 \times 190$ s (Grism)
  \end{tabular} &
  \begin{tabular}[t]{@{}l@{}}
    27.7 (ZY) / 27.6 (J) / \\
    27.5 (H) / 27.0 (F) / \\
    25.9 (K) / 28.3 (W) \\
    $5.8\times10^{-17}$ (Grism)
  \end{tabular} &
  (for calibration) \\ \hline
\textbf{Ultra Deep} &
  5 deg$^2$ YJH &
  +$10 \times 3 \times 295$ s (YJH) &
  28.2 (YJ) / 28.1 (H) &
  (for calibration) \\ \hline
\enddata
\end{deluxetable*}

\begin{figure}
\plotone{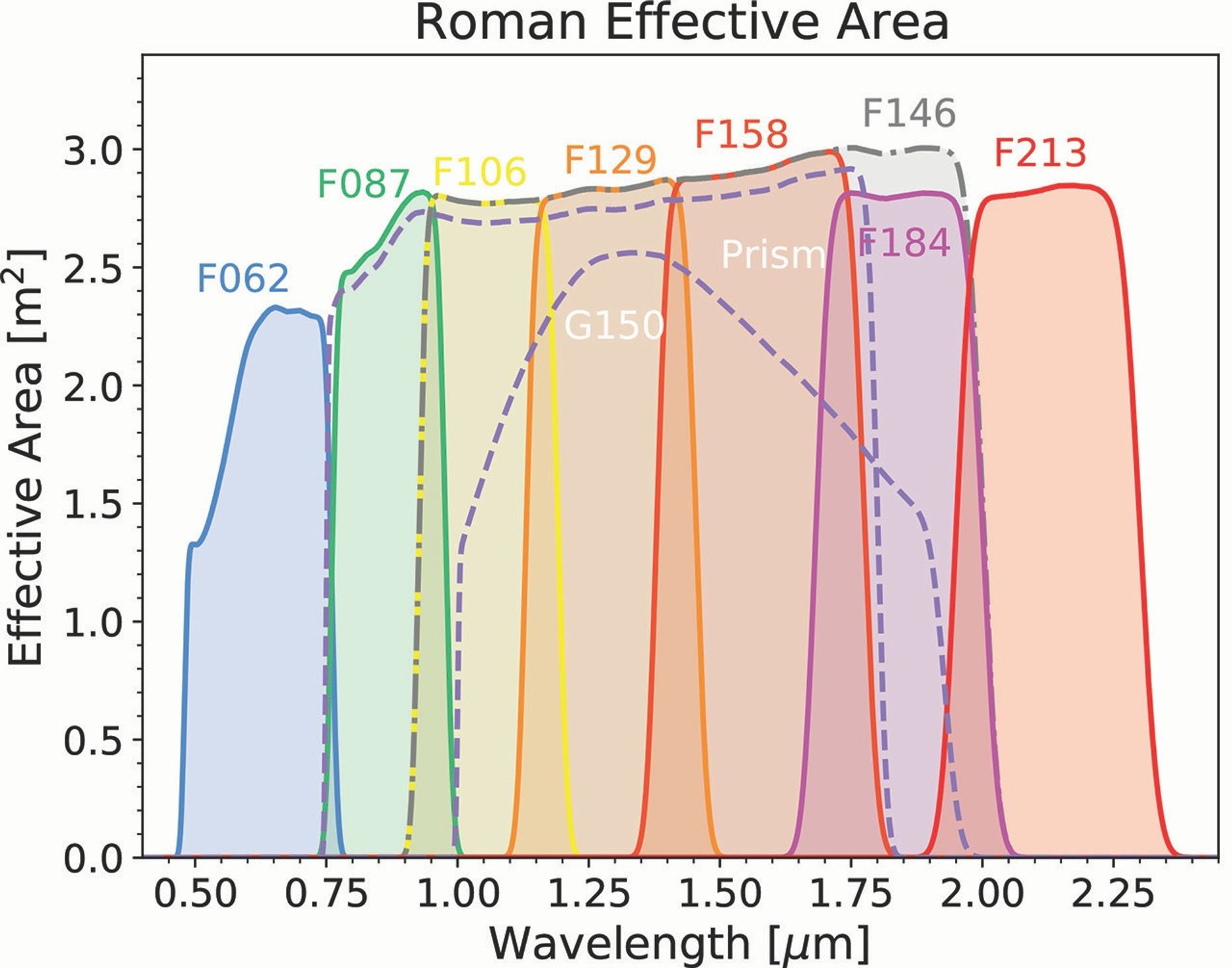}
\caption{Effective area of the \ngrom telescope system in the eight filter bandpasses.  Note that the wide, F146 filter (dot-dashed curve) runs from the blue edge of F106 to the red edge of F184.  Dashed curves show the bandpasses of the G150 grism used for galaxy redshifts in the HLSS and the prism used for supernova spectroscopy in the HLTDS.  Detailed effective area tables that will be updated with on-orbit calibrations across the focal plane are available at the Roman technical information GitHub site.\footnote{\url{https://github.com/RomanSpaceTelescope/roman-technical-information}}
}
\label{fig:filters}
\end{figure}

Most of the \ngrom filters have bandpasses similar to filters widely used in ground- and space-based astronomy.  To recall these connections, we will henceforth refer to the filters by the ``unofficial'' names R062, Z087, Y106, J129, H158, F184, K213, and W146; the F184 filter does not have a standard analog, and the W146 filter is a wide bandpass designed primarily for the bulge time domain survey.  The medium-tier observations use the Y106, J129, and H158 filters, and we will often refer to these as simply Y, J, and H for brevity.  Figure~\ref{fig:filters} shows the bandpasses of the eight \ngrom filters and the wavelength coverage of the grism and prism that are used for slitless spectroscopy.  Detailed effective area tables that will be updated with on-orbit calibrations across the focal plane are available at the Roman technical information GitHub site.\footnote{\url{https://github.com/RomanSpaceTelescope/roman-technical-information}} We quote magnitudes on the AB system throughout the paper.  

Section~\ref{sec:process} recaps the process used to define the HLWAS, beginning with a brief history of the \ngrom mission.  Section~\ref{sec:trades} zeroes in on the trade considerations that drove the final design choices.  Readers interested mainly in the final outcome can jump to the summary of trade evaluations in Section \ref{sec:trade_summary}, then proceed to Section~\ref{sec:design}, which describes the adopted survey design in detail.  Section~\ref{sec:photoz} discusses photometric redshift calibration.  Section~\ref{sec:shear} summarizes the methodology for weak lensing shear measurements.  Section~\ref{sec:data_products} describes the planned public data products from the HLIS.  Section~\ref{sec:simulations} describes available and planned simulations of HLIS data.
Section~\ref{sec:forecasts} presents some forecasts of survey performance, including the expected precision of weak lensing measurements.  Section~\ref{sec:conclusions} summarizes our conclusions. 
Two Appendices provide a detailed description of a simulation of $5\sqdeg$ of the HLIS including a variety of instrumental effects and multiple levels and layers of outputs.  Because of the length of the paper, we have attempted to make sections individually readable, so that readers can jump to the topics most important to their science goals.

\section{Process of Survey Definition} \label{sec:process}

As its highest priority new space initiative, the 2010 decadal survey of astronomy and astrophysics ({\it New Worlds, New Horizons};
\citetalias{NWNH}) recommended a wide field infrared survey telescope (WFIRST), which would take advantage of technology advances in large infrared detector arrays.  This recommendation was motivated by proposals to NWNH for an all-sky near-infrared survey, for a microlensing exoplanet mission, and for a dark energy mission using Type Ia supernovae, baryon acoustic oscillations, and weak gravitational lensing as cosmological probes.\footnote{These proposals are archived at IPAC as 
\href{https://roman.ipac.caltech.edu/docs/Astro2010_NIRSS_RFI.pdf}{https://roman.ipac.caltech.edu/docs/Astro2010\_NIRSS\_RFI.pdf},
\href{https://roman.ipac.caltech.edu/docs/Astro2010_MPF_RFI.pdf}{https://roman.ipac.caltech.edu/docs/Astro2010\_MPF\_RFI.pdf},
\href{https://roman.ipac.caltech.edu/docs/Astro2010_JDEM-Omega_RFI.pdf}{https://roman.ipac.caltech.edu/docs/Astro2010\_JDEM-Omega\_RFI.pdf}.}   As described by \citetalias{NWNH}: 
``WFIRST is a wide-field-of-view near-infrared imaging and low-resolution
spectroscopy observatory that will tackle two of the most fundamental questions in astrophysics: Why is the expansion rate of the universe accelerating? 
And are there other solar systems like ours, with worlds like Earth? In addition, WFIRST’s surveys will address issues central to understanding how galaxies, stars, and black holes evolve.''

The vision advanced by NWNH was refined in a series of science definition team (SDT) reports over the next several years \citep{Green2011,Green2012,Spergel2013,Spergel2015}.
Of the many twists and turns in this path, three had a particularly important impact on the capabilities of the observatory.  In 2012, an optical telescope assembly (OTA) with a 2.4-meter primary mirror was made available to NASA after it was no longer needed by the federal agency that first procured it.  NASA ultimately decided to use this OTA for WFIRST, replacing the original 1.5-meter primary.  At roughly the same time, the advancing maturity of H4RG detectors made it feasible to substitute these higher pixel-count chips for the H2RG detectors in the original design. Together these developments substantially enhance the power of the HLIS, allowing imaging over the same area but with greater angular resolution and flux sensitivity.  Additionally, NASA decided to take advantage of the larger, 2.4-meter aperture by adding a coronagraph as a technology demonstration component of the mission.   A version of WFIRST incorporating all three of these new components is described in the \cite{Spergel2015} SDT report.  Short accounts of the power of the observatory for wide field surveys can be found in \cite{Akeson2019} and \cite{Schlieder2024}, with the latter article also providing a technical description of the Wide Field Instrument (WFI) that enables these surveys.

To further develop the mission concept and design, NASA funded community-based Science Investigation Teams (SITs).  The SITs worked with NASA to develop the mission's Science Requirements Document\footnote{\href{https://roman.gsfc.nasa.gov/science/docs/RST-SYS-REQ-0020D_DOORs_Export.pdf}{https://roman.gsfc.nasa.gov/science/docs/RST-SYS-REQ-0020D\_DOORs\_Export.pdf}} (SRD), which derives detailed technical requirements that would allow the mission to achieve the science objectives of a Design Reference Mission (DRM).  For the HLIS, the DRM adopted a design similar to that described by \cite{Spergel2015}: 2000\sqdeg, imaged in Y106, J129, H158, and F184, with a 2-pass, 4-dither tiling pattern and individual exposures of 140 sec.  

WFIRST was renamed the Nancy Grace Roman Space Telescope in May 2020, shortly after entering its construction phase, honoring NASA's first Chief of Astronomy and one of the foundational proponents of Hubble Space Telescope.  

Following the SITs, NASA selected Project Infrastructure Teams (PITs) to develop the tools needed for full scientific exploitation of the \ngrom data.  While the Science Operations Center (SOC, based at the Space Telescope Science Institute) and Science Support Center (SSC, based at the Infrared Processing and Analysis Facility) will produce public data products that suffice for many science applications,\footnote{See \url{https://roman-docs.stsci.edu/data-handbook/wfi-data-levels-and-products}} the PITs are charged with developing data products and analysis tools that can realize \ngrom's core goals in cosmology, exoplanet discovery, and time domain science.  
These data products and analysis tools will themselves be made publicly available.  In the case of the HLIS PIT, the core products are galaxy shape measurements and photometric redshift (photo-$z$) estimates that meet the stringent demands of weak lensing cosmology, measurements of shear correlations and galaxy clustering, and modeling codes that allow cosmological inference from these measurements.  We summarize the planned HLIS PIT data products in \S\ref{sec:data_products}.  In addition to the PITs, NASA has funded Wide Field Science (WFS) investigation teams to develop techniques for broader exploitation of \ngrom data, and other studies are being funded through \ngrom's guest investigator (GI) program.  The SITs, PITs, WFS teams, and GI programs have all been selected through an open, competed proposal process.

To ensure broad community input to the final design of the \ngrom observing program, NASA appointed a survey definition committee for each of the three core community surveys and the Roman Time Allocation Committee (ROTAC) to assess and integrate their recommendations.  Each survey definition committee was asked to recommend a design for an in-guide, underguide, and overguide time allocation.  The HLWAS committee, chaired by Ryan Hickox and Risa Wechsler, included members of the HLIS and HLSS PITs and experts in nearby galaxies and galaxy evolution.  The committee received extensive technical input from both PITs, and it received community input from 41 white papers and 52 science pitches, in categories ranging from the solar system and the local universe to distant galaxies, cosmology, and synergy with other surveys.  The committee also conveyed intermediate findings and received input from a series of community town halls, both in person and virtual.

The ROTAC, chaired by Gail Zasowski and Saurabh Jha, included experts in exoplanets, stellar astrophysics and stellar populations, time domain astrophysics, nearby galaxies, galaxy and quasar evolution, and cosmology.  After carefully reviewing the CCS committee reports, the ROTAC recommended adopting the in-guide plans recommended by the HLWAS and HLTDS committees and the overguide plan (slightly modified) of the GBTDS committee.  The overall mission plan leaves 389 days, which is 25.5\% of the science operations time in \ngrom's prime mission phase, available for general astrophysics surveys (GAS).  The first GAS, covering 700\sqdeg of the Galactic Plane, was selected in a community-led process \citep{GalacticPlane2025}.  Other GAS will be selected in proposal cycles, the first of which closed in March 2026.\footnote{The six GAS programs selected in Cycle 1 are listed at \url{https://roman.ipac.caltech.edu/cycle1-approved-programs}.}  

While the extraordinary capabilities of \ngrom will enable GAS that far exceed even the most ambitious multi-cycle Treasury programs of  Hubble (see \citealt{Akeson2019}), it is expected that a large fraction of \ngrom's science return will come from exploiting the core community surveys, with applications much broader than those used to set the surveys' technical requirements and observing strategy.  Each \ngrom proposal cycle includes the opportunity to request GI funding to achieve this broad science return.

In summary, the HLIS described in this paper implements the in-guide recommendation of the HLWAS survey definition committee, which was informed by extensive technical input from the HLIS PIT and ratified by the ROTAC.  This survey design builds on 15 years of development by WFIRST science definition teams and science investigation teams and by the \ngrom PITs and WFS teams.  It also builds on the indispensable technical work of the NASA \ngrom project team, the SOC, and the SSC.

\section{Trade Considerations for the HLIS}
\label{sec:trades}

In this section, we summarize the key trade considerations that led to the recommended in-guide survey design of the HLWAS CCS committee, which is based on a total nominal time allocation of 520 days.  We focus here on the filter choices, exposure time, and area of the medium and wide tiers, which occupy most of the HLWAS observing time.  We discuss the survey footprint and the deep tier later, in Sections \ref{sec:footprint} and \ref{sec:deep}, respectively.  
More detailed discussion of trade considerations can be found in the CCS committee report, which is available as an Appendix of the ROTAC report \citepalias{rotac2025}.
 
At a very high level, the CCS design goals for the imaging component of the HLWAS can be summarized as: {\it maximize the statistical power for weak lensing cosmology while maintaining a conservative approach to systematics control, and weigh the impact of survey design choices on other science objectives.}  Of course, this high-level description leaves many ambiguities in practice: a calculation of statistical power depends on uncertain assumptions, the magnitude and mitigation strategies of key systematics are themselves uncertain, and other science objectives may pull in different directions.  Nonetheless, this broad rubric proved to be a useful guide in choosing the HLWAS survey parameters.

\begin{figure}
\includegraphics[width=\columnwidth]{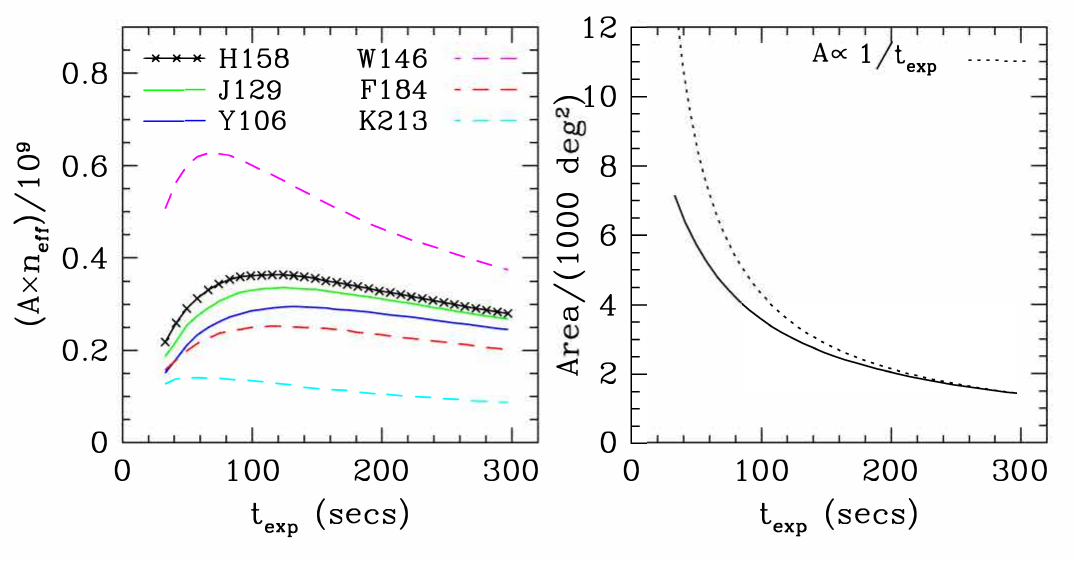}
\caption{Dependence of the total number of galaxy shape measurements (left) and the total imaging area (right) on the single-dither exposure time $\texp$, for observations totaling 100 days in a single band, including overheads. The assumed observing pattern is two passes with three dithers per pass, and the effective surface density of weak lensing sources, $\neff$, is computed based on the depth of five exposures at $\EL=45^\circ$.  In the left panel, solid curves represent the three filters selected for the HLIS medium tier, with the most sensitive of these bands, H158, in black.  In each band, the total number of galaxies is only weakly dependent on $\texp$ over a broad range.  In H-band, $A\times\neff$ is maximized at $\texp=115$ s and within 5\% of this maximum for $75 < \texp < 175$ s.
In the right panel, the dotted curve shows $A \propto 1/\texp$, and the gap between the dotted and solid curves shows the impact of overheads. 
}
\label{fig:ngal_vs_texp}
\end{figure}

\subsection{Galaxy yield vs.\ exposure time}
\label{sec:ngal_vs_texp}

Figure~\ref{fig:ngal_vs_texp} shows the number of weak lensing shape measurements that can be made in 100 days of observing time as a function of the individual exposure time $\texp$.  Here we have assumed the 2-pass, 3-dither tiling strategy described in \S\ref{sec:medium}; strategies with fewer exposures were judged to not allow sufficiently accurate image combination for weak lensing. 

We have computed the effective source density $\neff$ assuming a signal-to-noise ($\SNR$) ratio cut $\SNR \geq 18$ in the specified band, computed at an ecliptic latitude of $\EL=45^\circ$ for regions appearing on five exposures.\footnote{Because of chip gaps and scan overlap, the number of exposures for a given point in the survey is typically less than six but occasionally more than six, as shown below in Figures~\ref{fig:coverage} and~\ref{fig:nexp}.} Thus, the assumed total exposure time in a given band is $5\times \texp$.  In H-band, the magnitude limit corresponding to $\SNR=18$ is ${\rm H} =24.1$ for an exponential source with 0.2-arcsec half-light radius. The weak lensing source criteria include resolution thresholds as well as $\SNR$ limits, but in practice the $\SNR \geq 18$ sources nearly always satisfy the remaining criteria (see Table~\ref{tbl:sourcedensity}). Source counts are based on the deep near-infrared photometry from the CANDELS GOODS-S field \citep{2014ApJ...796...60H}.  

For longer $\texp$, the source density increases, but the area covered in 100 days decreases.  In each band, the total number of shape measurements, $A\times \neff$, has a broad maximum centered on $\texp \approx 115$ s.  At large $\texp$, the number of shape measurements slowly declines because $A \propto 1/\texp$ and $\neff$ climbs more slowly than $\propto \texp$.  At small $\texp$, the number of shape measurements declines because slew+settle overheads consume a larger fraction of the available time and because read noise becomes important relative to sky noise and object noise.
The right hand panel of Figure~\ref{fig:ngal_vs_texp} plots the area covered per filter in 100 days of observing, and the gap between this $A-\texp$ curve (solid) and $A \propto 1/\texp$ (dotted) shows the fraction of time lost to overheads.  Because galaxy number counts are well described by power laws, $dN/dm \propto m^{\alpha}$ with $\alpha \approx 0.4$, we expect the behavior shown in Figure~\ref{fig:ngal_vs_texp} to apply over a wide range of galaxy magnitudes, not just at the $\SNR$ cut used for weak lensing shape measurements.  Figure~\ref{fig:ngal_vs_texp} therefore conveys a broad conclusion: {\it for a fixed amount of observing time devoted to the HLIS, the number of extragalactic objects at a given magnitude is maximized for exposure times in the range $\texp \approx 75-175$ s.}  

\subsection{Filter choice for the medium tier}
\label{sec:filter_choice}

The W146 filter gives the highest $\neff$ and largest number of detections because of its wide bandpass.  However, shape measurements in such a wide filter can be severely biased by the difference in spectral energy distribution (SED) between galaxies and the stellar point sources used for PSF determination, an effect known as chromatic bias \citep[e.g.,][]{Berlfein2025}.  For many other science objectives, the gains from higher $\SNR$ in W146 are offset by the loss of sensitivity to SED features in a wide filter and by the difficulty of comparing to measurements in standard filters from other observatories.  We regarded these considerations as compelling reasons not to adopt W146 for the medium or wide tiers of the HLIS, though we recognize that W146 would be optimal for some science objectives, when the $\SNR$ for a given $\texp$ is the paramount consideration.

Of the remaining filters, H158 gives the highest $\neff$ for a given $\texp$, with J129 slightly lower and Y106 slightly lower again.  The F184 and K213 filters give significantly lower $\neff$ because of the greater thermal noise from the telescope at these wavelengths.  
Of course, the area that can be covered in fixed observing time is inversely proportional to the number of filters.  One can gain slightly in $\neff$ with multiple filters, since the $\SNR$ of the multi-band images is higher than that in any single band, but this effect is not enough to offset the loss of area.  The Design Reference Mission (DRM), described in the \cite{Spergel2015} Science Definition Team report and used to set requirements in the SRD, assumed imaging in Y106, J129, H158, and F184.  However, this choice was motivated partly by uncertainty in whether weak lensing shape measurements would be feasible in Y106, which has the smallest PSF relative to the 0.11-arcsec pixel scale.  Subsequent tests and development of image combination techniques \citep{Yamamoto2024, Laliotis2026} and measurements of the charge diffusion contribution to the PSF width in Roman detectors \citep{Macbeth2026} have established the feasibility of Y106 shape measurements with the $3\times 2$ tiling pattern discussed in Section \ref{sec:medium}.  
The 19.2\sqdeg deep tier does include F184 and K213 imaging.  Galactic or extragalactic science cases that require imaging in these bands over larger areas could be the subject of future GAS proposals.

We also considered the possibility of a 2-band medium-tier, e.g., J and H only.  We ultimately rejected this idea for two broad reasons.  First, for many science cases the additional physical information and discriminatory power of a 3-band survey outweighs the factor 1.5 loss in survey area.  Second, a 3-band survey offers more robust control of weak lensing systematics.  The YJH combination allows mitigation of chromatic biases at a level that meets the stringent requirements specified in the SRD \citep{Berlfein2025,Berlfein2026}.  Photometric redshift performance improves with the addition of a 3rd near-IR band, especially in the reduction of catastrophic outliers (see \S\ref{sec:photoz} for further discussion). Furthermore, with shape measurements in three bands one can measure six shear correlation functions: three auto-correlations and three cross-correlations.  For the same set of source galaxies, these six correlations should give consistent results, and inconsistencies would be a powerful clue for identifying shape measurement systematics.

\begin{figure*}
\plottwo{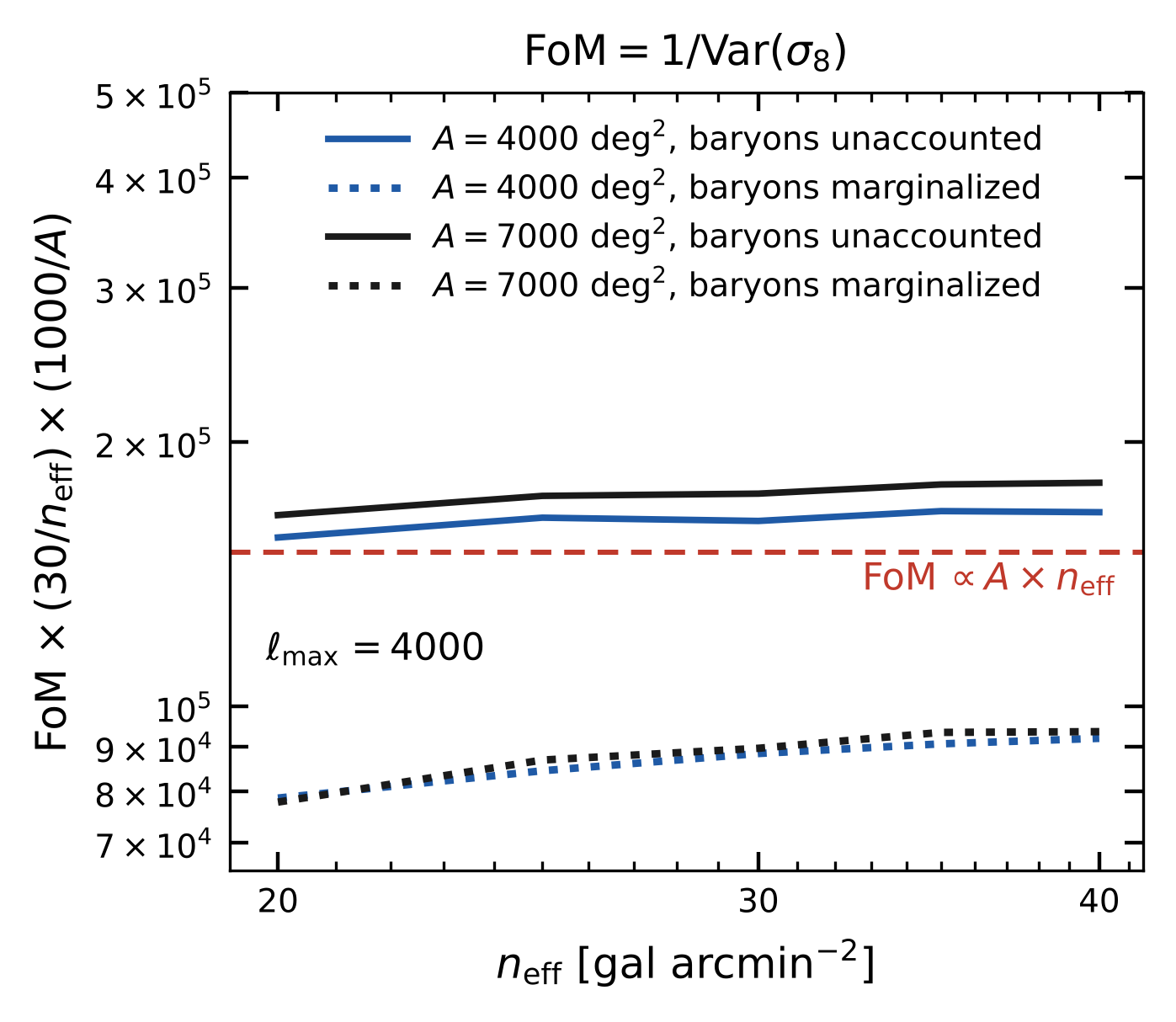}{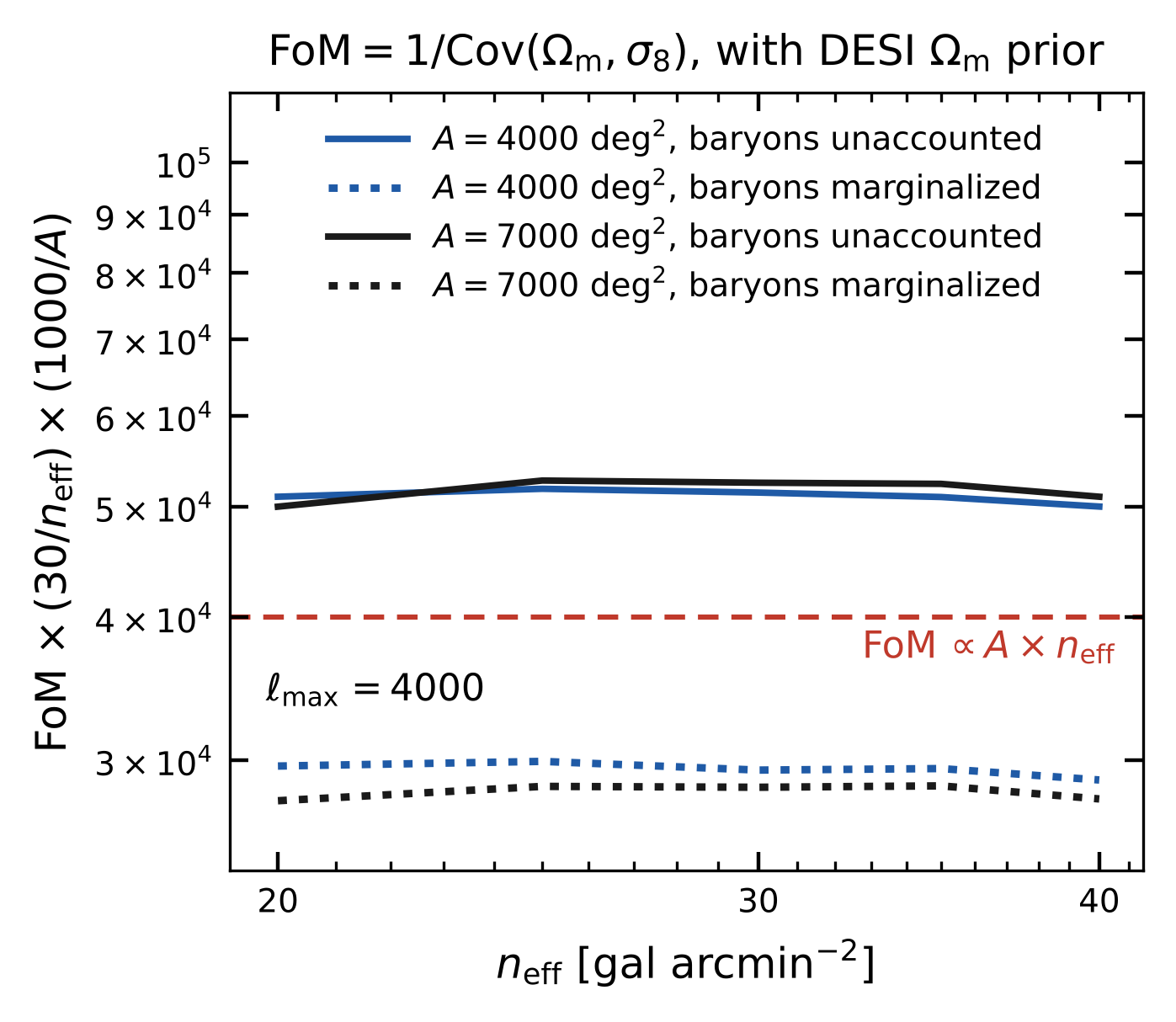}
\caption{
Figure of merit (FoM) forecasts for different combinations of survey area $A$ and source surface density $\neff$, with all cosmological parameters fixed except for $\sigma_8$ (left panel) or $\sigma_8$ and $\Omega_m$ (right panel).  Blue and black curves show two choices of survey area, and dotted curves show the impact of marginalizing over a parameter describing baryonic feedback effects.  In all cases, the FoM is nearly proportional to $A \times \neff$, corresponding to flat curves in these plots.  These FoMs are based on cosmic shear and do not include galaxy clustering or galaxy-galaxy lensing.
}
\label{fig:fom}
\end{figure*}

\subsection{Weak lensing performance and the choice of \texorpdfstring{$\texp$}{the exposure time}}
\label{sec:WLpower}

Returning to Figure~\ref{fig:ngal_vs_texp}, choices of $\texp$ in the range 75-175 s give nearly the same total galaxy number, but values at the low end of this range give larger area and values at the high end give larger $\neff$.  For weak lensing, statistical errors at large angular scales are dominated by cosmic variance, arising from the finite number of modes within the survey volume.  Statistical errors at small angular scales are dominated by shape noise, i.e., by the random ellipticities of the source galaxies, which must be averaged over to yield an estimate of the shear caused by intervening matter clustering.  For the cosmic shear power spectrum $C_\ell$, where multipole $\ell$ is related to angle by $\ell \sim \theta^{-1}$, the inverse variance of statistical errors is $\propto A$ at large scales (low $\ell$, dominated by cosmic variance) and $\propto A\times \neff^2$ at small scales (high $\ell$, dominated by shape noise).  For galaxy-galaxy lensing, in which a background shear map is correlated with a foreground galaxy map, the scalings are similar, but in the shape noise regime it is the product $A\times n_{\rm lens} \times \neff$ that determines the statistical error, where $n_{\rm lens}$ is the surface density in the foreground lens sample.

A survey's cosmological constraining power is frequently characterized by a figure of merit (FoM), a volume in posterior parameter space that is defined to scale as an inverse variance \citep{Albrecht2006}. 
If all statistical errors are reduced by a factor $f$, and error covariances by $f^2$, then the FoM grows by $f^{-2}$.  The absolute value of an FoM is often sensitive to the choice of parameter space, to the tightness of priors on the nuisance parameters describing systematics, and to the adopted scale cuts in the analysis.  However, the scaling of an FoM with survey parameters is often robust to these choices, making it a useful guide for survey design.

Figure~\ref{fig:fom} shows two simple FoMs computed for a $\Lambda$CDM cosmological model: the inverse variance of the matter power spectrum normalization $\sigma_8$, and the inverse covariance of $\sigma_8$ and the matter density parameter $\Omega_m$, both plotted as a function of $\neff$.  
Blue and black curves show survey areas of 4000\sqdeg and 7000\sqdeg, respectively, and dashed curves show a case in which we marginalize over a parameterized description of baryonic effects on the power spectrum.  The $y$-axis is scaled by $(A\times\neff)^{-1}$, so for $\mathrm{FoM} \propto (A\times\neff)$ the blue and black curves would be superposed and the curves would be horizontal.  We can see that $\mathrm{FoM} \propto (A\times\neff)$ is indeed a good description for both FoM definitions, and that marginalizing over baryonic physics uncertainties reduces the FoM but does not alter this scaling.  Here we have used the cosmic shear power spectrum as the observable and included modes up to $\ell_{\rm max}=4000$; for a lower $\ell_{\rm max}$ the FoM is smaller, but the scaling with $(A\times\neff)$ remains similar.  

We present some further performance forecasts in \S\ref{sec:cosmology}, and the HLIS PIT's ``Data Challenge 1'' papers (\citealt{DC1,Cao2026b}) present much more detailed forecasts for survey parameters that correspond to the adopted HLIS design.  We show the simplified forecasts in Figure~\ref{fig:fom} because these are the ones that were considered by the CCS committee in choosing this design.  The key takeaway from these forecasts is that the predicted performance scales with the total number of shape measurements $A\times\neff$.  They therefore favor a $\texp$ within the broad maximum of the $A\times\neff$ curves in Figure~\ref{fig:ngal_vs_texp}, but they do not strongly prefer the short-$\texp$ or long-$\texp$ sides of this maximum.

Going beyond this analysis, there are arguments that favor shorter $\texp$ and larger area, and other arguments that favor longer $\texp$ and higher $\neff$.  For cosmology, a larger area provides smaller errors on the large scales where theoretical uncertainties are smaller, and it increases the overlap with CMB surveys such as ACT (Atacama Cosmology Telescope, \citealt{Louis2025}) or SPT (South Pole Telescope, \citealt{Camphuis2026}), which enables powerful combined analyses with CMB lensing or clusters detected by their Sunyaev-Zeldovich decrement (SZ; \citealt{Sunyaev1970}).  Conversely, a longer $\texp$ and higher $\neff$ provides greater sensitivity at high redshift and improved performance for higher order statistics such as 3-point correlations \citep{Takada2003,Sugiyama2025,Gomes2025}, concentrating on a regime where \ngrom is most distinct from LSST and \euclid.  Outside of weak lensing, longer $\texp$ provides greater sensitivity to faint objects and high redshifts, but shorter $\texp$ increases the total sky area covered by \ngrom.  Balancing all of these considerations, the CCS committee selected an exposure time $\texp=107$ sec for the medium tier, near the maximum of $A\times\neff$ but leaning slightly towards larger area.

\subsection{Medium vs. wide}
\label{sec:medium_vs_wide}

The other major trade decision is the balance of time between the medium and wide tiers.  With the same per-band $\texp$, a single-band survey covers area three times faster per unit observing time.  From a purely statistical point of view, this is a clear win for weak lensing cosmology, as the gain in $\neff$ in a Y+J+H survey is much smaller than a factor of three.  However, the risk of being systematics limited is much higher for a single-band survey.  One challenge is chromatic bias in shape measurement, which is more difficult to mitigate with a single near-IR band, even with optical photometry from LSST \citep{Berlfein2026}.  A second is photometric redshift bias, which is more difficult to control with a single near-IR band.  A single-band survey also does not allow the internal cross-check of shear correlations across bands.

Another crucial consideration is that the spectroscopic component of the HLWAS requires at least two imaging bands to assist in redshift discrimination, with colors used to reject line mis-identifications that would otherwise place a galaxy at an incorrect redshift.  Three-band photometry improves the ability to constrain the physical properties of galaxies and stars in the spectroscopic survey.  

For other science cases, there are some that benefit more from the richer detail of the medium tier and others that benefit more from the additional area coverage of the wide tier.  In particular, adding a single band of space-resolution imaging can enhance many science applications of LSST data. 

Balancing these considerations, the CCS committee ultimately chose to set the medium-tier area at 2400\sqdeg, covered in YJH imaging and grism spectroscopy.  The medium tier alone has statistical power similar to that of the DRM survey, in both weak lensing and redshift-space galaxy clustering, with slightly larger area (2400\sqdeg vs.\ 2000\sqdeg) compensating for slightly shallower depth.  After subtracting the time required for the deep tier, this leaves 80 days for the wide tier, sufficient to cover 2700\sqdeg at the same $\texp=107$ sec used in the medium tier.  As noted previously, the current mission plan has somewhat smaller areas because the observing overheads are larger than those assumed by the CCS committee. 

We considered using different $\texp$ in the two tiers, but we concluded that the benefits of homogeneity outweighed the possible gains from $\texp$ adjustments.  Matching strategies between the medium and wide tiers makes it easier to apply lessons from the former to analysis of the latter.  It also means that, if the benefits of a second or third band do prove indispensable, it is relatively easy to ``level up'' the wide tier to match the medium tier with a targeted GAS.  We considered the possibility of using W146 for the wide tier, but we chose H158 because of the better integration with the medium tier and the potentially severe chromatic bias systematics for weak lensing in W146 \citep{Berlfein2025}.  

With 15\% of the HLWAS observing time, the wide tier doubles the area coverage of the HLIS, and it increases the number of weak lensing shape measurements by a factor of 1.6, from 340 million to 550 million.  We are optimistic that internal calibration and transfer of lessons from the medium tier will enable statistics-limited weak lensing cosmology with the wide tier, though doing so will require method development beyond the current state of the art.  Systematics control with LSST+\ngrom H-band should at least be easier than with LSST alone, and it should be easier than with \euclid's wide optical band, which is more subject to chromatic bias.  Ultimately, we hope that combining measurements and lessons from the three Stage IV weak lensing surveys will allow cosmological analyses that are more powerful and robust than any one of the surveys can produce on its own.  This has proved to be the case with the three Stage III weak lensing surveys, KiDS, DES, and HSC.  The community has learned both from the separate analyses of these surveys, in which each analysis team makes independent choices, and from combined analyses that attempt to treat the three surveys in a homogeneous manner \citep{Leauthaud2022,Amon2023}.  We anticipate a similar progression in Stage IV.

\subsection{Summary}
\label{sec:trade_summary}

The medium and wide tiers of the HLIS use a two-pass, three-dither tiling strategy that is the most efficient scheme we have found that allows image reconstruction accurate enough for weak lensing, using the image combination techniques described by \citet{Rowe2011, Hirata2024, Yamamoto2024, Cao2025, Cao2026a}.  
The exposure time $\texp=107$ sec is chosen to maximize the number of weak lensing shape measurements and extragalactic object detections per unit observing time, leaning slightly in the direction of larger survey area.  The medium tier incorporates imaging in Y106, J129, and H158, the most sensitive bands that are well sampled enough to allow accurate weak lensing shape measurements.  Three-band imaging and grism spectroscopy will provide a rich data set for many galactic and extragalactic science investigations, as well as many tools and cross-checks for systematics control in weak lensing studies.

The 2283 \sqdeg medium tier provides statistical power comparable to that of the 2000\sqdeg, slightly deeper, DRM survey, in both weak lensing and redshift-space galaxy clustering.  The 2199 \sqdeg wide tier, observed in H158 imaging only, doubles the high-latitude area imaged by \ngrom and increases the number of weak lensing shape measurements by a factor of 1.6, using 15\% of the total HLWAS time allocation.  The 19.2\sqdeg deep tier, described in \S\ref{sec:deep}, provides essential calibration data for applications of the medium and wide tier, and for many science investigations the depth and extensive filter coverage of the deep tier will make it the most valuable component of the HLWAS.

\section{Adopted Survey Design} \label{sec:design}

\subsection{Footprint} \label{sec:footprint}

\begin{figure*}
\plotone{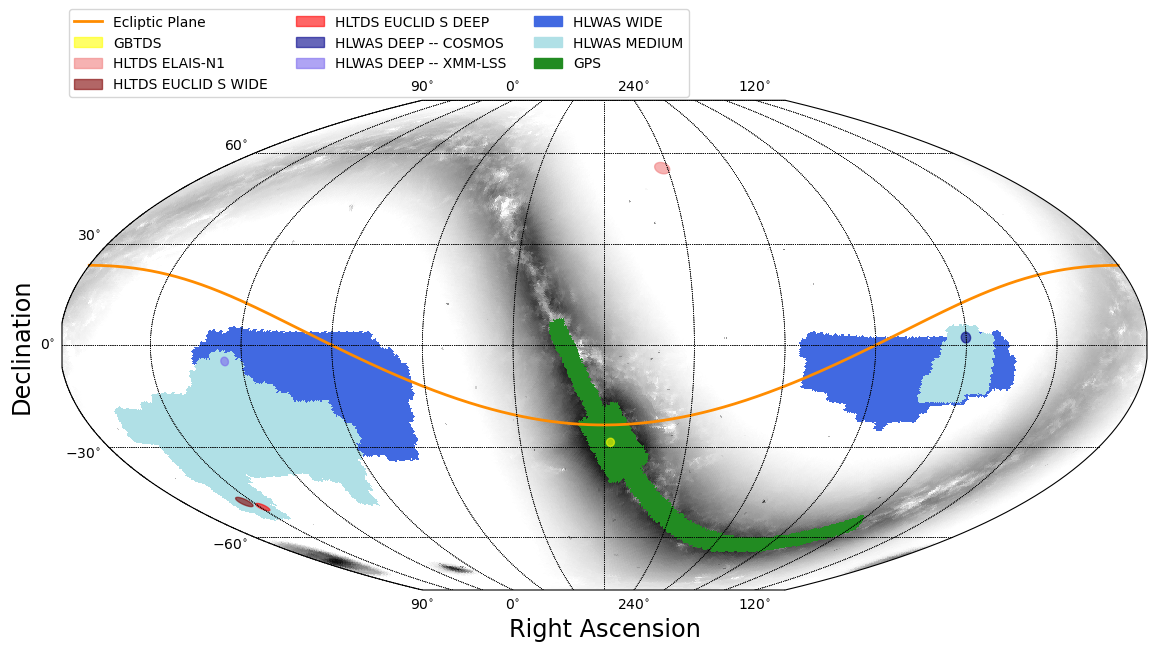}
\caption{Equatorial projection of the footprint of the HLWAS 
wide tier (light blue) medium tier (dark blue), and deep tier (lavender and deep blue ovals).  For context, this figure also shows the location of High-Latitude Time Domain Survey fields, the Galactic Bulge Time Domain Survey, and the Galactic Plane Survey (colors in legend).  
The total footprint is here overlaid on a background stellar density from Gaia. The orange line marks the ecliptic plane.  
}
\label{fig:skymap}
\end{figure*}

Figure~\ref{fig:skymap} shows the footprint of the HLWAS in an equal-area, equatorial projection, which also shows the fields of the GBTDS, the HLTDS, and the Galactic Plane Survey \citep{GalacticPlane2025}.  The HLWAS is divided into two disjoint fields, in the northern and southern Galactic caps.  Several considerations drove the selection of the survey footprint.  The most important among these are (i) to be far from the Galactic plane, to minimize dust extinction and crowding, and (ii) to lie within the LSST footprint, so that optical band coverage from LSST is available.  Two other considerations, pushing in opposite directions, are to avoid the ecliptic, where the sky brightness is highest, and to maximize area accessible from northern hemisphere facilities while remaining within the confines of LSST.  Within the northern and southern fields, the placement of the medium tier is guided largely by the combined goals of minimizing dust extinction and maximizing distance from the ecliptic plane.

\begin{figure}
\includegraphics[width=\columnwidth]{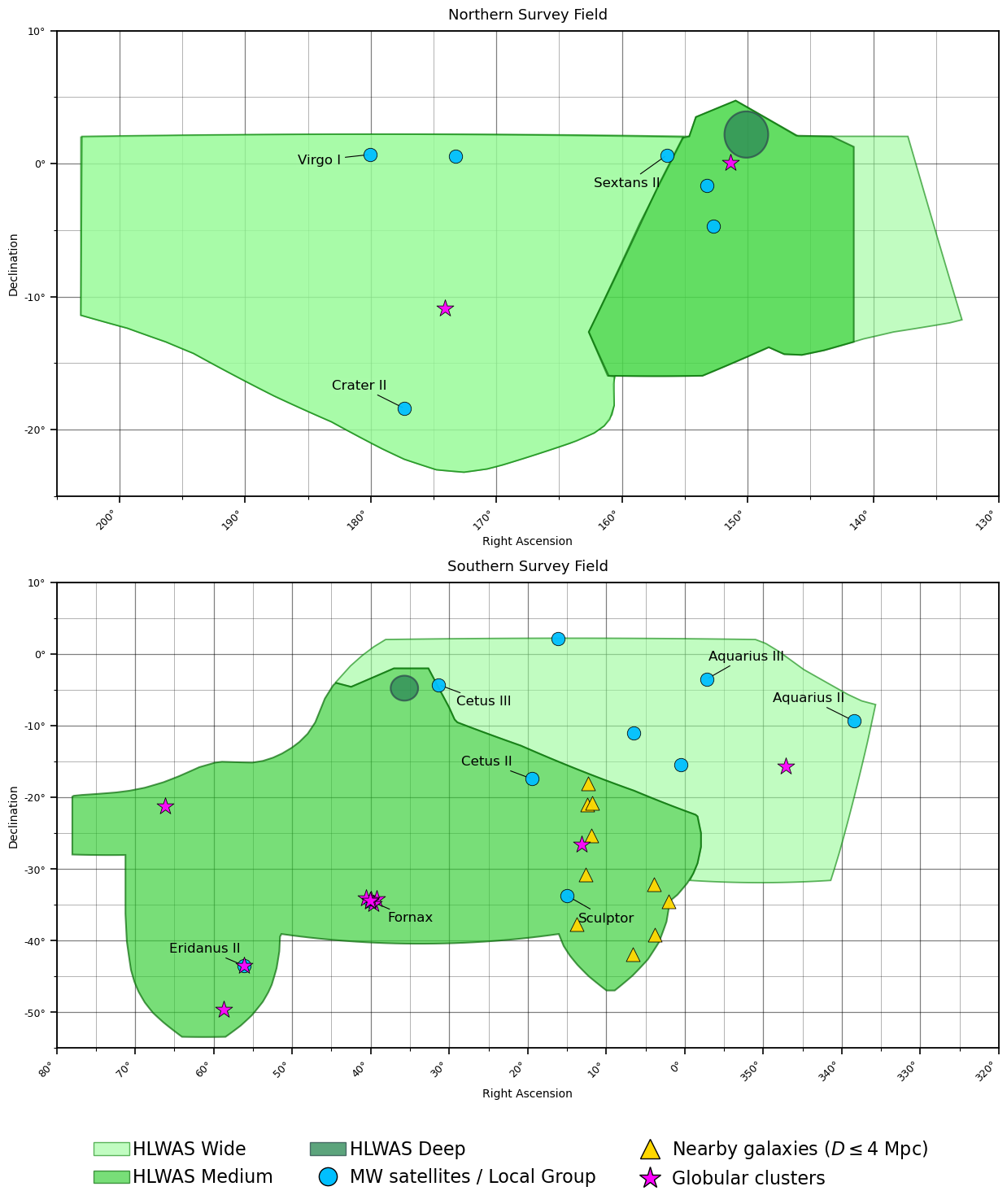}
\caption{Boundaries of the HLWAS fields in the northern (top) and southern (bottom) Galactic cap
northern (left) and southern (right) HLWAS fields, showing the locations of the wide (lightest green), medium (darker green), and deep (darkest green) tiers.  Symbols show the locations of globular clusters (red stars), Milky Way satellites (blue circles), and other galaxies within 4 Mpc (orange triangles). Note that the area represented in the lower panel is larger than that in the upper panel.
}
\label{fig:footprint2}
\end{figure}

\begin{figure*}
\plotone{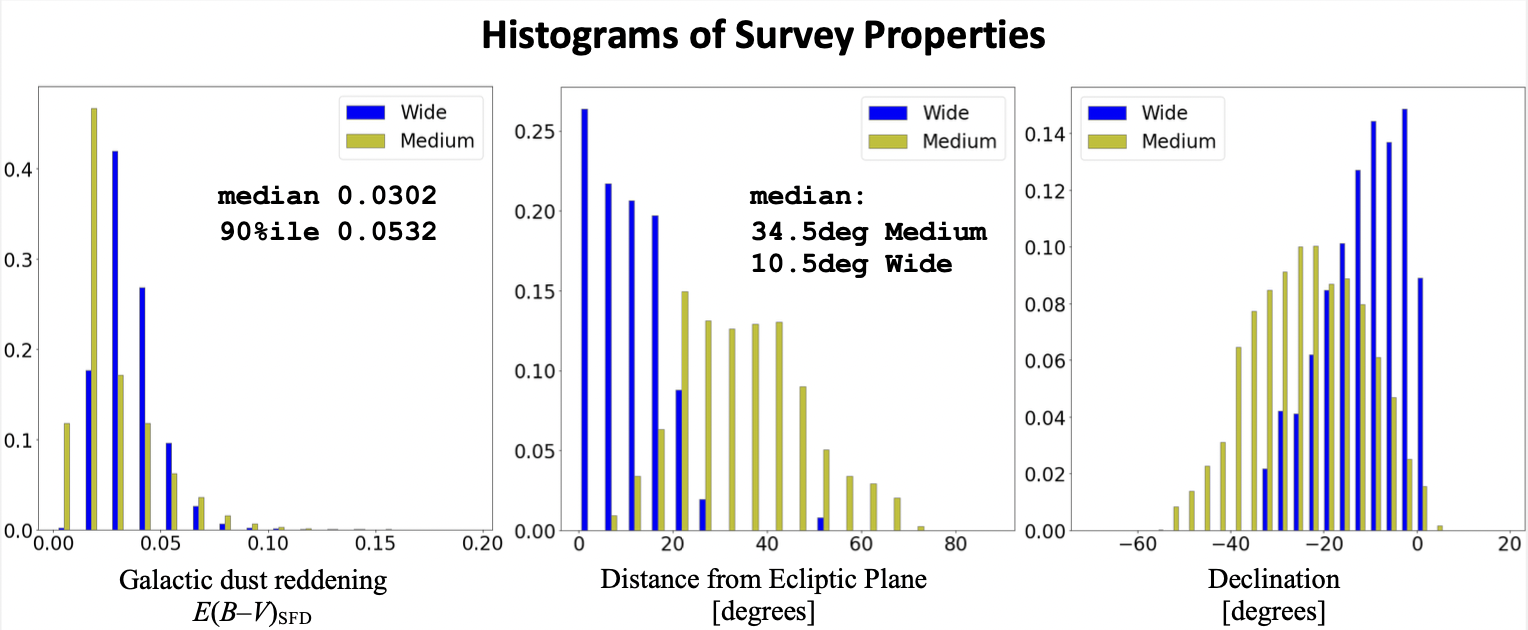}
\caption{Histogram of Galactic reddening (left), ecliptic latitude (middle), and declination (right) for the medium and wide tiers.
}
\label{fig:properties}
\end{figure*}

Figure~\ref{fig:footprint2} shows the (RA, dec) boundaries of the northern and southern fields in greater detail, with the locations of globular clusters, Milky Way satellites, and brighter galaxies within 4 Mpc marked.  \cite{Sanderson26} present comprehensive tables and figures of nearby galaxies, star clusters, and stellar streams in the footprints of the HLWAS and other Roman surveys.\footnote{Following a change in the survey footprint, the following objects from tables 4, 5, and 8 of the Sanderson paper are no longer within they survey footprint: (Table 4 - MW satellites/Local Group) Pictor I, Leo V, SexB; (Table 5 - Nearby galaxies) KK258, NGC7793; (Table 8 - Globular clusters) NGC 7709, Palomar 12. }
Figure~\ref{fig:properties} shows the distribution of dust reddening, ecliptic latitude, and declination in the medium and wide tiers.  Table~\ref{tbl:coverage} lists the survey area that satisfies a number of different criteria, including the overlap with \euclid, with the DE hemisphere of eROSITA, and with the extended cluster survey and SZ survey of the South Pole Telescope (SPT-ECS, SPT-SZ).    In addition to more than doubling the total survey area, the wide tier substantially increases the high declination area accessible to northern telescopes, and it significantly increases the area of overlap with other extragalactic surveys.

\begin{table}
\caption{Survey area satisfying a variety of constraints. The reddening is based on the \citet{1998ApJ...500..525S} maps. The Euclid footprint is based on the RSD\_2026A survey definition \citep{Euclid_MOCD_C}. The South Pole Telescope survey polygons are as defined in \citet{2020ApJS..247...25B}. All values are in square degrees.}
\begin{tabular}{lrrr}
Property & \!\!\!Medium & Wide & Total \\
\hline
Northern Galactic Cap      &   313 &   982 &  1294 \\
Declination $>-20^\circ$   &   823 &  1959 &  2782 \\
Declination $>-25^\circ$   &  1186 &  2093 &  3279 \\
Declination $>-30^\circ$   &  1528 &  2172 &  3699 \\
$>10^\circ$ from Ecliptic  &  2260 &  1115 &  3375 \\
$>20^\circ$ from Ecliptic  &  2025 &   220 &  2245 \\
$>30^\circ$ from Ecliptic  &  1427 &     0 &  1427 \\
$>40^\circ$ from Ecliptic  &   876 &     0 &   876 \\
$>50^\circ$ from Ecliptic  &   340 &     0 &   340 \\
$E(B-V)<0.025$             &  1435 &   387 &  1822 \\
$E(B-V)<0.050$             &  2086 &  1900 &  3986 \\
$E(B-V)<0.100$             &  2271 &  2192 &  4463 \\
\hline
\multicolumn4c{Overlap with other surveys}\\
Euclid                     &  2087 &   368 &  2455 \\
eROSITA-DE hemisphere      &   379 &  1217 &  1596 \\
SPT-SZ                     &   189 &     0 &   189 \\
SPT-ECS                    &  1271 &   240 &  1511 \\ \hline
Total                      &  2283 &  2199 &  4482 \\
\end{tabular}
\label{tbl:coverage}
\end{table}

For the deep tier, the HLWAS has adopted the two LSST deep drilling fields that are accessible to northern hemisphere facilities, COSMOS and XMM-LSS.  Deep LSST photometry is needed to match the deep \ngrom photometry, and northern hemisphere accessibility is essential for photo-$z$ spectroscopic calibration and desirable for many of the broader science applications of deep-tier data.  In particular, the Subaru Prime Focus Spectrograph (PFS) and DESI are two of the primary resources for spectroscopic observations to support photo-$z$ calibration.  The COSMOS field has the most extensive redshift calibration data presently available, from spectroscopic surveys and narrow-band imaging surveys, which will play a central role in photo-$z$ calibration early in the mission.  Dedicated PFS programs are expected to provide richer calibration data over time (see Section~\ref{sec:photoz}).  

\subsection{Medium tier} \label{sec:medium}

The medium tier is the core of the HLWAS, requiring 233 days of imaging and 163 days of spectroscopy, totaling 76\% of the HLWAS total time allocation. The high-resolution 3-band imaging from \ngrom, in combination with 6-band optical imaging from LSST and the \ngrom grism spectroscopy, will enable a wide range of extragalactic and Galactic science.  For weak lensing, the 3-band imaging (relative to single-band imaging) offers better photo-$z$ estimates, better correction for chromatic shape-measurement biases, higher source density in the combined data, and internal cross-checks and systematics calibration from comparing shear correlations in each individual band to cross-correlations between bands.  Cross-correlation with the spectroscopic survey will be valuable for clustering calibration of photo-$z$ distributions and for localizing contributions to cosmic shear signals.

Medium-tier imaging will be executed in two passes at different roll angles. In each pass, a given point on the sky will be observed up to three times in three 107 sec exposures, which are dithered by approximately one chip width in the scan direction and approximately the chip gap width in the perpendicular direction.\footnote{The dither pattern is the  LINEGAP3\_3 dither pattern documented at \url{https://roman-docs.stsci.edu/roman-instruments/the-wide-field-instrument/observing-with-the-wfi/wfi-dithering}.}  The combination of two passes and three dithers allows reconstruction of fully sampled images, and it means that most points within the survey area are covered by between four and six exposures despite chip gaps.  The use of large vertical dithers makes the survey more homogeneous in the presence of small chip-to-chip variations.  The image combination tools developed by the HLIS PIT, based on the methods introduced by \cite{Rowe2011}, are described in a series of recent papers \citep{Hirata2024, Yamamoto2024, Cao2025, Cao2026a}.  We are continuing to explore algorithms that can create fully sampled, uniform-PSF images with greater computational efficiency and a wider range of input image geometries \citep{Cao2026c,Cao2026d,Cao2026e}.  

\begin{figure}
\plotone{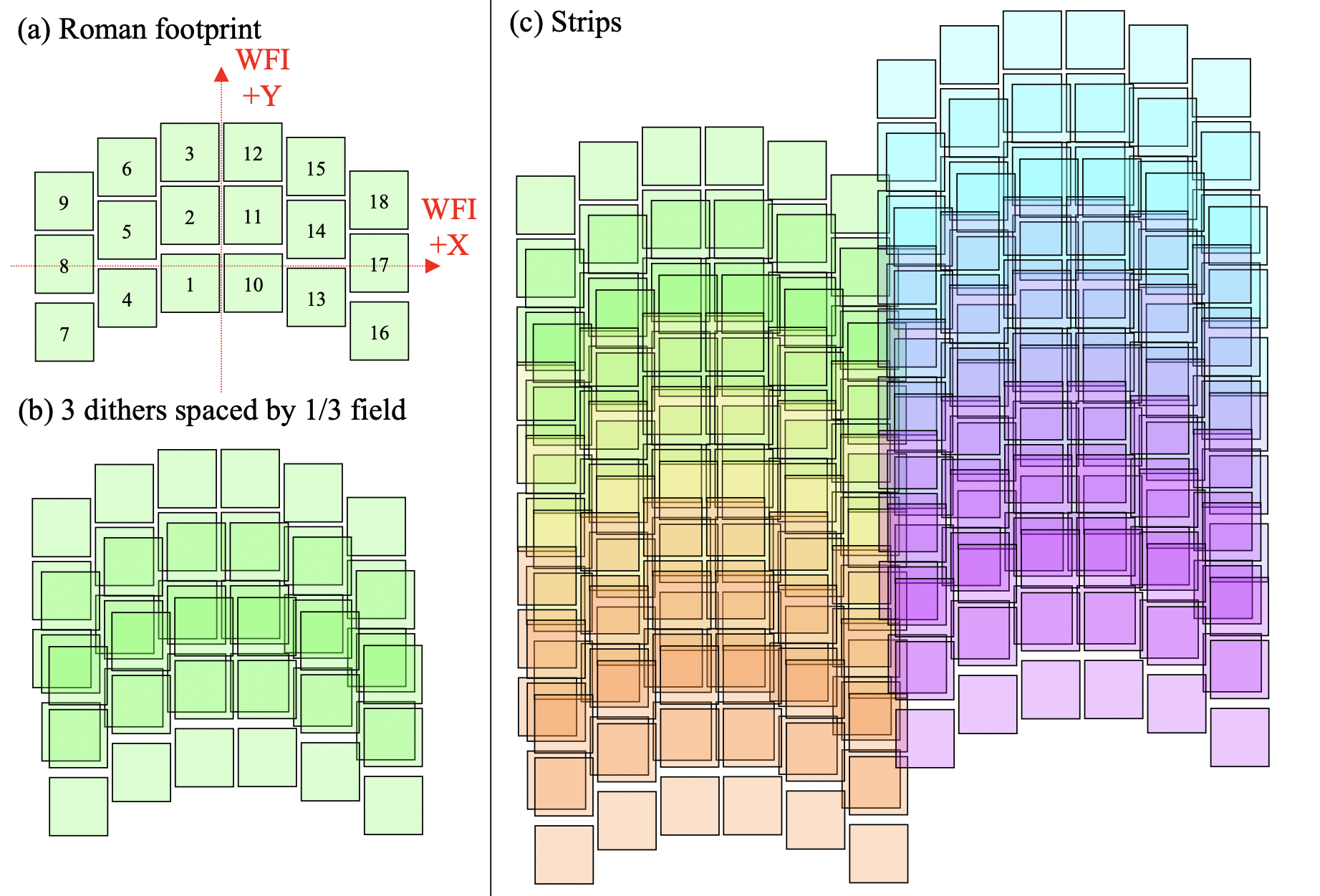}
\caption{
Schematic of the dither and sky tiling pattern within each pass of the sky.  Panel (a) indicates
the Wide Field Instrument coordinate system and chip numbering; the +Y direction is ``up.''  Successive exposures are dithered by about 1/3 field (roughly one chip width) in the +Y direction with small horizontal and vertical shifts to cover chip gaps (b).  A succession of these exposures traces out a strip on the sky, and after covering a sufficient number of fields, a large slew starts a new strip at the next +X position (c).  A second pass 4-6 months later would cover the same fields at a relative roll angle of 167$^\circ$.
}
\label{fig:ditherpattern}
\end{figure}

Figure~\ref{fig:ditherpattern} illustrates the tiling strategy for a single pass.\footnote{This figure is taken from the \citepalias{rotac2025} report, and the dither pattern differs slightly from the LINEGAP3\_3 pattern that will be implemented for the HLIS.}  The second pass is executed at a relative roll angle of 167$^\circ$, which allows scheduling 4-6 months later, enables removal of correlated noise stripes through image de-striping, \citep{Laliotis2026} and diminishes moir\'e patterns in coverage that would arise with a 180$^\circ$ roll angle change. 
An extra year could be inserted between passes, but this slows completion of the survey at the level needed for fully sampled image reconstruction.  

In the current implementation, the basic unit of observation is a ``segment,'' a mosaic of $6\times 3$ tiles, scanned first in the +Y direction, then in the -Y direction after a horizontal (+X) shift, then in the +Y direction after a second horizontal shift.  Each tile is observed at three dither positions, and the mosaic covers an area that is approximately $142 \times 142$ arcsec$^2$ (5.6\sqdeg), with a total observing time of about 2.25 hours including overheads.  A small fraction of pixels in the overlap between successive stripes (after a +X shift) would cover the same points on the sky with a typical time separation of $\sim 40$ minutes.  The segment structure allows considerable flexibility in the scheduling over larger regions, to accommodate the many constraints on interleaving Roman's surveys. A plausible strategy during long intervals of HLIS observing would be to cover six segments in a given filter, then return $\sim 14$ hours later to cover the same area in the next filter.  While the HLIS is not optimized for time domain or moving object science, some interesting studies may be possible by making use of the time intervals between dithered exposures ($\sim 2$ mins), successive stripes ($\sim 40$ mins), successive filters ($\sim 14$ hours), and successive passes ($\gtrsim 5$ months).  Note, however, that there is no set size for the number of a segments in a single pass, so the ``$\sim 14$ hour'' interval could be different and highly variable.

\begin{figure}
    \includegraphics[width=3.25in]{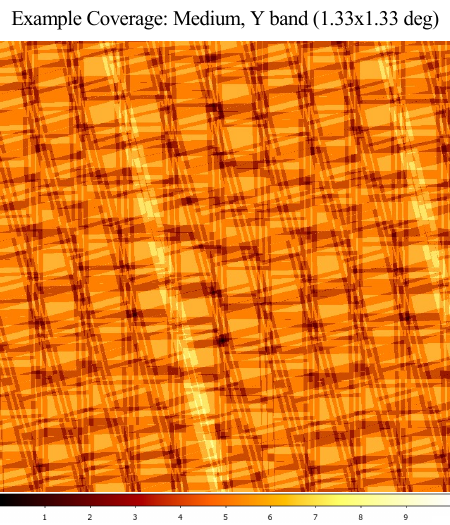}
    \caption{Coverage map for a representative patch of the medium tier. The color bar represents the number of exposures that cover a given point on the sky. 
    }
    \label{fig:coverage}
\end{figure}

\begin{figure}
    \includegraphics[trim={0cm 0cm 1.25cm 0cm}, clip=true, width=3.25in]{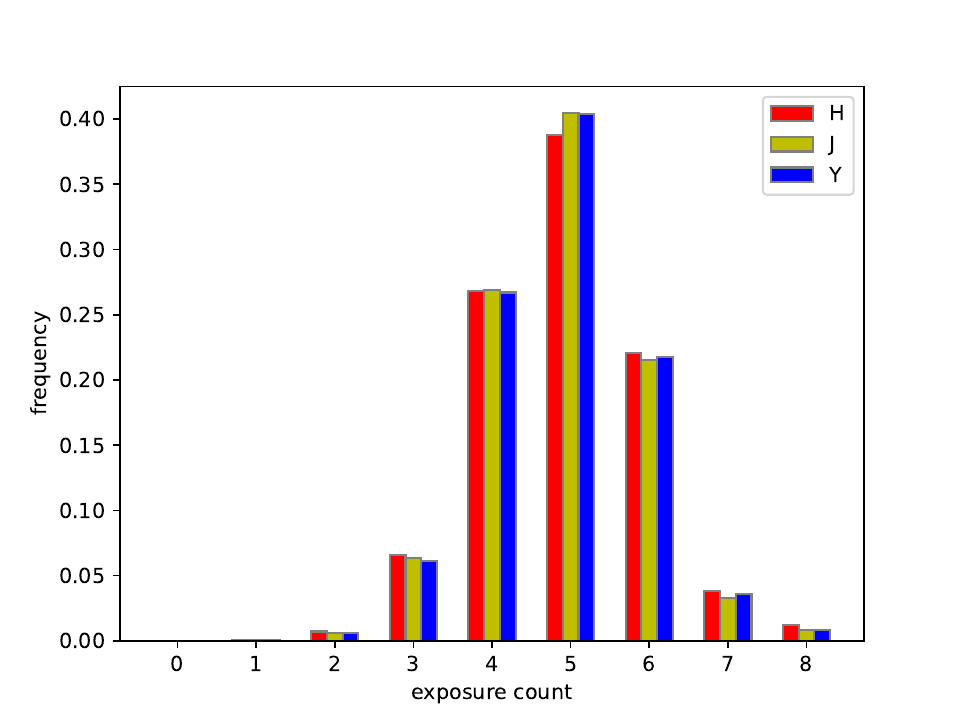}
    \caption{Histogram of the fraction of survey area covered by $N_{\rm exp}$ exposures in the medium tier. 
    }
    \label{fig:nexp}
\end{figure}

Figure~\ref{fig:coverage} illustrates the coverage map of a representative survey region.  Because of chip gaps, the number of exposures $\Nexp$ covering any given point on the sky is quite variable.  Figure~\ref{fig:nexp} shows a histogram of $\Nexp$, the fraction of the survey area observed in different numbers of exposures.  While some pixels will suffer cosmic ray hits, the continuous readout of near-IR arrays means that a cosmic ray rarely removes an entire exposure even for a single pixel.  Similarly, data can be interpolated over occasional bad pixels.  We therefore expect chip gap coverage to be the main source of depth inhomogeneity on small scales, with ecliptic latitude and dust extinction variations playing a role on large scales.  While our shear calibration method should remove noise biases in weak lensing measurements (see Section~\ref{sec:shear}), the sensitivity variations will be a source of potential systematics for galaxy clustering measurements, since even if one imposes a uniform source magnitude limit there are biases in number counts that depend on the noise level.  Developing strategies that mitigate the impact of noise biases without discarding a substantial fraction of the survey data is an important challenge.  

\begin{figure}
    \includegraphics[width=3.3in]{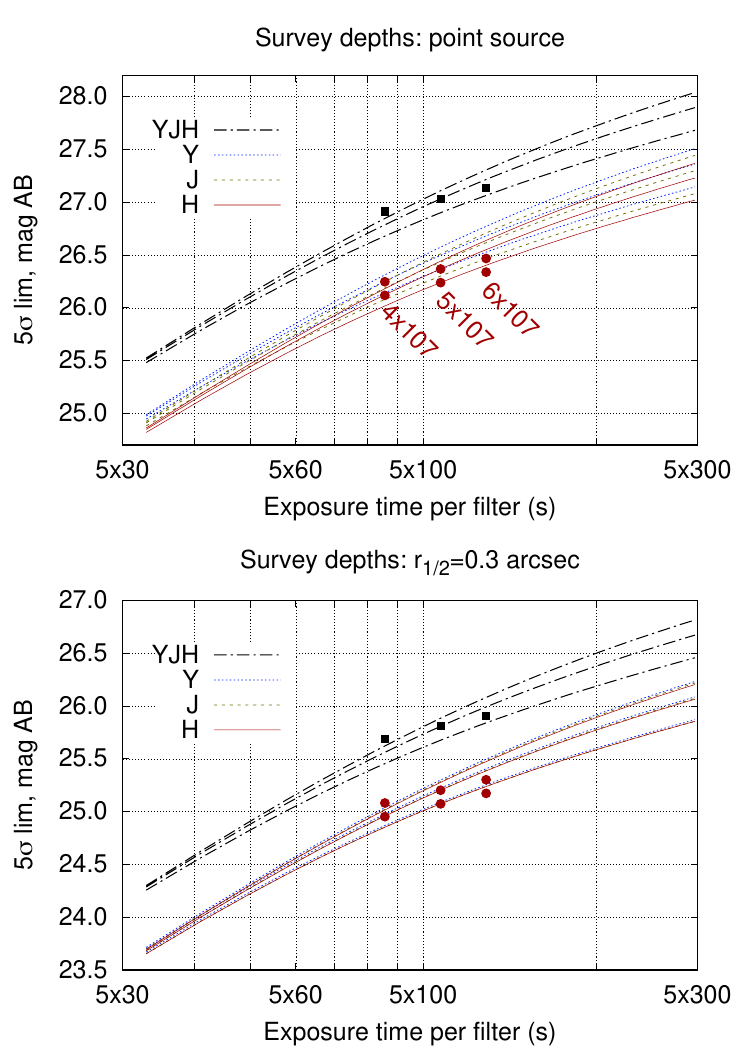}
    \caption{Limiting magnitude (5$\sigma$) for a point source (top) and an exponential $\rhalf=0.3^{\prime\prime}$ source (bottom) as a function of exposure time in the Y, J, H bands and their combination (YJH). Each curve is shown at $60^\circ$ (top), $30^\circ$ (middle), and $0^\circ$ (bottom) Ecliptic latitude.  Filled circles show the values corresponding to $\Nexp = 4$, 5, 6 for H at $30^\circ$ (typical of the medium tier) and for H at $0^\circ$ (typical of the wide tier); squares show the combined YJH depth for the medium tier. The $\Nexp=4$ and 6 points do not lie exactly on the curve because splitting the same exposure time across more exposures incurs a read noise penalty.}
    \label{fig:maglim_vs_nexp}
\end{figure}

Figure~\ref{fig:maglim_vs_nexp} shows the $5\sigma$ limiting magnitude for a point source and for an $r_{1/2}=0.3^{\prime\prime}$ extended source as a function of exposure time at three representative ecliptic latitudes, for Y, J, H, and for a sum of the three bands.  Table~\ref{tbl:sourcedensity} provides estimates of the effective weak lensing source densities.  In each band or band combination we have applied a magnitude cut corresponding to signal-to-noise ratio $\SNR \geq 18$ for
$\Nexp=5$, evaluated at the reference EL ($0^\circ$ for Wide and $30^\circ$ for Medium; the median values are $10.5^\circ$ and $34.5^\circ$, respectively).  Over the 2283 deg$^2$ survey area we estimate 240 million weak lensing shape measurements in H-band and 340 million in Y+J+H.  Cumulative galaxy counts are approximately proportional to $1/{\rm flux}$ (${\rm d}\log N/{\rm d}m \sim 0.4$), so source densities and cumulative counts would be higher by a factor $\sim 1.8$ at $\SNR \geq 10$.

\begin{table}
\caption{Effective source densities for weak lensing shape measurements in the Y, J, H bands and their combination, for $\Nexp=5$ and $\texp=107\,$sec per exposure.  Our adopted cuts for source galaxies are $\SNR\geq 18$ AND ellipticity uncertainty $\sigma_e<0.2$ per component AND resolution factor $>0.4$ (in \citealt{2002AJ....123..583B} conventions). Values are computed at $\EL=30^\circ$, typical of the medium tier, with an additional line for H-band at $\EL=0^\circ$, characteristic of the wide tier.} 
\begin{tabular}{lcrr}
Latitude & Band & $n_{\rm eff}$ & $z_{\rm med}$ \\
 & & ~[arcmin$^{-2}$]\!\!\!\! & \\
\hline
 & Y & 22.8 & 0.77 \\
$\EL=30^\circ$ & J & 26.2 & 0.91 \\
 & H & 28.7 & 0.97 \\
 & Y+J+H & 40.8 & 1.01 \\
\hline
$\EL=0^\circ$ & H & 26.3 & 0.95 \\
\end{tabular}
\label{tbl:sourcedensity}
\end{table}

\subsection{Wide tier} \label{sec:wide}

The wide tier covers 2199\sqdeg with the same exposure time and tiling pattern as the medium tier but in H-band only.  There is no grism spectroscopy in the wide tier.  Wide tier observations require 78 days, about 15\% of the total HLWAS time allocation.  This 15\% investment more than doubles the area of high-latitude sky with near-IR imaging at \ngrom's space-based resolution.  All of this area lies within the LSST footprint, so optical and optical$-$H colors are available even though near-IR colors are not.  The high-resolution imaging and near-IR wavelength coverage notably enhances the scientific power of LSST data within the wide tier footprint for a variety of purposes, including deblending, star-galaxy separation, photometric redshifts, and identification and classification of unusual objects.

The footprint and depth statistics of the wide tier have already been shown in Figures~\ref{fig:skymap}-\ref{fig:maglim_vs_nexp} and Table~\ref{tbl:coverage}.  Because more of the wide-tier area is close to the ecliptic, the depth is slightly shallower than that of the medium tier, a difference of $\sim 0.2$ mag at the two median ecliptic latitudes.  We expect 210 million H-band shape measurements ($\SNR\geq 18$) in the wide tier, compared to 340 million Y+J+H shape measurements in the medium tier.  Chromatic bias will be a more significant challenge for shape measurements in the wide tier, though it can still be mitigated using LSST+\ngrom colors \citep{Berlfein2025,Berlfein2026}.  Photo-$z$ precision will be lower than in the medium tier, though we anticipate that LSST+\ngrom photometry will still allow definition of tomographic bins with well understood redshift distributions (see \S\ref{sec:photoz}).

Other programs may build off the wide tier to increase \ngrom's sky coverage, either as general astrophysics surveys during the prime mission or in an extended mission continuing after 2031.  If weak lensing is a goal of such extended surveys, then there is value to adopting the same tiling strategy as the HLIS.  The 107 sec exposure time is near the maximum in terms of objects detected per unit observing time (Figure~\ref{fig:ngal_vs_texp}), but a somewhat shorter exposure can yield more area without a severe overhead cost \citep{Han2026}.  Another potential extension is to reimage the HLWAS footprint during an extended mission to enable proper motion measurements for stars several magnitudes fainter than the Gaia limit \citep{McKinnon2026}.

\subsection{Deep tier} \label{sec:deep}

\begin{figure}
    \includegraphics[width=3.25in]{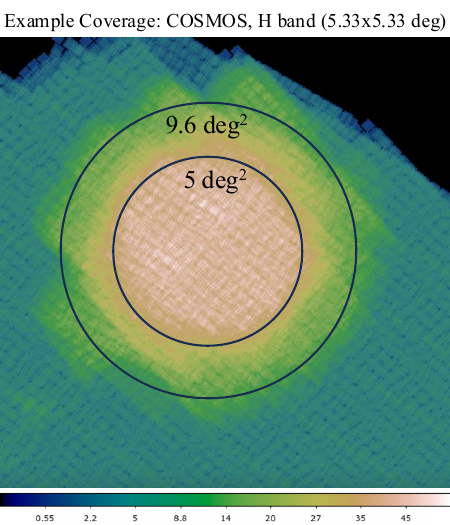}
    \caption{Coverage map (showing number of exposures) for one patch of the deep tier (COSMOS field). Note that this is embedded in the medium tier ($\sim 5$ exposure region) and is near the survey edge (where the Roman field of view shape is visible). The bullseye shows circles with area 5 deg$^2$ (inner) and 9.6 deg$^2$ (outer), corresponding to the nominal area of the ultra-deep and deep coverage of COSMOS. This plot was generated from the CCS definition report tiling, and the pointings may differ in detail from the final placement.
    }
    \label{fig:coverageDeep}
\end{figure}

The deep tier provides essential calibration and test data for the imaging and spectroscopic components of the HLWAS.  It requires 33 days of imaging and 13 days of spectroscopy, totaling 9\% of the HLWAS time allocation.  For many science applications, the depth and filter coverage of the deep tier will make it the most valuable component of the HLWAS.  Compared to CANDELS-Wide \citep{Grogin2011,Koekemoer2011}, the \ngrom deep tier is 0.5 mag deeper in H-band and $\sim 90\times$ larger in area.  Compared to 3-d HST \citep{Momcheva2016}, the grism component of the deep tier is similar in limiting emission-line flux and $\sim 110\times$ larger in area.  Deep tier imaging will be carried out in the Z089, Y106, J129, H158, F184, K213, and W146 filters, with an exposure time that yields an H-band magnitude limit 1.1 mag deeper than the medium tier.  Because of the wide bandpass, the W146 imaging will have the greatest sensitivity to faint objects, and the deep-tier data will provide a valuable testbed for potential W146 surveys over larger areas.  A 5\sqdeg ``ultra-deep'' subset of the deep-tier area will be further imaged to reach a limit 1.7 mag fainter than the medium tier in Y106, J129, and H158.  

Tiling for the deep tier will use the same dither pattern as the medium tier but with five passes at five roll angles and a longer, 295 sec exposure time that reduces overhead and read noise.   
With intermediate readouts, it will be possible to exactly mimic the 107 sec exposures of the medium tier where needed for tests.  The ultra-deep subset will be imaged with a further ten passes in Y, J, H, with the same roll-angle distribution as the rest of the deep tier.  Figure~\ref{fig:coverageDeep} shows a coverage map for a representative patch of the deep tier.  Because of the larger number of passes, coverage is much more homogeneous than for the medium tier (Figure~\ref{fig:coverage}).  Note that the deep tier area is also observed in the medium tier, so $\sim 5$ of the exposures in the coverage map are 107 sec, while the others are 295 sec.  Figure~\ref{fig:maglims} shows the $5\sigma$ point source limiting magnitudes in all bands for $\Nexp=15$ at the ecliptic latitude ($-9^\circ$) of the COSMOS field.  

\subsection{Scheduling} \label{sec:schedule}

\begin{figure}
\includegraphics[width=\columnwidth]{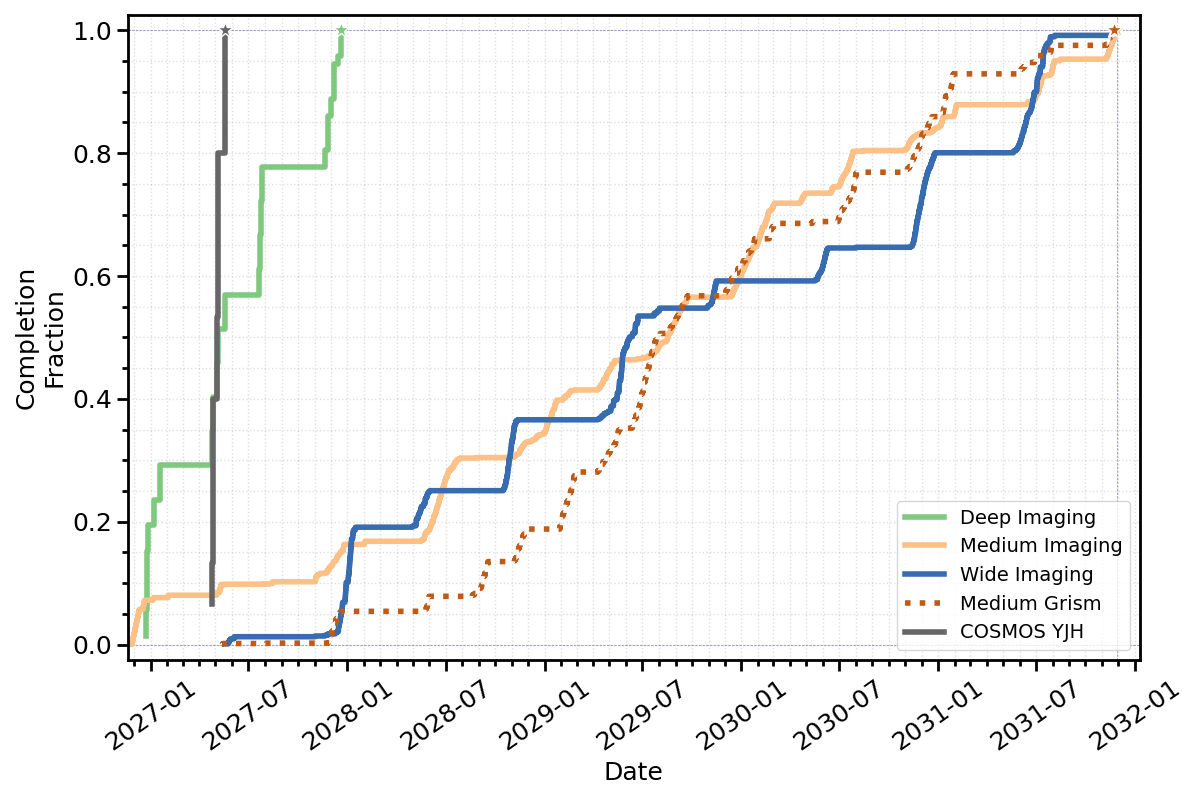}
    \caption{Cumulative fraction of the deep tier (green), medium tier (orange), and wide tier (blue) imaging completed over time.  For the deep tier, the black curve separately shows the completion fraction of YJH imaging of the COSMOS field, which is executed in mid-2027.  The dotted red curve shows the completion fraction of medium tier grism observations.  This forecast is based on a specific realization of the \ngrom schedule and is subject to change.}
    \label{fig:schedule}
\end{figure}

Scheduling of \ngrom observations is complex for a number of reasons.  While an L2 orbit allows much higher observing efficiency than a low-earth orbit like Hubble's, the accessible sky in the field of regard still changes throughout the year because of the need to keep the telescope and instruments shielded from the sun.  The GBTDS and HLTDS both have demanding timing constraints: during the six 72-day seasons of the GBTDS, \ngrom will observe the bulge fields almost continuously, and during the two-year duration of the HLTDS it will return to the supernova fields every five days. The coronagraph technology demonstration program will involve 90 days of observations in the first 18 months of operations.  General astrophysics surveys must be integrated into the schedule once they are selected.  An example of a notional five-year schedule appears in Figure~2 of the \citepalias{rotac2025} report.

Figure~\ref{fig:schedule} shows the anticipated progress of each of the HLWAS components as a function of time, based on the current preliminary schedule.  We emphasize that this schedule could change, perhaps substantially, for many different reasons, including post-launch evaluation of observatory performance and the constraints of new GAS programs.  
Scheduling of early HLWAS observations will prioritize the deep tier, as the deep tier provides essential calibration data for the medium and wide tiers.  The current schedule allows completion of YJH imaging of COSMOS by August 2027 and completion of all seven bands and grism spectroscopy of both fields by March 2028.  Medium tier observations will also begin in 2027, and medium tier observing will be prioritized over wide tier imaging until the medium tier is mostly complete. The additional passes for the ultra-deep imaging of the COSMOS field in the deep tier will reach half depth in the second year, and be completed in early 2031.

The Medium and Wide tiers are divided into hundreds of so-called segments, each consisting of a {5.6}-\sqdeg mosaic. Each segment will be observed in one filter at a time, and the segments can be scheduled independently of one another. In practice, we expect some adjacent segments or different filters to be observed sequentially, but this is not guaranteed. The second pass would be scheduled 4–6 months later (see Section~\ref{sec:medium}). However, this observing strategy may be changed over the course of the survey, and there will be variations to accommodate other observing programs as needed.  

\section{Photometric Redshifts} \label{sec:photoz}

Many applications of the HLIS will require photometry-based estimates of galaxy redshifts, i.e., photo-$z$'s.  For studies of galaxy clustering and weak lensing, one divides galaxies into tomographic bins, minimizing overlap in their redshift distributions to the extent feasible.  In these applications, it is essential to have accurate knowledge of the redshift distribution $n_j(z)$ in each tomographic bin $j$, but it is not essential that individual galaxy photo-$z$'s be precise.  For many other applications, including galaxy cluster identification, galaxy evolution, and transient studies, it is desirable to have a photo-$z$ estimate for each individual galaxy, along with accurate knowledge of each $i^\mathrm{th}$ galaxy's redshift probability distribution $p_i(z)$.  Broadly speaking, these latter science cases are more sensitive to the scatter of individual object photo-$z$'s and the fraction of catastrophic outliers, rather than strict requirements on the bias of ensemble redshift distributions.
For creating and calibrating ensemble redshift distributions $n_j(z)$ (see Section~\ref{sec:photoz_ensemble}) and estimating individual object photo-$z$s (see Section~\ref{sec:photoz_individual}), we will use the Redshift Assessment Infrastructure Layers (RAIL) software library \citep{RAIL2026}, which integrates many photo-$z$ methods into a consistent software framework.  RAIL was developed by the Rubin LSST Dark Energy Science Collaboration (DESC), drawing on experience from Stage III weak lensing surveys.  It is designed to be applicable to a variety of ongoing and future surveys.

Our approach to photo-$z$ estimation relies on the availability of LSST $ugrizy$ imaging, in addition to \ngrom YJH imaging in the Medium Tier and \ngrom H imaging in the Wide Tier.  We will create galaxy catalogs that have LSST fluxes for \ngrom-detected galaxies using \texttt{slimfarmer} \citep{To2026}, which efficiently implements the forced photometry approach implemented previously in \texttt{The Tractor} \citep{Lang2016} and \texttt{The Farmer} \citep{Weaver2023}.   We will also calculate LSST fluxes of Roman-detected galaxies using {\sc Metadetection}, as discussed in Section~\ref{sec:shear} below.  

\subsection{Calibration data}
\label{sec:photoz_specdata}

Spectroscopic calibration samples, which provide ``ground truth'' (spec-$z$) redshifts for a small subset of the photometric sample, play an indispensable role in calibrating $n_j(z)$ and $p_i(z)$ estimates.  We expect both ensemble $n_j(z)$ redshift distributions and individual galaxy $p_i(z)$ distributions to improve substantially over the lifetime of the \ngrom mission as spectroscopic calibration samples become larger and more representative of the photometric sample.  In addition to direct spectroscopic calibration, internal calibration can constrain parameterized models of $n_j(z)$ and $p_i(z)$ using clustering and weak lensing measurements themselves.  A powerful variant of this approach uses the clustering cross-correlation between photometric galaxies and a spectroscopic survey spanning the same area of sky and redshift range \citep{Newman2008, Matthews2010, Menard2013}; crucially, the spectroscopic survey for clustering calibrations does not need to reach the depth of the photometric sample or span the full range of colors.

Photo-$z$ calibration efforts will focus on the two 9.6\sqdeg deep tier fields, which have been chosen in part because of the availability of calibration data from spectroscopic and many-band photometric surveys.  For early analyses, we will rely on currently available spectroscopic calibration datasets, including the compilation of 488,000 spec-$z$'s in the extended COSMOS field \citep{Khostovan2026}.
However, existing spec-$z$ datasets do not fully cover the color--magnitude--redshift space of expected Roman photometric samples, especially at faint NIR magnitudes and $z > 1.5$ \citep{Masters2015, Masters2017, Khostovan2026}.  This spectroscopic incompleteness impacts measurements of both ensemble redshift distributions and individual object photo-$z$'s, so mitigation approaches will be required. 

Over the course of the Roman mission, we anticipate additional spectroscopic calibration data becoming available from the Roman HLSS, from deep surveys with DESI \citep[e.g., ][]{Dey2026}, and from Roman--Subaru synergistic observations with the PFS spectrograph.  In the latter case, the Subaru-PFS/Roman (SuPR) Deep survey\footnote{\url{https://www.ir.isas.jaxa.jp/Roman/priority/Roman_Subaru_Synergy_Report_Released.pdf}} 
would utilize approximately 40 nights of PFS observations to obtain around 20,000 unique redshifts in the COSMOS and XMM-LSS fields down to ${\rm H}=24.5$, without using color-based selections.  A representative sample of this magnitude would  drastically reduce the reliance on mitigation approaches for photo-$z$ biases. That being said, we do not expect to have samples with $> 90\%$ redshift completeness to the ${\rm H}\approx 24.5$ magnitude limit of the HLIS weak lensing sample even by the end of the prime mission.  

\subsection{Ensemble Redshift Distributions and tomographic binning}\label{sec:photoz_ensemble}

\begin{figure}
\plotone{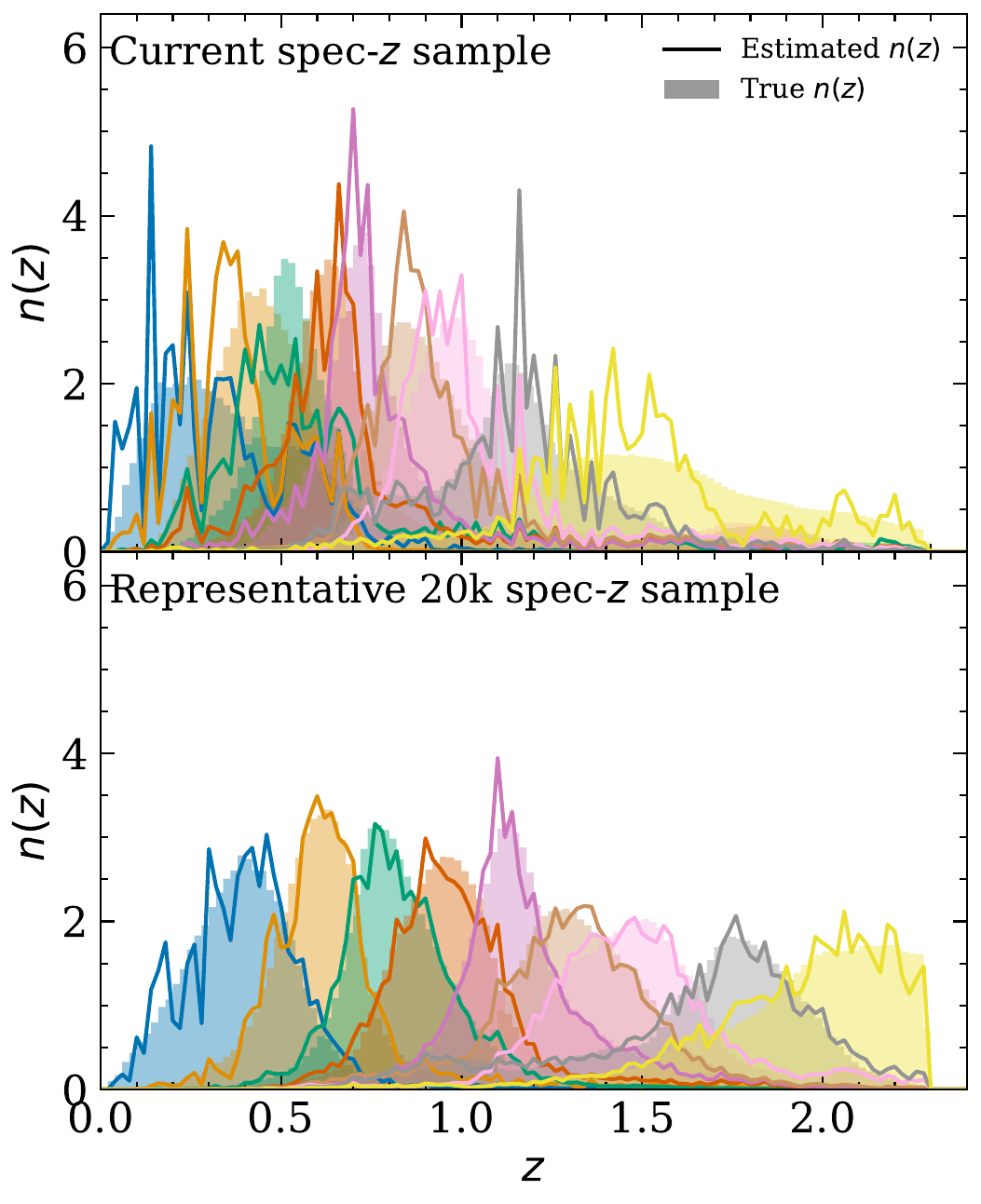}
    \caption{Simulations of the ensemble redshift distribution calibration, assuming a spec-$z$ calibration sample similar to existing data in the COSMOS field (top) or a representative sample of 20k redshifts over the two 9.6\sqdeg fields of the HLIS deep tier (bottom), which is the goal of the SuPR calibration program described in Section~\ref{sec:photoz_specdata}.  In each case, galaxies are assigned to nine tomographic bins, the solid line represents the SOMPZ estimate of the redshift distribution $n_j(z)$, and the semi-transparent histogram of the same color represents the true redshift distribution of the same wide-field galaxy population.  The figure is adapted from \cite{zhen26}.}
    \label{fig:photoz2}
\end{figure}

To estimate ensemble redshift distributions, we adopt the SOMPZ\footnote{\url{https://github.com/Roman-HLIS-Cosmology-PIT/Roman-SOMPZ}} method developed for DES \citep{Myles2021,Campos, Yin2025}, as implemented in the RAIL package \citep{RAIL2026}; see Fig.~D1 of \cite{To2026} for an overview. SOMPZ uses self-organizing maps \citep[SOMs;][]{Kohonen1982} to compress high-dimensional galaxy color spaces into a two-dimensional grid of cells, with each cell grouping galaxies with similar observed colors. It then constructs a mapping between the Roman--Rubin color spaces of the wide-area survey, comprising the HLIS Medium and Wide tiers, and those in the calibration fields, such as the HLIS deep tier. The deeper photometry, larger number of broadband filters, and more representative spec-$z$ samples available in the calibration fields enable a precise characterization of the color--redshift relation. This relation is then transferred through the color-space mapping to estimate the redshift distributions of the wide-area galaxy samples.

Spectroscopic incompleteness is a critical source of bias in redshift calibration and must be carefully mitigated \citep{Newman2022,Yin2025}. As shown by \citet{Masters2017}, existing spectroscopic samples provide highly incomplete coverage of the empirical color--redshift relation: depending on the redshift range, $19$--$28\%$ of SOM cells contain no spectroscopic redshifts. In DES analyses \citep{Myles2021,Yin2025}, photometric redshifts derived from multi-band imaging ($\gtrsim 26$ bands) were used to compensate for the limited availability of spectroscopy for faint galaxies. However, such multi-band photo-$z$ estimates can exhibit substantial rates of catastrophic outliers \citep{Newman2022}, resulting in redshift uncertainties that are unlikely to meet Roman science requirements. We therefore adopt a two-pronged strategy. In the long term, we plan to use the spectroscopic training sample of approximately $20$k galaxies from the SuPR survey discussed in \S\ref{sec:photoz_specdata}.  In the near term, we will improve the SOMPZ methodology using the approach developed by \citet{zhen26}. Specifically, we will use uniform manifold approximation and projection (UMAP; \citealt{McInnes2018}) to infer redshifts in regions of color space that lack spectroscopic coverage. Following \citet{Ashmead2025}, UMAP  projects the multi-band photometry onto a continuous, low-dimensional manifold. Galaxies with spectroscopic redshifts are then placed on this manifold according to their photometry, and a normalizing-flow model is used to infer redshift as a continuous function of manifold position, and therefore of galaxy color. \citet{zhen26} demonstrate that this approach can achieve $|\Delta_{z,j}/(1+z_j)|<0.008$, where $\Delta_{z,j}$ is the bias of the mean redshift in tomographic bin $j$.  Although this precision does not formally satisfy the Roman requirement of $0.002$, it should be sufficient for early Roman analyses while the more complete spectroscopic sample, which relies critically on the SuPR program, is being assembled.

As discussed in \S\ref{sec:photoz_specdata}, cross-correlation with galaxy redshift surveys provides an additional route to calibrating photo-$z$ distributions.
For Roman clustering-redshift measurements \citep{Salcedoinprep}, we will use the \texttt{yet\_another\_wizz} code \citep{vandenBusch2020}, as implemented in RAIL \citep{RAIL2026}. The spectroscopic reference samples will include the DESI Bright Galaxy Survey (BGS), luminous red galaxy (LRG), emission-line galaxy (ELG), and quasar (QSO) samples, together with Roman HLSS grism samples \citep{HLSS}.  Clustering redshifts provide a check on photo-$z$ distributions inferred from direct spectroscopic calibration, and they may be a useful supplement to direct calibration in regions of color-magnitude space where it is difficult to obtain high spectroscopic completeness. 

Tomographic binning is another important step following the selection of a redshift calibration method.  First, we will determine the optimal number of bins and the binning configuration.  We will evaluate multiple strategies under realistic assumptions about spectroscopic incompleteness, including equal-galaxy population per bin, equal redshift intervals, maximizing the lensing kernel signal \citep{YinDiogoinprep}, or minimizing bin overlap via Jenks natural breaks \citep{zhen26}.  Second, we will establish the criteria to assign individual galaxies to those defined bins. Following the standard SOMPZ framework, galaxies are placed in SOM cells based on their photometry and then assigned to the tomographic bin containing the majority of the spec-$z$ objects in that SOM cell. However, due to spectroscopic incompleteness, more than $20\%$ of medium-tier galaxies lie in SOM cells that lack redshift information.  To resolve this issue without data loss, \cite{zhen26} use individual object photo-$z$'s estimated via \texttt{FlexZBoost} \citep{Izbicki2017} for the Roman galaxies, assigning cells based on the joint majority of spec-$z$'s and photo-$z$'s, which, when combined with the Roman SOMPZ framework, generally recovers the true underlying redshift distribution while utilizing the full galaxy sample.

Figure~\ref{fig:photoz2}, based on \cite{zhen26}, shows simulations of the SOMPZ calibration of $n_j(z)$ distributions, including the effects of a finite spec-$z$ calibration sample and cosmic variance in the calibration fields.  The top panel assumes a spec-$z$ calibration sample similar to that of current data in the COSMOS field \citep{Khostovan2026}.  The bottom panel assumes a sample similar to the goal of SuPR, 20k redshifts over two 9.6\sqdeg fields, with the assumption that the galaxies with successful spec-$z$ measurements in a given SOM cell have the same $n(z)$ as those without successful measurements.  In each case we assign galaxies to nine tomographic bins.  The larger calibration sample allows better bin definition with less redshift overlap between bins.  Redshift distributions of the full galaxy distribution in the assumed 2400\sqdeg survey area are smooth, but the distributions in the calibration fields are spiky because of shot noise and large scale structure.  Figure~\ref{fig:photoz2} highlights the need for improved calibration samples, and it shows that a representative 20k calibration sample over the Roman deep tier would allow accurate estimates of the true $n_j(z)$ distributions.

To enable cosmological analyses, we need to quantify the uncertainties in ensemble redshift distributions in addition to the distributions themselves.
The dominant sources of statistical error are shot noise, arising from the finite number of redshift-calibration galaxies, and sample variance, arising from the limited sky area covered by the calibration samples. In Roman-SOMPZ (Appendix~D of \citealt{To2026}), we follow the analytic framework developed for DES analyses \citep{2020MNRAS.498.2984S,Yin2025} to propagate these uncertainties into an ensemble of $n(z)$ realizations. Although this approach effectively captures the relevant uncertainties, directly marginalizing over these realizations in a Markov Chain Monte Carlo (MCMC) analysis can introduce additional stochasticity. Following \cite{2026ApJ..1002...95B}, we therefore compress the ensemble into a small number of principal-component-analysis modes. \cite{deSouza2026} demonstrate that this compressed representation is sufficient to propagate redshift-distribution uncertainties into downstream cosmic-shear cosmological analyses.

\subsection{Individual Object Photo-z's} \label{sec:photoz_individual}

\begin{figure*}
    \plotone{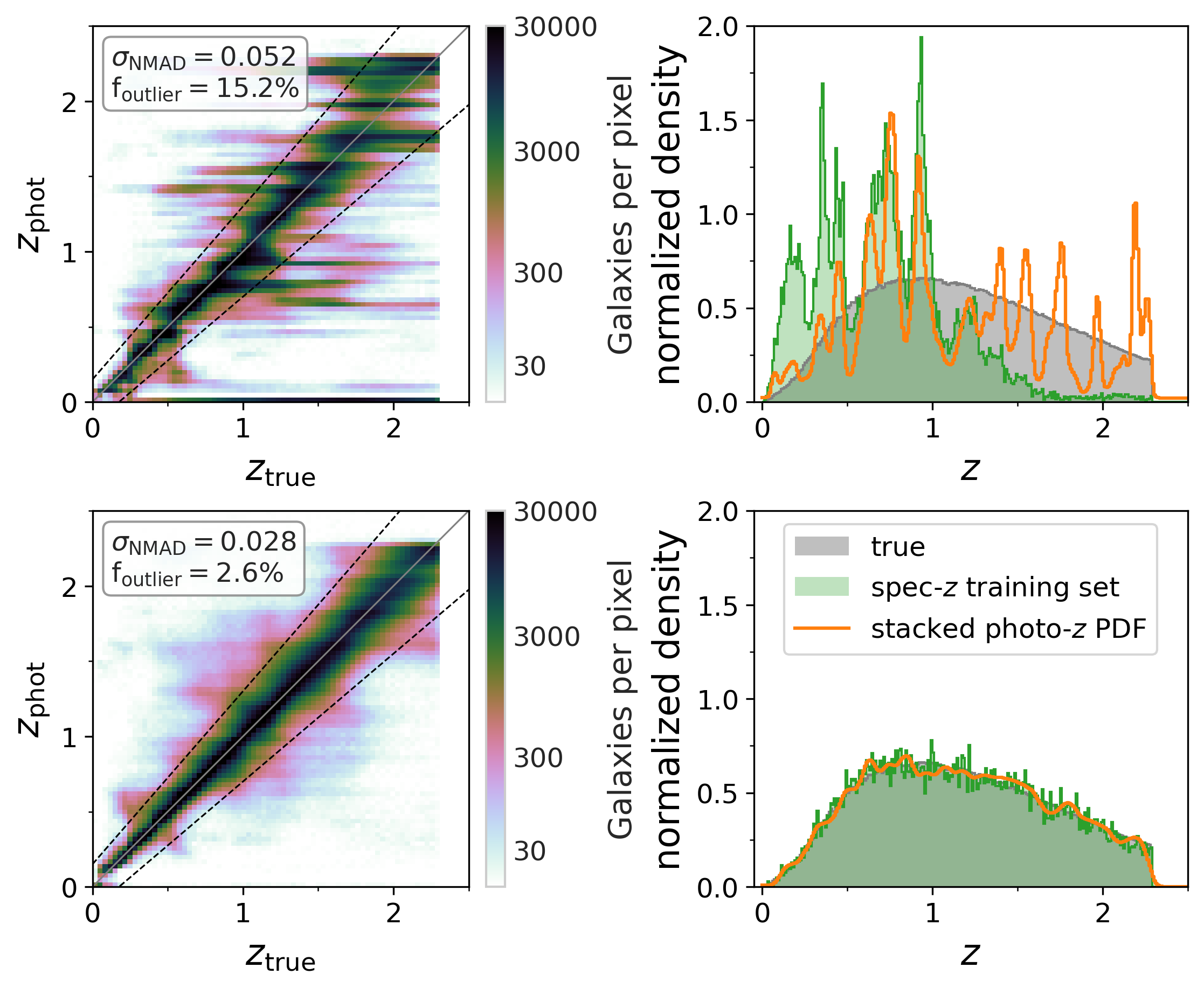}
    \caption{Photo-$z$ predictions using a machine learning photo-$z$ method, \texttt{FlexZBoost}, as applied to the Cardinal simulation \citep{To2024}. We assume $ugrizy$YJH photometry at the medium tier depth and a magnitude limit $H<24.5$.  The top row assumes a spectroscopic training data set with size and incompleteness comparable to existing data.  The bottom row assumes a perfectly representative spec-$z$ sample of 20k redshifts.
    The left column shows photo-$z$ point estimates, using the mode of the photo-$z$ probability distribution, as a function of true redshift. The right column compares the histograms of the true redshifts of the photometric objects (gray), the histogram of the spectroscopic training set (green), and the stacked distribution of photo-$z$ probability distributions for the photometric objects (orange).
    }
    \label{fig:photoz1}
\end{figure*}

Individual object photo-$z$ methods are broadly split into two main classes: machine learning and SED template fitting. Each approach has advantages and disadvantages, so we plan to implement both,  a task made far easier with the RAIL package.
Given sufficiently large and representative spec-$z$ training sets, machine learning methods (e.g., \texttt{FlexZBoost}) typically will outperform SED template fitting methods \citep{Salvato2019}.
However, current spec-$z$ samples are woefully incomplete at faint NIR magnitudes and $z = 1$--$3$ (see Figure 4 from \citealt{Khostovan2026}). Even though mitigation methods are actively being developed \citep[e.g., ][]{Moskowitz2024, Ashmead2025, Zhang2026a}, SED template fitting methods will likely provide more robust individual object photo-$z$'s for early Roman data releases because they are physically-motivated and not strictly empirical.
Moreover, SED template fitting methods (e.g., LePHARE; \citealt{Arnouts1999}; \citealt{Ilbert2006}) can provide estimates of galaxy properties, such as stellar mass and star formation rate, which are valuable for the cosmology, galaxy evolution, and transient science cases requiring individual object photo-$z$'s.

We will use spec-$z$ samples in the deep tier to train machine learning algorithms and calibrate SED template fitting algorithms (e.g., to determine offsets in photometric zero points).
We will then take advantage of the greater depths in both Roman and Rubin bands and the additional available Roman bands in the deep tier to characterize photo-$z$ performance.
Finally, the trained or calibrated photo-$z$ models will be applied to the remaining Roman-detected galaxies across the deep, medium, and wide tiers.

Figure \ref{fig:photoz1} shows the impact of spectroscopic incompleteness on machine learning photo-$z$'s for Roman.
Given incomplete spec-$z$ samples, photo-$z$ predictions are biased towards the peaks in the redshift distribution of the training set, and the distribution is especially inaccurate at $z > 1.5$ due to the sparsity of spec-$z$'s.  However, when \texttt{FlexZBoost} is trained with a large and representative spec-$z$ sample, the resulting photo-$z$ predictions have low scatter (normalized median absolute deviation $\sigma_\mathrm{NMAD}=0.028$), a low outlier fraction ($f_{\rm outlier}=2.6\%$, where outliers are defined as fractional $1+z$ errors exceeding 0.15), and good agreement between the stacked photo-$z$ PDF and the true redshift distribution.  In this context, a representative sample is one in which any spectroscopic incompleteness does not bias the redshift distribution of the sources.
Figure~\ref{fig:photoz1} highlights the value of a spec-$z$ calibration sample like the one we aim to acquire with SuPR.

\section{Weak Lensing Shape Measurements}
\label{sec:shear}

Weak lensing analyses use the mean ellipticities of galaxies --- averaged, for example, over a patch of sky or over all pairs of galaxies at a given angular separation in the same tomographic redshift bin --- to estimate the shear induced by clustered baryons and dark matter along the line of sight to these galaxies.  A typical level of shear produces a $\sim 0.5-1\%$ distortion of individual galaxy shapes, and since RMS intrinsic ellipticities are $\sim 0.3$, one must average over large numbers of galaxies or galaxy pairs to detect the signal.  The ratio of shear to mean ellipticity is known as the shear response factor, and an error in the calibration of this factor produces a multiplicative bias in the shear signal, which in turn biases cosmological inferences from the weak lensing measurements.  
The shear response factor depends on the shape measurement algorithm and on the intrinsic distribution of source shapes and sizes, which is not known {\it a priori}.  Additive shear biases must also be considered, though these are generally easier to diagnose and calibrate because they do not depend on the intrinsic source shape distribution (see \citealt{Laliotis2026} for discussion in the Roman context).

It has long been recognized that the high angular resolution and stability of observing conditions make space-based observatories powerful for weak lensing (e.g., \citealt{Rhodes2004}).  Even with these advantages,
controlling shear bias places stringent requirements on all layers of data processing.  Our approach to shear measurement and calibration builds on methods developed for previous surveys, particularly DES, and for LSST.
Specifically, we are implementing the {\sc Metadetection} algorithm \citep{Sheldon2020,Sheldon2023}, which extends the {\sc Metacalibration} algorithm of \cite{Huff2017} and \cite{Sheldon2017}.  {\sc Metacalibration} determines the shear response by deconvolving real survey images, applying a known shear, reconvolving, then measuring shapes from the sheared and unsheared images with the same pipeline.  {\sc Metadetection} applies this procedure over patches of sky rather than individual objects, so that the impact of shear on object selection and blending is also calibrated.

Here we provide a high-level summary of our shear measurement pipeline.  We focus on the processing for medium-tier data: Y, J, H images with the 3-dither, 2-pass observing strategy described in Section~\ref{sec:medium}.  While all the components of this pipeline have been implemented, we anticipate significant further improvements both before and after our first data release (described in Section~\ref{sec:data_products}).  Some numbers below (e.g., pixel scale and target PSF of combined images) are specific to the current pipeline version and may change in final implementation.    
The appendices describe the 5\sqdeg simulation that we have used to test the pipeline.

We begin with ``Level 2'' calibrated images of individual exposures in each band (see Section~\ref{sec:data_products} for a discussion of data product levels).  We use a slightly different Level $1\rightarrow 2$ processing from the standard SOC pipeline, combining up-the-ramp detector samples in a way that makes the PSF more uniform.  Before combining dithered images, we pre-process them to remove striping and other detector effects \citep{Laliotis2026} and build a PSF model by fitting stars in these images using the {\sc Piff} algorithm of \cite{Jarvis2021,Schutt2025}.  We then apply {\sc Imcom} \citep{Hirata2024,Yamamoto2024,Laliotis2024,Cao2025,Cao2026a} to create images with a uniform PSF on a rectified grid.  While {\sc Imcom} can be applied to the dithered images from a single pass, our shape measurement pipeline is designed to operate on two-pass data.  The resulting Level 3 images have a pixel scale of 0.049-arcsec in each band.  The target PSF produced by {\sc Imcom} is a 0.24-arcsec FWHM Gaussian for objects with an average galaxy SED.  
In detail, the PSF depends slightly on the object SED.  Our approach to controlling bias induced by the difference between stellar and galaxy SEDs is discussed by \cite{Berlfein2025,Berlfein2026}.  The sky tiling of our rectified images is designed to match that of the Rubin Observatory images so that we can easily implement matched photometry for data from both.

At this stage, we have 
Level 3 combined images in each of the three medium-tier bands.  We determine the PSF for each image using stellar targets, measuring any small differences between the {\sc Imcom} target PSF and the actual PSF. 
We then deconvolve each image using this PSF 
and create four new images by applying a shear of $\pm 0.01$ in the $e_1$ and $e_2$ directions that define orthogonal shear axes.\footnote{A positive $e_1$ shear stretches images along the $x$-axis and compresses them along the $y$-axis; negative $e_1$ shear does the reverse.  The $e_2$ shears stretch and compress images along the $y=x$ and $y=-x$ directions.}
We reconvolve these images with a PSF that is slightly larger (by a factor 1.02) than the original PSF.  We also create a ``no-shear'' image with the same deconvolution/reconvolution but no added shear, though any cosmological shear signal is still present.  We now have a no-shear image and four sheared images in each band, 15 total.

For each of the five image sets, we run object detection and shape\/flux measurement on the three bands simultaneously. 
For object detection, we use a Python implementation of the {\sc Source Extractor} algorithm \citep{Bertin1996}, which gives a segmentation map associating individual pixels with one or more individual objects. Fluxes are measured in each band individually, and we measure fluxes from the matched Rubin images in the same segmented apertures.  We apply multiple shape estimators to the combined images, including a simple weighted moments method and a Gaussian model fit.   This analysis produces five catalogs of galaxies, one for each of the five shear values, with flux measurements in each band and combined shape measurements for all galaxies.  

The galaxy catalogs are processed to compute dereddened fluxes, convert fluxes to magnitudes, remove duplicates, and flag objects with problematic measurements.  We then assign galaxies to tomographic bins based on their fluxes in Roman and Rubin bands (see Section~\ref{sec:photoz_ensemble}).  Bin assignments may be fractional if the galaxy SED allows membership in more than one bin.  We compute the mean shear response factor for each of the two orthogonal shear components, using the difference between the weighted mean ellipticities derived from the positively and negatively sheared images.  These shear response factors are averaged over the full area available for analysis, yielding two factors per tomographic bin.

The galaxy properties we report are those derived from the no-shear images. 
The shear estimate for any individual galaxy is the measured ellipticity divided by the mean shear response factor.  These mean response factors are designed to eliminate biases in statistical measurements.  Because the shear response is affected by a galaxy's size and shape, the shear estimate of an individual galaxy is not necessarily optimal.  While {\sc Metadetection} removes most forms of multiplicative shear bias \citep{2025MNRAS.543.4156Y}, it does not remove bias associated with blending of sources at different redshifts.  We will calibrate remaining multiplicative bias using image simulations (see, e.g., \citealt{MacCrann2022} for a similar approach applied to DES).  We are also investigating several approaches to remove noise bias in shape measurement, including the addition of sheared noise images during the shear response calibration \citep{Sheldon2017,Sheldon2020,Sheldon2026}.  

Given our catalog of galaxy positions, shears, and tomographic bin assignments, we compute shear-shear, galaxy-shear, and galaxy-galaxy correlation functions using {\tt treecorr}\footnote{\url{https://github.com/rmjarvis/treecorr}}.  For galaxy-galaxy correlations, we must also create random catalogs that incorporate selection biases, e.g., from depth variations, and thus represent the pattern expected for a population with no intrinsic clustering.  Galaxy clustering and galaxy-shear correlations may be computed for several different galaxy samples, including samples selected from spectroscopic surveys that overlap the HLIS.

\section{Data Products}
\label{sec:data_products}

Data products from the HLIS will be created by the SOC and, on a longer timescale, by the HLIS PIT.  The SOC data products are extensively documented\footnote{\url{https://roman-docs.stsci.edu/data-handbook/wfi-data-levels-and-products}}, and we provide only a brief summary here.  The SOC will release prompt data products, for all Roman WFI observations, within a few days of the completion of a given observation.  Prompt products are based on the best calibrations available at the time of the observation.  For science analyses with the HLIS, the most relevant prompt products are Level 3 images, which are re-pixelated to a rectified grid and combine the dithered exposures associated with a single visit to a field, and Level 4 source catalogs extracted from the Level 3 images.  The individual, calibrated detector ramp images underlying these data products will also be available (Level 2).  At several month intervals, the SOC will create data release (DR) products in which all data for a specified survey area are reanalyzed homogeneously with the latest calibrations. Crucially for the HLIS, the DR data products will combine data from the two passes (or more in the case of the deep tier) to make the deepest and best-sampled Level 3 images possible, which are then used as the basis for Level 4 catalogs.  The DR catalogs will include PSF-matched multi-band photometric catalogs and difference-imaging and forced photometry catalogs for time domain studies.  The SOC pipelines use the {\sc Drizzle} algorithm \citep{Fruchter2002} to combine multiple dithered exposures into fully sampled images.  

The HLIS PIT will provide Level 5 data products\footnote{See \url{https://assets.science.nasa.gov/content/dam/science/missions/rst/science/Roman_PIT_Data_Products_User_Documentation_18feb2026.pdf}} in a series of data releases, whose schedule will be determined by the survey observations and by the time required for the computationally intensive reprocessing and for validation.  {\sc Drizzle} combined images are ill-suited to weak lensing analysis because the PSF is poorly defined and spatially variable.  
 The PIT data products will instead be based on {\sc Imcom} \citep{Hirata2024,Yamamoto2024,Cao2025,Cao2026a}, which uses the approach proposed by \cite{Rowe2011} to create combined images with a well controlled, spatially uniform PSF.  Challenges in the Roman context include handling detector artifacts and correlated noise \citep{Laliotis2024,Laliotis2026,Macbeth2026} and achieving the computational efficiency demanded by the unprecedented HLIS data volume \citep{Cao2026c,Cao2026d,Cao2026e}.  PIT data releases will include the combined images themselves, catalogs derived from these images, and statistical measures derived from these catalogs, along with ancillary products needed for validation tests and scientific analyses.

As discussed in Section~\ref{sec:shear}, the PIT's galaxy photometry and shape measurement will be based on the 
{\sc Metadetection} algorithm \citep{Sheldon2020}, which suppresses biases in shear measurements to a very low level.
As discussed in Section \ref{sec:photoz_ensemble}, we will also compute model-based {\tt slimfarmer} photometry in LSST and Roman bands \citep{To2026}.  {\sc Metadetection} fluxes will be used to assign galaxies to tomographic bins, while {\tt slimfarmer} photometry will be used for computing photo-$z$'s and calibrating the tomographic bin redshift distributions as described in \S\ref{sec:photoz_ensemble}. 

The PIT's galaxy catalogs will include
\begin{itemize}
    \setlength{\itemsep}{2pt}
    \item Fluxes in Roman bands, from both {\sc Metadetection} aperture photometry and {\tt slimfarmer} model-fitting photometry.
    \item Fluxes of Roman-detected objects in LSST bands, from both {\sc Metadetection} and {\tt slimfarmer} photometry.
    \item Shape measurements suitable for weak lensing measurements, from {\sc Metadetection}.
    \item Shear estimates based on these shape measurements.
    \item Photo-$z$ estimates and tomographic bin assignments, perhaps multiple versions based on different algorithms.
    \item Error estimates for all quantities.
\end{itemize}

The ultimate goal of these catalogs is to enable measurements of galaxy clustering and weak lensing that can be used to probe the physics of dark energy, dark matter, and cosmic structure formation.  We will provide several of the standard statistical measurements as part of our data releases, such as 2-point measurements of shear correlations, galaxy correlations, and galaxy-shear cross-correlations.  The process of computing shear correlation measurements from tabulated shapes and calibration factors has a number of subtleties, and we will make the code that we use to produce these measurements publicly available.  We also plan to produce catalogs of galaxy clusters and cluster-shear and cluster-galaxy cross-correlations.  We will provide the ancillary products needed to make and interpret these measurements, such as random catalogs and $n_j(z)$ distributions for tomographic bins.  We are also creating publicly available inference codes to constrain cosmological parameters from these measurements, including marginalization over parameterized descriptions of observational and theoretical systematics (V. Miranda et al., in preparation).\footnote{\url{https://github.com/CosmoLike/cocoa}}

The first PIT data releases will have a subset of these data products, and the calibrations and performance are not expected to meet the requirements of the full HLIS.  Initial releases will focus on the deep tier, as this is the component of the HLIS that will be observed first and is needed to prepare for the larger area medium tier.  We plan to produce an Early Data Release (EDR) based on the YJH imaging of the COSMOS deep field and a first data release (DR1) based on the full imaging of the deep tier. 

\section{Simulations of HLIS Data} \label{sec:simulations}

Realistic simulations of Roman data are essential for developing and testing analysis pipelines and testing for measurement systematics.  A critical feature of simulations is that one can turn individual effects on and off to isolate how they influence the measurements and parameter inferences. 
Existing simulations of the wide-area survey, which were used to inform recommendations for the current survey design, are described by \cite{troxel23} and \cite{OpenUniverse2025}. The latter simulations supersede the former as the current most realistic simulated HLIS survey data, but they were produced prior to the current survey design being implemented, so there are some differences in scanning and dither pattern relative to the current Roman survey design. A new set of simulations for the Roman Core Community Surveys is being worked on now in collaboration with the OpenUniverse effort, with a target release in late 2026. We will first describe the existing simulations,\footnote{Available at \url{https://irsa.ipac.caltech.edu/data/theory/openuniverse2024/overview.html}.} which we refer to as OpenUniverse2024, then provide some details of the planned simulations. 

\begin{figure*}
\includegraphics[width=\textwidth]{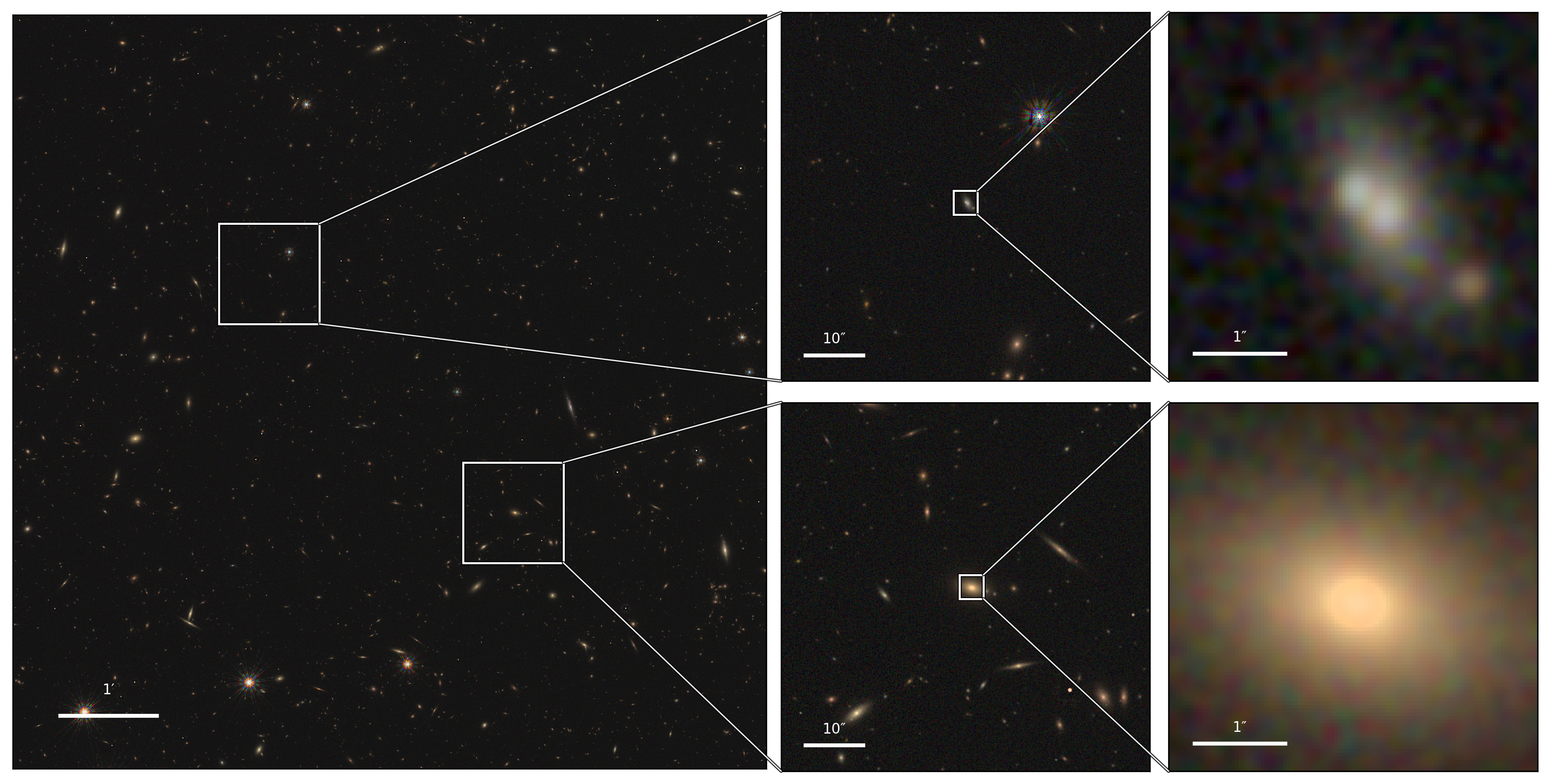}
    \caption{A simulated YJH image at medium-tier depth taken from OpenUniverse2024.  The large panel shows $7.5^\prime \times 7.5^\prime$ area corresponding to one detector of the Roman focal plane.  The next two panels show $1^\prime \times 1^\prime$ regions; the mean number of weak lensing source galaxies on this scale is about 40 in Y+J+H.  The last two panels show regions 100 pixels on a side so that the $0.039^{\prime\prime}$ pixel scale is visible.  
    }
    \label{fig:OpenUniverseImage}    
\end{figure*}

The OpenUniverse2024 simulations provided 70 deg$^2$ of HLIS medium tier-like survey data, including a small mock deep tier, and a 12 deg$^2$ mock Time Domain Survey (TDS). The survey design followed a tiling and dithering pattern similar to that of the DRM survey (\S\ref{sec:process}), which is slightly different from the current HLIS survey design, and it included imaging in all possible Roman bandpasses to allow for survey design comparisons. In total, there were about 270,000 images in the synthetic HLIS survey and 1 million images in the TDS survey. The simulated imaging included a Milky Way model of stars from Galfast \citep{2008ApJ...673..864J} and a galaxy mock catalog built on the Outer Rim dark matter N-body simulation  \citep{heitmann2019_outerrim} with consistent lensing. The galaxies' properties were defined by an early version of the \textsc{Diffsky} model.\footnote{\url{https://diffsky.readthedocs.io/en/latest/}} Transients, including Type Ia supernovae, were then simulated in association with these galaxies. In total the simulation included 117 million galaxies, 1.3 million stars, and 1.4 million transient objects. 

The simulated data included a realistic chromatic Roman PSF model, 
sources of astrophysical and instrumental background and noise, and some other sensor effects like charge diffusion, as we understood them at that time. 
For the original release of OpenUniverse2024, most sensor effects were turned off so that the resulting synthetic data would imitate well-calibrated Level 2 images that are most useful to most users, though a more complete detector model for a subset of the images was available upon request. {\sc Imcom} was run on these mock Level 2 images, and the release included a small subset area of {\sc Imcom} coadds. The data were stored in {\sc Fits} format rather than the {\sc Asdf} format planned for Roman's data products. 

In December 2025--March 2026, we performed an updated set of simulations, including a larger suite of sensor effects, to simulate the data reduction pipeline up through {\sc Imcom}. It included 5 deg$^2$ in 3 bands (Y, J, and H), with 1/4 of the area also covered in F184 and K213. This simulation was conducted by taking the ``ideal'' OpenUniverse2024 simulation as input and generating simulated raw data in the Roman Level 1 data format. This simulation is described in detail in Appendix~\ref{app:5deg2}, and outputs are described in Appendix~\ref{app:outputs}.

We are now working with OpenUniverse to produce an updated suite of simulations for the Roman Core Community Surveys, including the HLIS and its three tiers. These new simulations will produce synthetic versions of expected data products in the first 6--12 months of the Roman survey, which will primarily consist of the deep-tier for the wide-area survey. The simulation will be based on: 1) stars from the Trilegal \citep{2012ASSP...26..165G} Milky Way simulation;\footnote{We hope to replace the simulated stars with the real populations of stars observed by Gaia for use in calibrations, as done in \citep{2025MNRAS.543.4156Y}.} 2) an extragalactic catalog of galaxies based on the most current \textsc{Diffsky} galaxy model, built on the Last Journey dark matter N-body simulation \citep{2021ApJS..252...19H}; and 3) transient objects associated with those galaxies.

The simulated imaging will follow the best-known survey plan provided by the SOC for tiling and dithering to match as closely as possible the real Roman survey over this early period of operations. 
The optics and sensors will be based on an updated Roman Observatory model, which has merged capabilities from \textsc{galsim.roman},\footnote{\url{https://github.com/galsim-developers/galsim}} STPSF,\footnote{\url{https://stpsf.readthedocs.io/en/latest/}} roman\_imsim,\footnote{\url{https://github.com/DukeCosmology/roman_imsim}} and romanisim\footnote{\url{https://github.com/spacetelescope/romanisim}\label{fn:romanisim}} into a python model \textsc{romanisim.models} hosted in the romanisim repository, which include the current best understanding of the hardware and optics, including many effects not simulated previously. The simulations will produce native Level 1 data products that must be processed through the SOC pipeline to be useful, and we expect to provide Level 1-3 data products, including coadded imaging from {\sc Drizzle} and {\sc Imcom}. These simulated data products are anticipated to be iterative, as we learn through commissioning, so users should expect multiple versions of smaller simulated regions leading up to a larger future release more similar to OpenUniverse2024. 

Figure~\ref{fig:OpenUniverseImage} shows an example image from OpenUniverse2024.  Even a single Roman detector has far more pixels than can be displayed on a conventional computer screen, so a high level of zoom is needed to see the pixel scale.  Pixels in the resampled OpenUniverse2024 images are $0.039^{\prime\prime}$, the same scale that we intend to use for the PIT's {\sc Imcom} data products.

The SOC provides a number of tools for simulating Roman images with varying degrees of realistic detail,\footnote{\url{https://roman-docs.stsci.edu/simulation-tools}} some of which are used in the OpenUniverse simulations.  Other groups have developed publicly accessible tools for creating synthetic stellar populations (e.g., {\tt walter}, \citealt{Lancaster2022}) or synthetic images (e.g., {\tt ArtPop}, \citealt{Greco2022}), which are useful for simulating Milky Way fields, star clusters, or galaxies that are close enough to have resolved stellar populations in Roman (roughly $D<10$ Mpc).  The {\tt py-ananke} code \citep{Thob2024}, a python implementation of the {\tt ananke} framework introduced by \cite{Sanderson2020}, makes it possible to create simulated Roman stellar catalogs of nearby galaxies based on hydrodynamic cosmological simulations.  We present one example of a stellar density map from such a catalog in Figure~\ref{fig:ngc300} below. These catalogs can then be applied as input for image simulation tools, such as {\tt romanisim}, to produce images such as those shown in the zoomed-in panels in the corners of Figure~\ref{fig:ngc300}.   

Other groups have combined N-body simulations and galaxy models to simulate the galaxy populations in very deep Roman fields \citep{Drakos2022,Yung2023}, and \cite{Zhai2021} present a 2000\sqdeg light-cone simulation of the medium-tier galaxy spectroscopic survey.

\section{Forecasts of survey performance} \label{sec:forecasts}

\subsection{Weak lensing cosmology} 
\label{sec:cosmology}

The weak lensing program of the HLIS is designed to enable precise determinations of cosmological parameters, stringent tests of cosmological models, and the potential discovery of new physics in the neutrino, dark matter, dark energy, or gravity sectors.  Forecasts of parameter constraints play a valuable role in survey optimization and requirements definition because they show how the statistical power depends on design choices and what level of systematics control is needed to maintain that power (e.g., Section~\ref{sec:WLpower} and the \ngrom SRD).  
However, the value of the predicted FoM or parameter precision is sensitive to the choice of parameter space and to the external data constraints assumed in the forecast.  Here we focus on some simple measures that characterize the native precision of the data expected from the HLIS.

Our analysis draws on the framework developed for the HLIS PIT's ``Data Challenge 1'' (DC1), which is described in papers by \cite{DC1} and \cite{Cao2026b}.
These papers present MCMC and Fisher matrix forecasts for cosmological parameter constraints under a variety of assumptions about systematic effects, external priors, and redshift cuts.  
They use the Cobaya-CosmoLike Joint Architecture (CoCoA; V. Miranda et al., in preparation) to compute data vectors and covariance matrices for weak lensing and galaxy clustering observables. 
Other discussions of cosmological forecasts for Roman weak lensing in combination with other data sets can be found in \cite{Eifler2021a,Eifler2021b}.  Detailed forecasts for LSST and \euclid can be found in, e.g., \cite{LSST_SRD, Rogozenski2026, Euclid2019Forecasts, EuclidCloeForecasts}. An investigation of systematics associated with common approximations in the specific context of Roman and LSST can be found in \cite{Zhang2026b}.

As in DC1, we focus here on the 2283\sqdeg medium tier of the HLIS (forecasts were made for a slightly larger 2400\sqdeg area).
Optimistically, one can anticipate that wide tier measurements will shrink the variance of parameter uncertainties from \ngrom by roughly a factor of two, since the wide tier doubles the survey area and increases the number of shape measurements by a factor of 1.6. 
However, a joint analysis is not trivial because photometric information for defining tomographic bins is more limited in the wide tier, and we expect photo-$z$ systematics and chromatic bias systematics to be more challenging in the wide tier.

\begin{figure}
    \plotone{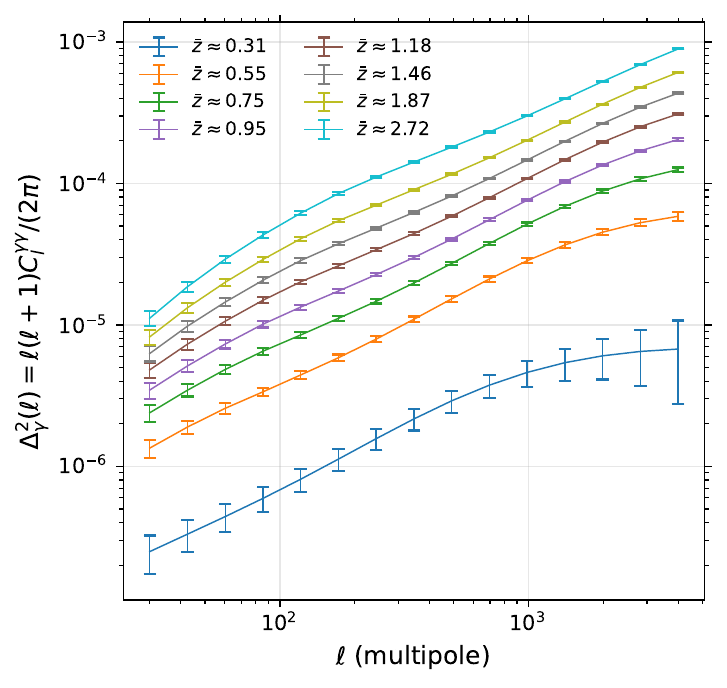}
    \caption{The predicted cosmic shear angular power spectrum and associated statistical errors (diagonal error bars only) for 8 tomographic bins with central redshifts as labeled.  Here $ \Delta_\gamma^2(l) \equiv \ell(\ell+1)\css$ is the contribution to the variance of cosmic shear per logarithmic multipole bin $\Delta\ln\ell$.  }
    \label{fig:shearCll}
\end{figure}

\begin{figure}
\plotone{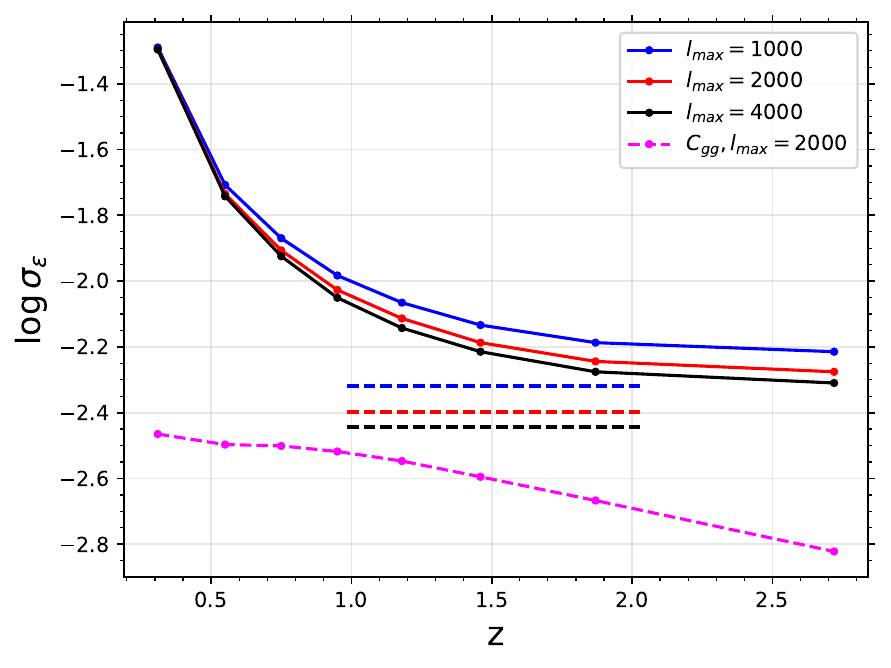}
    \caption{Precision on the amplitude of the cosmic shear power spectrum in each tomographic bin, expressed as the error $\sigma_\epsilon$ when $\css$ is rescaled by a factor of $(1+\epsilon)$.  Black, red, and blue curves show results for fits up to $\ell_{\rm max}=4000$, 2000, or 1000, respectively.  The aggregate precision on rescaling all $\css$ values by the {\it same} $(1+\epsilon)$, including cross-correlations between tomographic bins as well as autocorrelations, is $\sigma_{\epsilon}= 0.0036$, 0.0040, and 0.0048 for the three $\ell_{\rm max}$ values, shown as the dashed horizontal lines in the figure.  The dashed magenta curve shows the precision of the galaxy clustering power spectrum $\cgg$ in the same tomographic bins. 
    }
    \label{fig:epsilon_shear_simple}
\end{figure}

Figure~\ref{fig:shearCll} shows the cosmic shear power spectrum $\ell(\ell+1)\css$ in eight tomographic bins, computed for a \lcdm\ cosmological model with $\Omega_m=0.3156$, $\Omega_b=0.0492$, $n_s=0.9645$, $h_0=0.6727$, and $\sigma_8=0.8255$.  Error bars show the diagonal components of the covariance matrix; for the power spectrum, off-diagonal elements are sub-dominant but not negligible.  Figure~\ref{fig:epsilon_shear_simple} shows the uncertainty on the amplitude of the power spectrum in each bin, specifically the $1\sigma$ error $\sigma_\epsilon$ when $\css$ for that bin is multiplied by a factor $(1+\epsilon)$.  To characterize the relative information in different scales, we calculate $\sigma_\epsilon$ for three choices of the maximum harmonic wavenumber, $\ell_{\rm max}=1000$, 2000, or 4000.  

The representation of Figure~\ref{fig:shearCll} understates the information available in cosmic shear because clustered matter at redshift $z$ lenses galaxies at all higher redshifts, so in addition to autocorrelations in each tomographic bin there are cross-correlations of shear between bins.  When we include all of these auto and cross correlations and the full covariance matrix, we find aggregate precision $\sigma_{\epsilon}=0.0036$, 0.0040, and 0.0048 for $\ell_{\rm max}=4000$, 2000, 1000, where a common value of $(1+\epsilon)$ multiplies all $\css$.  

In addition to cosmic shear, weak lensing surveys derive constraints on matter clustering from the combination of galaxy clustering and galaxy-galaxy lensing.  This combination of 2-point correlations is usually referred to as $2\times 2$pt and the further combination with shear correlations as $3\times 2$pt.  In KiDS, DES, and HSC, cosmic shear and $2\times 2$pt give comparably good constraints on cosmological parameters, and $3\times 2$pt constraints are stronger than either measure on its own \citep{DESY6_Results, KiDS1000_BOSS, HSC_SDSS}.

\begin{figure}
    \plotone{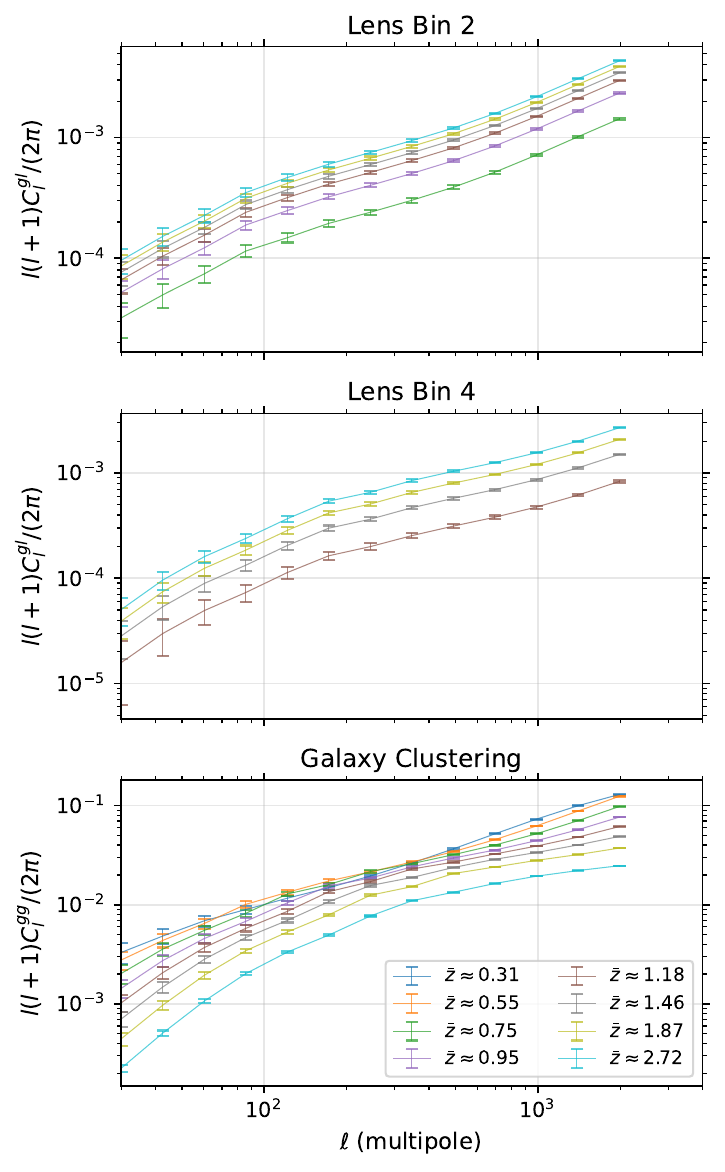}
    \caption{(a) Galaxy-shear cross power spectrum $\ell(\ell+1)\cgs$ for lens galaxies in the 2nd tomographic bin, with central redshift $z_l \approx 0.55$.   Error bars show diagonal elements of the covariance matrix.  We omit source bins with $z_s \leq z_l$.  (b) Same as (a), but for lens galaxies in the 4th tomographic bin, with $z_l \approx 0.95$.  (c) Galaxy auto power spectrum $\ell(\ell+1)\cgg$ in each of the eight tomographic bins. 
    }
    \label{fig:cgs_cgg}
\end{figure}

Figure~\ref{fig:cgs_cgg} shows the predicted galaxy-shear cross power spectrum $\cgs$ with diagonal error bars for galaxies in the 2nd tomographic bin, at $z\approx 0.55$, and the 4th tomographic bin, at $z \approx 0.95$.  Here we adopt $\ell_{\rm max}=2000$, as uncertainties in non-linear galaxy bias may limit the use of smaller scales.  We also show the predicted galaxy autocorrelation $\cgg$. For $\cgs$, the predicted signal is small when the source tomographic bin is at lower redshift than the lens tomographic bin, $z_s \leq z_l$, though a non-zero signal is a diagnostic of overlap in the tails of the redshift distributions.  All bins with $z_s > z_l$ provide information on the galaxy-matter correlation of the lens sample.  The $\cgg$ signal is dominated by correlations in the same tomographic bin, though correlations across bins again provide a diagnostic of redshift overlap.

\begin{figure}
    \plotone{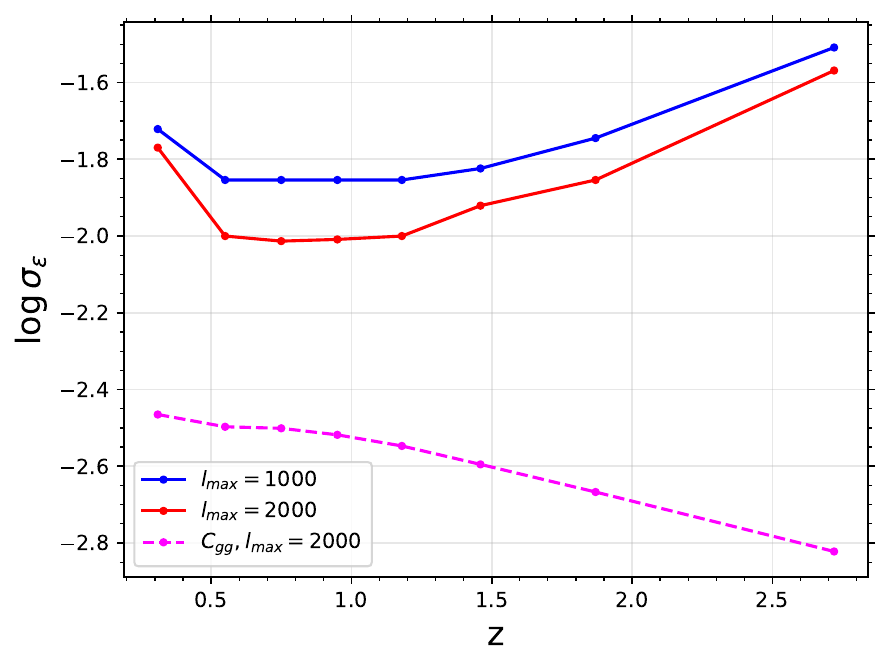}
    \caption{Precision from the galaxy-shear power spectrum $\cgs$ on a $(1+\epsilon)$ multiplier of the matter power spectrum in a given tomographic bin, which multiplies all $\cgs$ combinations that involve that bin by $(1+\epsilon)^{1/2}$ when $\cgg$ is held fixed.  Results are shown for two choices of the maximum multipole $\ell_{\rm max}$.  We also show the precision on a $(1+\epsilon)$ multiplier of $\cgg$, repeated from Figure~\ref{fig:epsilon_shear_simple}. 
    }
    \label{fig:epsilon_ggl}
\end{figure}

The $\cgs$ signal arises from matter at the redshift of the foreground lens tomographic bin, so it is easier to localize in redshift than the cosmic shear signal.  Figure~\ref{fig:epsilon_ggl} shows the forecast error on a $(1+\epsilon)$ multiplier of the matter power spectrum in each galaxy redshift bin individually, which boosts the predicted $\cgs$ for all background sources by a factor $(1+\epsilon)^{1/2}$ if the galaxy power spectrum itself stays fixed.  If we multiply the matter power spectrum by $(1+\epsilon)$ in {\it all} bins simultaneously, we find an aggregate precision $\sigma_\epsilon= 0.0046$ for $\ell_{\rm max}=2000$, compared to the value of 0.0037 for cosmic shear with the same $\ell_{\rm max}$.

This characterization overstates the constraining power of galaxy-galaxy lensing because the galaxy power spectrum is not known {\it a priori} but must be measured from the galaxy clustering.  The dashed curves in Figures~\ref{fig:epsilon_shear_simple} and~\ref{fig:epsilon_ggl} show
the error on a $(1+\epsilon)$ multiplier of the {\it galaxy} power spectrum in each bin, inferred from fitting $\cgg$.  On large scales, $\cgg \propto b_g^2 P_{\mathrm{mm}}(k)$ and $\cgs \propto b_g P_{\mathrm{mm}}(k)$, where $b_g$ is the linear galaxy bias factor.  The combination of the two measurements allows separate determinations of $b_g$ and $P_{\mathrm{mm}}(k)$, and uncertainties in either measurement contribute to uncertainty in the amplitude of $P_{\mathrm{mm}}(k)$.  On non-linear scales, more complex models of galaxy bias must be considered and marginalized over.  Promising approaches include perturbative methods based on effective field theory \citep{ Ivanov2022, Ivanov2024, Saraivanov2026} and fully numerical methods based on N-body simulations populated according to halo occupation distributions \citep{Singh2020,Wibking2020,Salcedo2022,Lange2025}.  

\begin{figure}
    \plotone{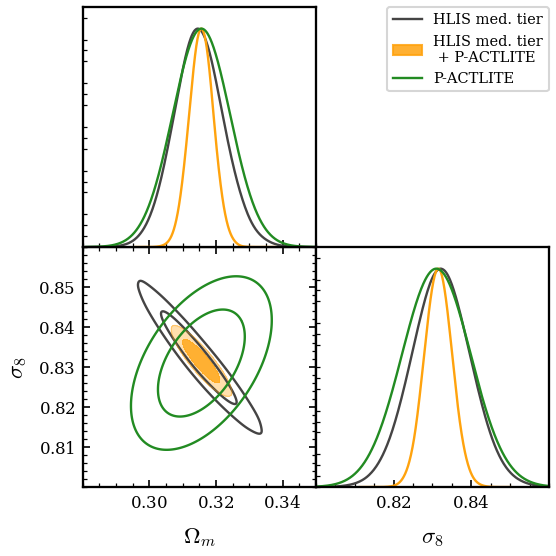}
    \caption{Forecast constraints in the $(\sigma_8,\Omega_m)$ plane for a \lcdm cosmological model.  Black contours show $1\sigma$ and $2\sigma$ confidence contours from cosmic shear in the HLIS medium tier.  These constraints are marginalized over the DC1 priors on nuisance parameters and include data up to $\ell_{\rm max}=4000$.
    Green contours show current CMB constraints from Planck and ACT.  Orange contours show the combination of the cosmic shear and CMB data. 
    }
    \label{fig:s8forecast}
\end{figure}

Constraints on cosmological parameters depend on the native precision of the measurements and on the sensitivity of the observables to the parameters.  (In the terminology of Fisher matrices, a forecast requires a covariance matrix for the observables and a design matrix specifying the derivatives of these observables with respect to the parameters.)  For weak lensing, parameter changes affect observables both through their effect on matter clustering described by $P_{\mathrm{mm}}(k,z)$ and through their effect on the distance-redshift relation $D(z)$, which determines the relation between angular and physical scales and the dependence of lensing efficiency on lens and source redshifts. Predictions of observables also depend on nuisance parameters that describe potential observational and theoretical systematics.  Parameters can have degenerate impacts on observables, and these degeneracies can be broken to varying degrees by examining redshift and scale dependence of the measurements or by adding more observables with complementary information.

In DC1 we include nuisance parameters describing multiplicative shear bias $m_i$ in each tomographic bin $i$ and a mean photo-$z$ bias $\Delta z_i$ in each bin, with Gaussian priors of 0.005 in $m_i$ and 0.002 in $\Delta z_i$.  We also marginalize over a 2-parameter description of intrinsic alignments \citep{Hirata2004,Bridle2007}, with wide priors.  We do not include other theoretical systematics, e.g., to describe the impact of baryonic dissipation and feedback on the small scale matter power spectrum.  

Figure~\ref{fig:s8forecast} shows a simple forecast for the joint constraint on $(\sigma_8,\Omega_m)$ assuming a flat \lcdm cosmology.  Black contours represent the constraints from cosmic shear alone in the medium tier, modeled up to $\ell_{\rm max}=4000$ and marginalized over the DC1 priors on nuisance parameters.  Even with no external information on the power spectrum shape or the expansion history, the forecast cosmic shear constraints are sharp, with a $1\sigma$ uncertainty of $2.4\times 10^{-3}$ on the best constrained parameter combination $\sigma_8(\Omega_m)^{0.367}$.  Green contours show current constraints on these parameters from a combination of Planck and Atacama Cosmology Telescope (ACT) CMB data \citep{Calabrese2025,Louis2025}.  A mismatch between these constraints could potentially reveal departures from the \lcdm cosmology, since the $\sigma_8$ value from P-ACTLITE is extrapolated forward from the amplitude of CMB anisotropies assuming a \lcdm expansion history and growth rate, while the value from the HLIS is inferred directly from low redshift structure, though it still assumes a distance-redshift relation from \lcdm. 
If the two observables are consistent, they can be combined to give tighter parameter constraints, as shown by the orange contours; improved knowledge of the power spectrum shape from the CMB allows a substantially sharper constraint on $\sigma_8$ from cosmic shear.  

In the DC1 forecasts, constraints on $(\sigma_8,\Omega_m)$ from a $2\times 2$pt or $3\times 2$pt analysis are substantially stronger than those from cosmic shear alone.  However, the degree of gain is sensitive to the scales included in the $2\times 2$pt analysis and to the density of the lens sample; DC1 assumes that all galaxies used as weak lensing sources in a given tomographic bin can also serve as lenses for the higher redshift bins.  If models are accurate enough to exploit high density lens samples and non-linear scales ($\sim 1-5$ Mpc), then the HLIS constraints on matter clustering could be much sharper than those shown in Figure~\ref{fig:s8forecast}.  Higher order weak lensing statistics offer an additional route to break degeneracies, quantify non-linear structure, and sharpen statistical precision (e.g., \citealt{Gomes2025}).  

\begin{figure}
    \plotone{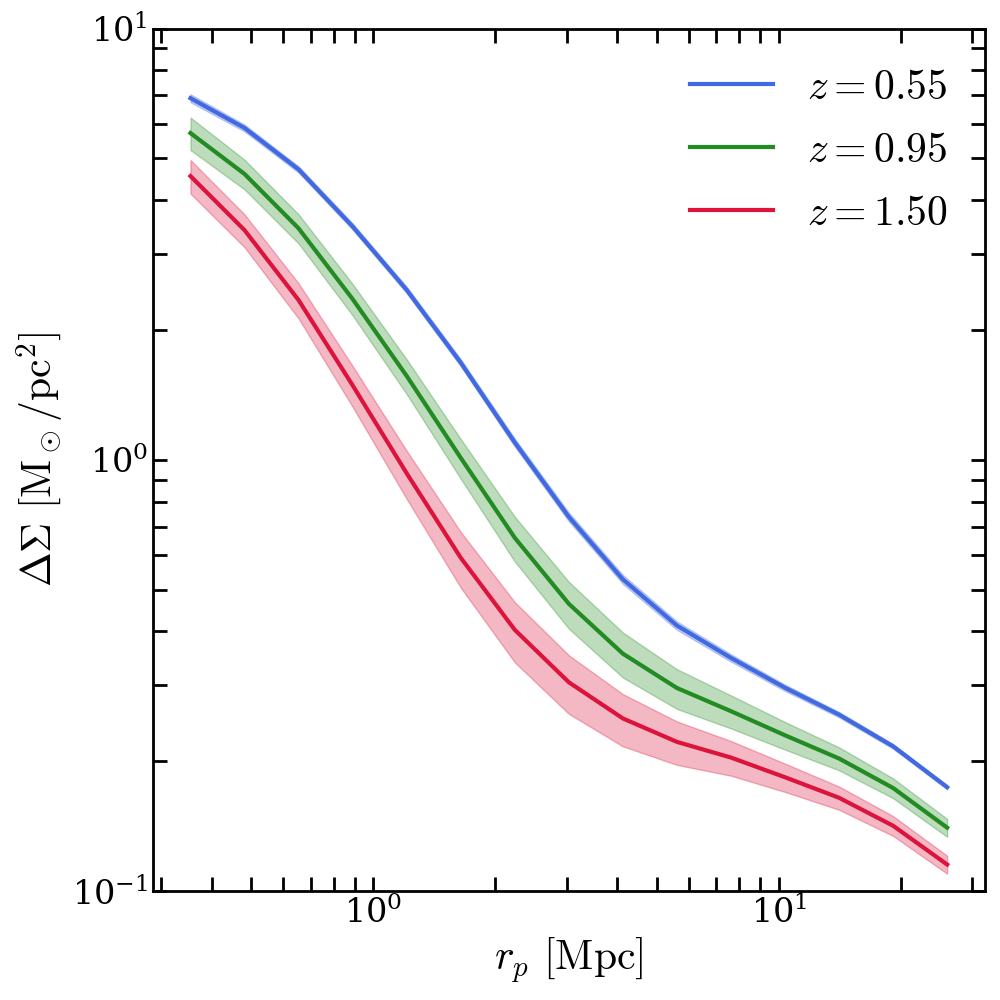}
    \caption{Excess surface density profile $\Delta\Sigma(r_p)$ and forecast diagonal error ranges for galaxy samples at three redshifts, as labeled.  The assumed comoving space densities (in $h^3\Mpc^{-3}$) and galaxy bias factors for the lens samples are with $(\bar{n},b_g) = (3\times 10^{-3},1.40)$ at $z=0.55$, $(3\times 10^{-4},2.57)$ at $z=0.95$, and $(10^{-3},2.53)$ at $z=1.5$. Bands around each line represent shape-noise-only uncertainties assuming a bin of $\Delta z = 0.1$ for each lens sample and Medium-tier assumptions for the lensing source distribution.}
    \label{fig:DeltaSigma}
\end{figure}

\subsection{The dark matter environments of galaxies}
\label{sec:ggl}

In addition to constraining the expansion history and the overall history of matter clustering, galaxy-galaxy lensing provides detailed measurements of the dark matter environments around galaxies of different types as a function of redshift (e.g., \citealt{Mandelbaum2006,Reyes2012,Zu2015}).  The mean tangential shear of background galaxies around foreground lenses measures the mean excess surface density profile as a function of projected radius, 
$$
\Delta\Sigma(r_p) = \bar\Sigma(<r_p)-\Sigma(r_p)~,
\label{eqn:DeltaSigma}
$$
where $\bar\Sigma(<r_p)$ is the mean surface density within projected radius $r_p$ and $\Sigma(r_p)$ is the surface density at $r_p$.  This profile in turn constrains the mean 3-d halo density profile and total halo mass for the lens galaxy population, and the 3-d galaxy-mass cross-correlation on large scales.  Figure~\ref{fig:DeltaSigma} shows projected $\Delta\Sigma(r_p)$ profiles and error bars for three illustrative lens galaxy samples: galaxies at $z=0.55$ (central redshift of the 2nd tomographic bin) with a comoving space density $\bar{n}=3\times 10^{-3} h^3\Mpc^{-3}$, galaxies at $z=0.95$ (central redshift of the 4th tomographic bin) with a lower comoving space density $\bar{n}=3\times 10^{-4}h^3\Mpc^{-3}$, and galaxies at $z=1.5$ (central redshift of the 6th tomographic bin) with intermediate density $\bar{n}=10^{-3} h^3\Mpc^{-3}$. The comoving density of the first sample is similar to that of Milky Way-like galaxies at the present day; at the limiting magnitude of the $\SNR\geq 18$ HLIS sample the comoving density is much higher, $\bar{n}\sim 1-3\times10^{-2} \, h^{3} \, \mathrm{Mpc}^{-3}$.  The comoving density of the second sample is similar to that of the DESI luminous red galaxy sample \citep{DESIDR2}; the lens galaxies themselves could be selected from HLIS imaging or from spectroscopy in regions that overlap DESI or comparable galaxy redshift surveys.  The comoving density of the third sample matches that expected for the HLSS at $z=1.5$, so the lens galaxies could be selected from \ngrom's own redshift survey.

To compute the $\Delta \Sigma (r_p)$ profiles we assume a standard 5 parameter HOD model \citep{Zheng2005} and model the 3D galaxy-matter cross-correlation function as the sum of 1- and 2-halo terms. Satellite galaxies are assumed to follow a Navarro–Frenk–White (NFW) profile with a mass-dependent concentration given by \cite{Correa2015}.  For more details on this halo-model calculation see \cite{Wibking2020}.  We assume the same \lcdm cosmology used previously.  The galaxy bias factors for the three samples, which follow from their space densities and the assumed cosmology, are $b_g=1.40$, $2.57$, and $2.53$, respectively.  

For reference we include bands indicating the shape-noise in the limit of shot-noise domination in lens number counts,
\begin{equation}
\sigma^2_{\Delta\Sigma} = \frac{\Sigma_\mathrm{crit}^2 \sigma_\gamma^2}{4 \pi f_\mathrm{sky} n_l n_s \pi 
\left(\theta_\mathrm{max}^2 - \theta_\mathrm{min}^2 \right)}~,
\end{equation}
where $\sigma_\gamma$ is the expected shape-noise per galaxy for Roman, $n_l$ and $n_s$ are the lens and source surface densities, and $\theta_\mathrm{max}$ and $\theta_\mathrm{min}$ are the bin maximum and minimum. The critical surface density is given by,
\begin{equation}
\Sigma_\mathrm{crit}(z_s, z_l) = \frac{c^2}{4 \pi G} \frac{\chi_s}{\chi_l \left(\chi_s - \chi_h \right) \left( 1 + z_l \right)}~,
\end{equation}
where $\chi$ denotes comoving distances to lenses or sources.  Because of the high $n_{\rm eff}$ of the Roman lens sample, cosmic variance in the dark matter structure will make a substantial contribution to the galaxy-galaxy lensing covariances, both diagonal and off-diagonal, so the shape-noise error bands in Figure~\ref{fig:DeltaSigma} are overoptimistic.
Nonetheless, it is clear that the HLIS will allow precise measurements of extended dark matter profiles for many different subclasses of galaxies over a wide span of redshift, even as high as $z=1.5$.  These profiles will provide a powerful new tool for testing models of galaxy formation and evolution, including the impact of baryonic feedback on total mass distributions, and potentially including novel dark matter physics.

\subsection{The Solar System}
\label{sec:solarsystem}

The proper motion of small bodies orbiting the Sun is primarily due to the reflex motion of the Earth. Objects closer to the Sun move faster ($\sim$ 30-100 arcsec/hour at a few AU) and trail quickly in Roman images, while objects in the outer solar system ($\ga 30\,$AU) remain within single pixels for longer durations (1-10 arcsec/hour).
In typical ground-based imaging, objects are identified based on this motion, and their orbits are determined from images spaced in time. Observations of the same object in different filters provide spectrophotometry for interpretation within the large spectroscopic repository of small bodies \citep{2025NatAs...9..230P, 2013Icar..226..723D}, yielding context for interpreting these objects within the history of our solar nebula and its subsequent processing during planetary migration \citep{2018ARA&A..56..137N, 2025A&A...694A.318B}. 

The HLIS will observe many moving objects, and its yield for solar system science will be significant, especially for those fields closest to the ecliptic plane. However, the precise outcome will depend on details of the observing sequence. For a strategy similar to that discussed in Section~\ref{sec:medium} objects within $\sim 5\,$AU 
will be found in the dithered exposures ($\sim 2$ mins), while successive stripe ($\sim 40$ min) and filter ($\sim 12$ hour) observations will be sensitive to identifying objects in the outer solar system. For example, an object at 120 AU would move about 12 pixels in a 12 hour time increment, while an object at 565 AU will move only a pixel; in detail, the motion depends on whether the object is observed closer to opposition or closer to quadrature.  Astrometry for these objects can be obtained and the orbits refined. The successive filter observations are close enough in time such that colors can be measured under the assumption of minimal lightcurve variation, not ideal, but still useful for photometric constraints. With the appropriate shift and stack methods \citep{2026PSJ.....7..117N, 2024PSJ.....5..227F}, even fainter and/or more distant objects can be identified. 

Successive passes ($\sim 5$ months) will only hold potential yield for repeat objects at large distances (e.g., at 565 AU an object will move $\sim 315$ pixels while an object at 120 AU will move $\sim 3300$ pixels).  Since the fields will be done in patches, objects in one field may move into successively observed fields allowing for further recovery and study. For typical small body geometric albedos of 0.05-0.2, a range of bodies can be measured down to sizes of hundreds of km in the outer reaches of our solar system, and to multiple tens of km if images are shifted and stacked. For objects that can be observed and linked across observing seasons, projected orbital precisions can reach $\le 100$ mas, accurate enough for secure dynamical classifications and JWST NIRSpec targeting for follow-up physical characterization. 

\subsection{Resolved stars in clusters and galaxies}
\label{sec:resolvedstars}

\begin{figure}
    \includegraphics[width=\columnwidth]{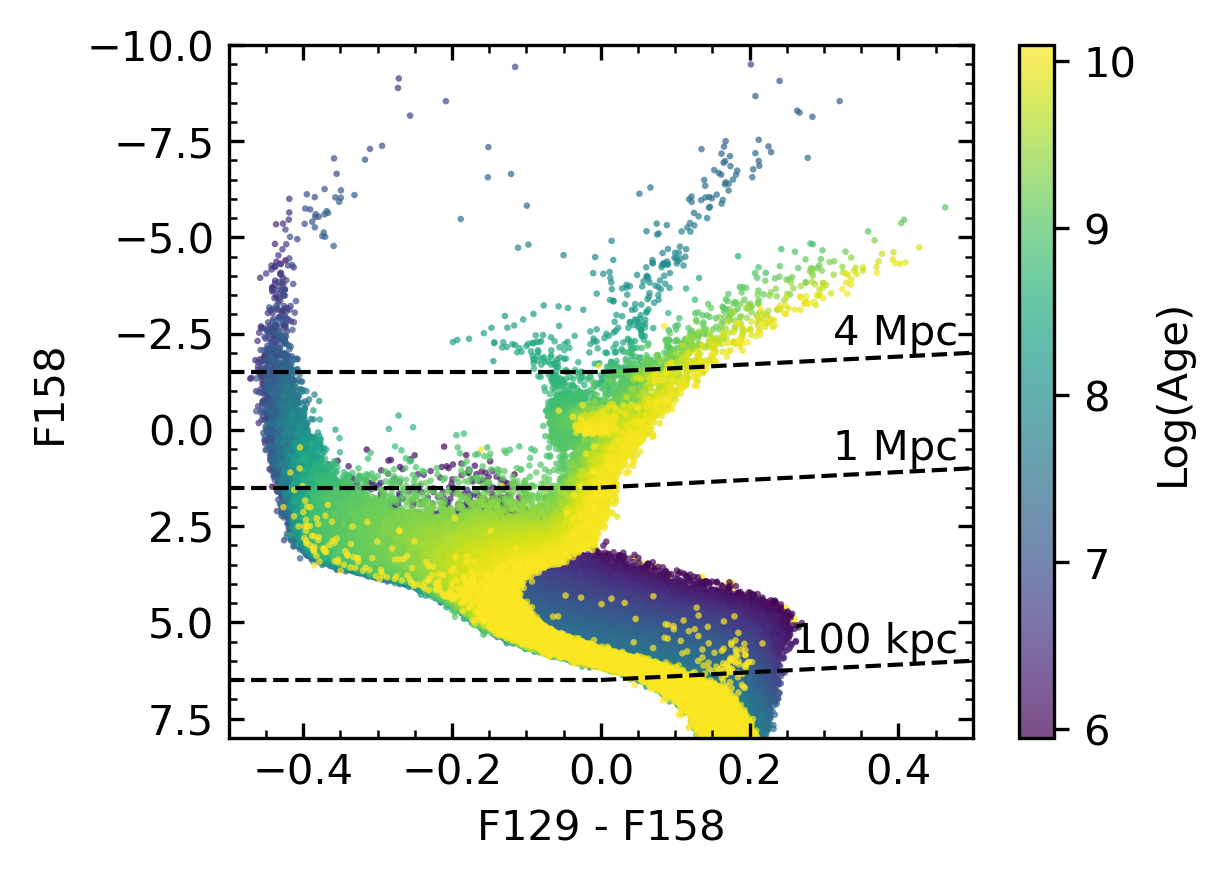}
    \caption{Model M$_{\rm H}$ vs. J-H color-magnitude diagram (CMD) generated using the MIST 1.2 stellar models \citep{dotter2016} and the {\tt walter} stellar population tool \citep{Lancaster2022}.  Data points represent the colors and absolute magnitudes of individual stars.  Points are color-coded by age.  All stars in this model have metallicity of -0.5 for simplicity to show age sensitivity.  Labeled dashed lines show the typical $5\sigma$ depth of the HLIS data (imposed in both J and H) at distances of 100 kpc, 1 Mpc, and 4 Mpc, assuming uncrowded photometry.  
    }
    \label{fig:depth_cmd}
\end{figure}

Roman's enormous field of view makes it far more powerful than Hubble or JWST for mapping the full extent of nearby galaxies, reaching their stellar halos and satellite populations. It is just as powerful for probing the deep stellar populations of dwarf satellites and stellar streams and globular clusters in the Milky Way. Although many of these studies will involve targeted GAS programs, such as the Cycle 1 approved programs to survey 700\sqdeg of the Galactic Plane \citep{GalacticPlane2025} and 55\sqdeg of M31 and Triangulum, the HLIS itself includes many targets of interest: 9 Milky Way globular clusters, 59 known stellar streams, 14 known Milky Way satellite galaxies, 19 galaxies within 1.4 Mpc, and 16 more within 5 Mpc \citep{Sanderson26}. Thus, the HLIS is itself a rich data set for near-field cosmology.

Figure~\ref{fig:depth_cmd} shows a synthetic $M_{\rm H}$ vs. J-H color-magnitude diagram (CMD) for a model stellar population spanning a wide range of ages.  Lines mark the $5\sigma$ point-source magnitude limit of the HLIS medium tier at distances of 100 kpc, 1 Mpc, and 4 Mpc, assuming uncrowded photometry.  In crowded fields, the higher background will reduce sensitivity.  
In the uncrowded case, the medium tier H-band limit reaches the bottom of the hydrogen-burning main sequence at $d=12$ kpc, the main sequence turnoff of a 10 Gyr stellar population at $d=250$ kpc, the core-helium burning red giant clump at $d=2$ Mpc, the tip of the red giant branch (TRGB) at $d=15$ Mpc, and the tip of the asymptotic giant branch at $d\sim 40-80$ Mpc.   Milky Way satellite galaxies (out to $\sim 100$ kpc) will be well sampled down to their lower-main and pre-main sequences, and galaxies near the edge of the Local Group ($\sim$1 Mpc) will be resolved down to the well-populated red clump feature outside of their crowded inner regions.  Beyond this distance, the HLIS will be limited to the red giant branch, the upper main-sequence, and evolved bright stars.

\begin{figure*}
\centering
    \includegraphics[width=\textwidth]{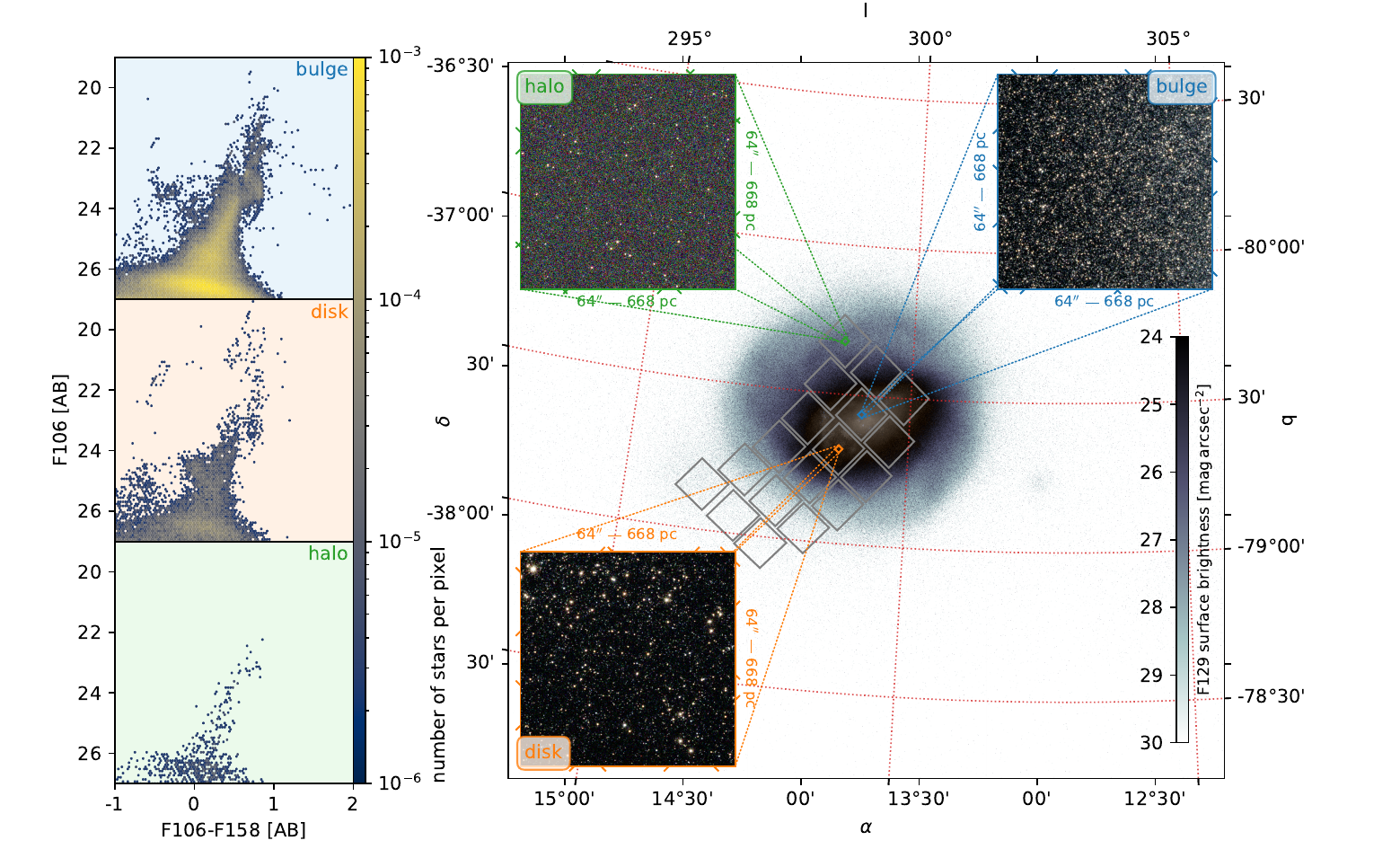}
    \includegraphics[width=0.8\textwidth]{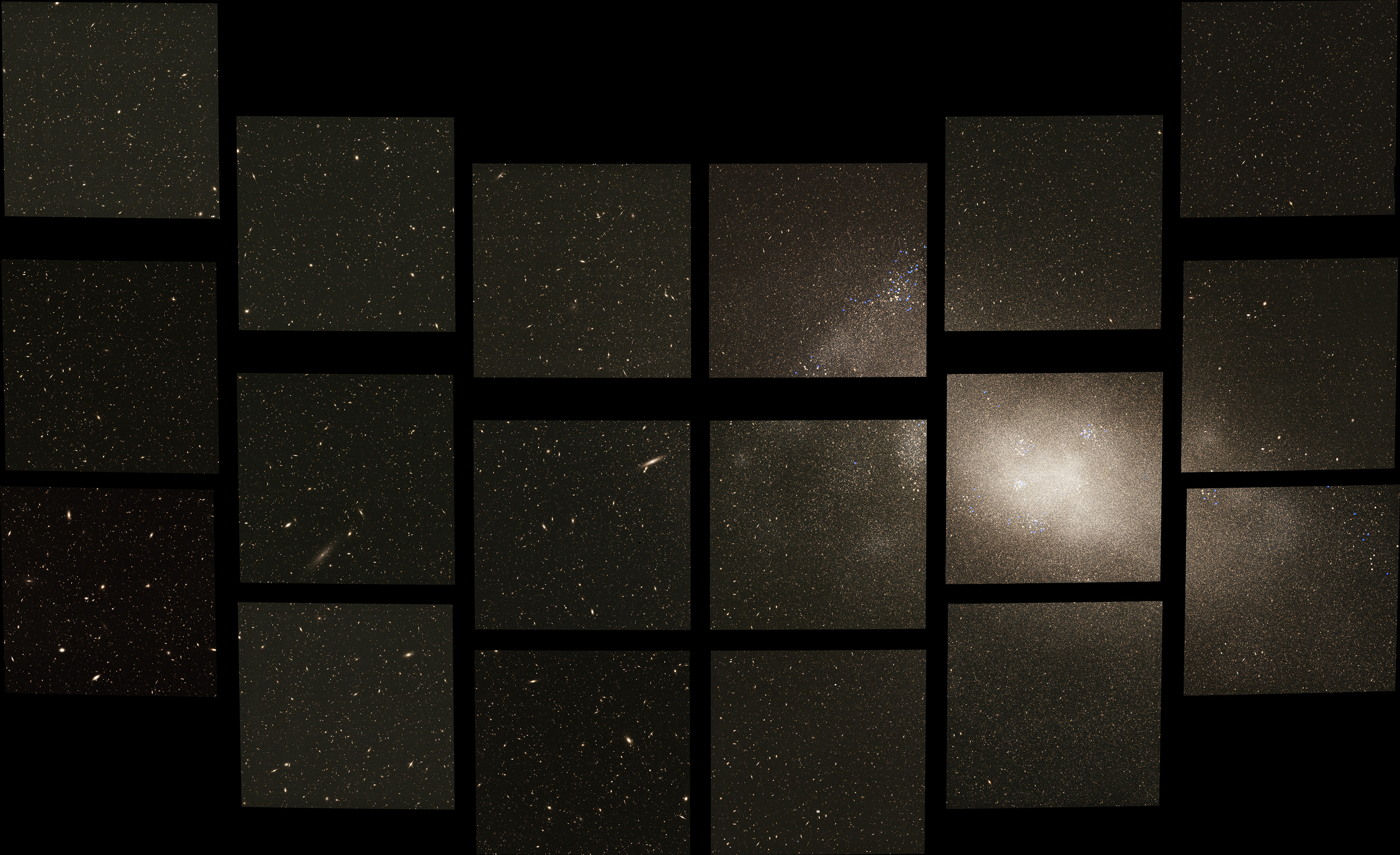}
    \caption{Upper: Simulated HLIS images of a galaxy resembling NGC 300, created with {\tt py-ananke} based on a cosmological simulation from the FIRE-2 core suite \citep[{\tt m11h},][]{ElBadry2018,Hopkins2018,Wetzel2023}.  The main panel shows an integrated surface brightness image of the simulated galaxy with the Roman field-of-view superposed.  The zooms show {\tt romanisim}\footref{fn:romanisim} renders of regions 64 arcsec on a side selected from the bulge/inner disk, the main stellar disk, and the halo.  Panels on the left show Y vs. Y-H color-magnitude diagrams of these three regions. 
    Lower: Full-frame simulated Roman image of the same galaxy, with colors corresponding to the HLWAS medium filters.}
    \label{fig:ngc300}
\end{figure*}

The HST surveys of M31 and Triangulum \citep{Dalcanton2012,Williams2021} and the PHANGS-HST and PHANGS-JWST surveys \citep{Lee2022,Lee2023} have already demonstrated the great power of space telescopes for mapping the structure, star formation histories, and interstellar medium of nearby galaxies. The HLIS will increase the number of galaxies mapped in resolved stars from a handful to a statistical sample.  
As an illustration, Figure~\ref{fig:ngc300} shows an example simulated galaxy resembling NGC 300, a $\sim 3\times 10^{10}M_\odot$ disk galaxy that lies within the medium tier footprint at a distance of 1.9 Mpc. This image was created with {\tt py-ananke}\footnote{\url{https://github.com/athob/py-ananke}; \citep{Sanderson2020,Thob2024}} based on a cosmological simulation from the publicly available FIRE\footnote{\url{https://fire.northwestern.edu}} suite \citep{Wetzel2023}, and is representative of the view that the HLIS will provide of several dozen nearby galaxies. The insets at left show the wide variation in the CMD observed by Roman across the bulge, disk, and stellar halo of the system: a rich ground for studies of galaxy evolution and hierarchical assembly.

\subsection{Galaxies and black holes across cosmic time}
\label{sec:galevolution}

Much of our understanding of galaxy and quasar evolution has come from large HST and JWST programs such as the Hubble Ultra-Deep Field (HUDF; \citealt{Beckwith2006}), CANDELS \citep{Grogin2011,Koekemoer2011}, JADES \citep{Eisenstein2026}, CEERS \citep{Finkelstein2023}, and UNCOVER \citep{Bezanson2024}.  Roman will enable surveys of much larger area, such as the Cycle 1 GAS program to image a Roman Extreme Deep Field (RXDF; \citealt{Yan2026}) with an area $140\times$ that of the HUDF.  Complementing these deeper, targeted GAS programs,
the area and near-IR depth of the HLIS will make it a unique resource for studying galaxy and black hole evolution across all of cosmic history, with enormous power at the pre-reionization redshifts now being probed by JWST.  

\begin{figure*}
    \plotone{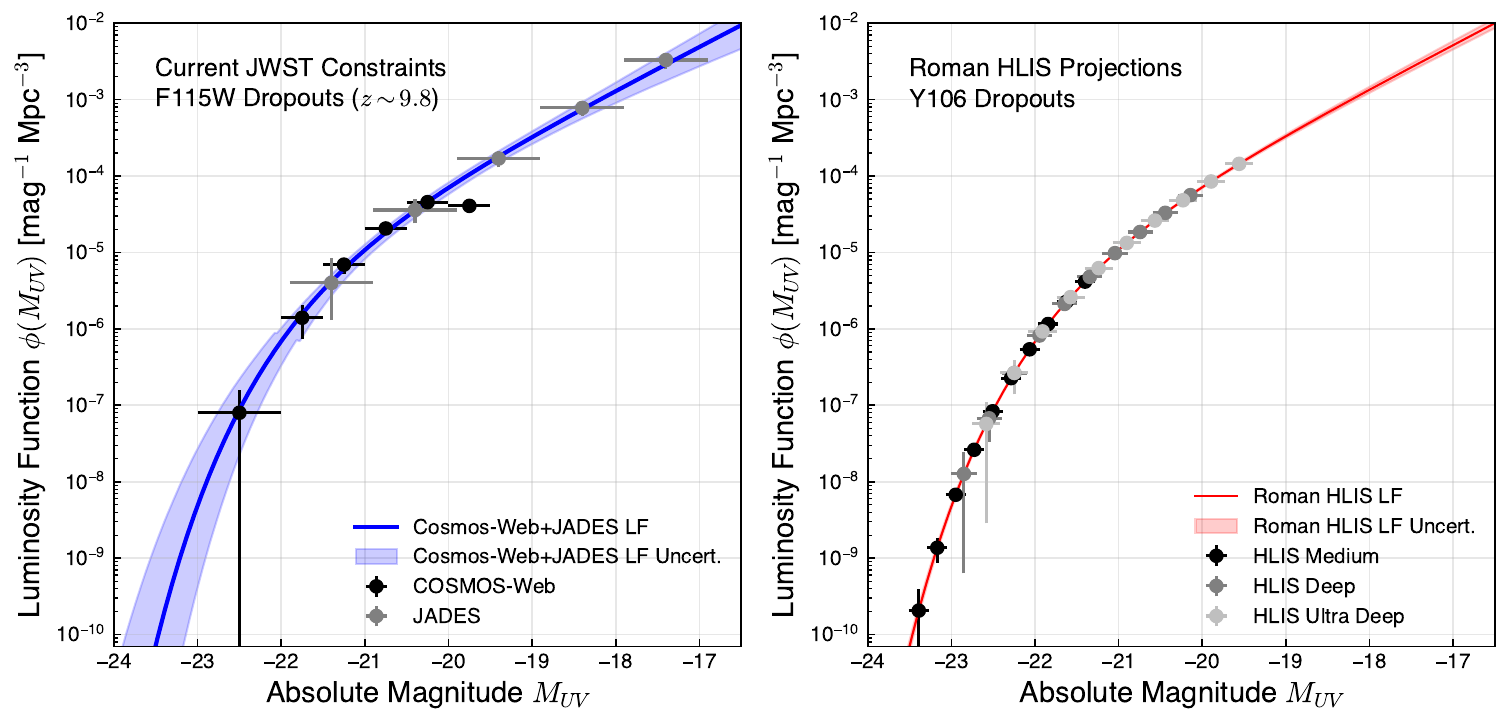}
    \caption{(Left) Constraints on the rest-frame UV luminosity function of galaxies at $z\sim 9.8$ from JWST observations in the JADES and COSMOS-Web surveys. 
    The shaded region shows constraints on a Schechter function \citep{Schechter1976} fit including Poisson and cosmic variance uncertainties.  (Right) Forecast constraints on the UV luminosity function of $z\sim 9$ galaxies from the HLIS medium, deep, and ultra-deep tiers.  For $M_{\rm UV} < -20$, the predicted uncertainties in the Schechter function fit are smaller than the width of the plotted line. }
    \label{fig:uvlf}
\end{figure*}

As an example, Figure~\ref{fig:uvlf} forecasts the rest-frame UV luminosity function constraints that can be obtained for Y106 dropout galaxies at $z\approx 9$, with the medium, deep, and ultra-deep tiers probing different ranges of $M_{\rm UV}$.  The forecasting method accounts for the cosmic and Poisson variances of the galaxy number counts in each field, and uses abundance matching to estimate the high-redshift galaxy bias \citep[e.g.][]{Robertson2010}.  For $M_{\rm UV}<-19.5$, the forecast Roman constraints are far more precise than luminosity function determinations from current JADES \citep[][]{Whitler2025} and COSMOS-Web \citep[][]{Franco2025} surveys, since the large HLIS area affords much greater galaxy numbers and sharply reduced cosmic variance.  The difference is especially dramatic for luminous galaxies with $M_{\rm UV}<-22$.  More generally, the area of the HLIS makes it possible to detect rare objects that would be missed in targeted surveys even from Roman, such as the most massive accreting black holes present during the epoch of reionization.

\section{Conclusions}
\label{sec:conclusions}

The core component of the Roman HLIS, the survey's medium tier, will map the near-IR sky with an image quality and depth comparable to the celebrated HST CANDELS survey \citep{Grogin2011,Koekemoer2011} over an area $10^4$ times larger: 2283\sqdeg imaged in Y106, J129, H158 to a $5\sigma$ point-source depth $m_{\rm AB} \approx 26.5$ with a 0.13-arcsec PSF.  The wide tier will add H-band imaging of similar depth over 2199\sqdeg, more than doubling the area of sky mapped with Roman's exquisite image quality and depth.  The deep tier will map two 9.6\sqdeg fields (COSMOS and XMM-LSS) in seven bands, with exposures times $\sim 8\times$ that of the medium tier, adding 1.1 mag of depth in the Y, J, and H bands.  The grism spectroscopy of the HLSS will map 3-d galaxy clustering at $z=1-3$ over the area of the medium and deep tiers.  Deep tier observations will be completed during the first 14 months of Roman operations, providing essential calibration data for modeling the medium and wide tier observations and an unprecedented data set for studying the faint near-IR sky, from sub-stellar objects in the Milky Way to the most distant galaxies and quasars.

The technical requirements of the HLIS are set largely by its most technically challenging task, measuring the evolution of cosmic structure with weak gravitational lensing.  The three Stage IV weak lensing surveys, from Euclid, LSST, and Roman, offer a 1-2 order-of-magnitude increase in statistical power over the existing, Stage III surveys.  The design of the HLIS is driven largely by the goal of controlling weak lensing measurement systematics at the level demanded by this high statistical precision.  Most of the effort of the HLIS PIT is devoted to developing the algorithms and pipelines that can meet these stringent requirements on systematics control, in both measurement and cosmological modeling.  One critical component of meeting these requirements will be improved spectroscopic data sets for calibrating photometric redshifts, especially from the SuPR program using the Subaru Prime Focus Spectrograph.

Fortunately, the design choices motivated by weak lensing also lead to a survey that is well suited to many other science goals, with multiple bands (in the medium and deep tiers) and fully sampled imaging with a well controlled, uniform PSF.  These choices do lead to a smaller survey area, given the nominal 520-day allocation of the HLWAS. With single-band imaging and no grism spectroscopy, the wide tier uses 15\% of that allocation in a way that prioritizes survey area over data richness.  An extended Roman mission could easily extend the footprint of the HLWAS with observations after 2031, drawing on lessons from the prime mission to optimize its trade decisions.

The scientific reach of the HLIS extends far beyond cosmology, encompassing small bodies in the solar system, stellar and sub-stellar astrophysics, the structure and stellar populations of the Milky Way, its dwarf satellites, and other nearby galaxies, and the evolution and dark matter environments of galaxies and quasars over nearly the entire history of the universe.  Euclid, LSST, and Roman will produce large area surveys that are highly complementary in wavelength and resolution.  Roman's unique contribution is its high sensitivity and sharp, uniform image quality in the near-IR. The ground-based digital sky surveys that began in the late 1990s transformed many fields of astronomy and cosmology, and they transformed the practice of astronomy itself.  We expect the new generation of surveys from Roman Space Telescope to have a similar, revolutionary, impact.  

\begin{acknowledgments}
This is a Roman Science Collaboration (RSC) publication, prepared and reviewed in accord with the RSC publication policy.

The design of the HLIS described in this paper builds on the work of many members of Science Definition Teams and Science Investigation Teams over the past 15 years, and on the enormous efforts of scientists and engineers at NASA and NASA contractors that have enabled the \ngrom mission.  We acknowledge the visionary leadership of Neil Gehrels in defining and promoting the mission that has become {\it Roman Space Telescope}.  We also acknowledge the hundreds of community members who contributed white papers to the CCS definition teams, which played an essential role in guiding design decisions.  We further acknowledge the members of the ROTAC, chaired by Saurabh Jha and Gail Zasowski, for their careful review of the HLWAS design. We thank Saurabh Jha, Eli Rykoff, and Alex Drlica-Wagner for assistance with Figure~\ref{fig:skymap}. Part of this work was done at Jet Propulsion Laboratory, California Institute of Technology, 
under a contract with the National Aeronautics and Space Administration.
\end{acknowledgments}

\begin{contribution}

Much of the technical work for designing the HLIS was carried out by members of the Project Infrastructure Team ``Maximizing Cosmological Science with the Roman High-Latitude Imaging Survey'' (the HLIS PIT, P.I. O. Dor\'e).\footnote{\url{https://roman-hlis-cosmology.caltech.edu/}}  Members of the PIT who contributed work relevant to survey design are co-authors of this paper.  In addition, the list of co-authors includes members of the Core Community Survey definition committee for the HLWAS, who made final design choices by integrating input from the HLIS PIT with input from the community, and the members of the Roman Project and the SOC who have played especially central roles in the design of the HLIS.
\end{contribution}

%
\facilities{Roman}



\appendix

\section{The 5 square degree simulation}
\label{app:5deg2}

\begin{figure*}
    \centering
    \includegraphics[width=6.5in]{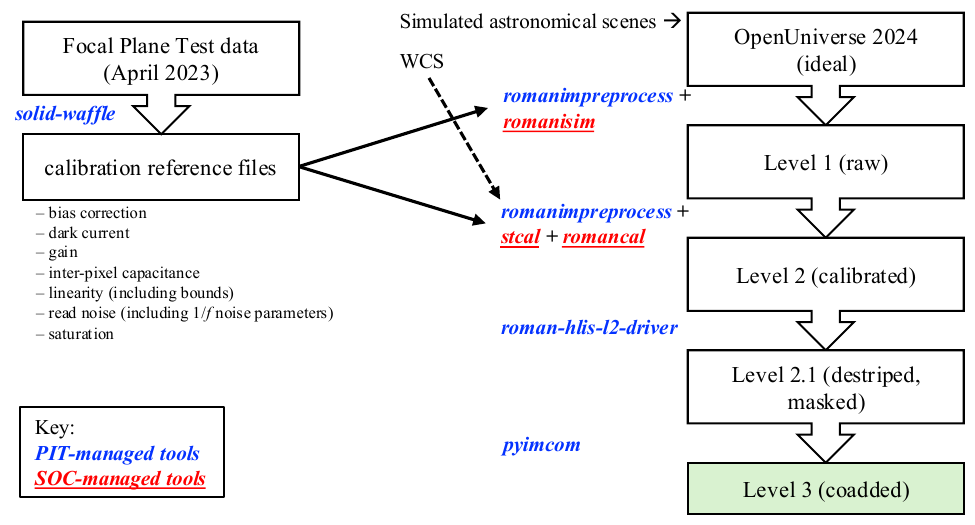}
    \caption{\label{fig:workflow}The flow of data for the 5 deg$^2$ simulation. Calibration data are on the left, and simulated flight data are on the right. The ``truth'' World Coordinate System (WCS) was used in this simulation; for flight data, {\tt romancal} will align the WCS based on matches to Gaia stars (this functionality was not possible in a simulation that does not contain the real Gaia sources). 
    Repositories managed by the PIT are available at \url{https://github.com/Roman-HLIS-Cosmology-PIT/}, while those managed by the SOC are at \url{https://github.com/spacetelescope}. Dependencies on lower-level PIT and SOC repositories are not shown.}
\end{figure*}

A pixel-level simulation suite is essential for testing the data processing workflow, as well as understanding the impacts of systematic errors on cosmological measurements. The largest such pre-launch simulation was the ``5 deg$^2$'' simulation, which was started in December 2025. We document this simulation in detail here because it may be useful to others who want to examine pixel-level effects in Roman image processing, because our future simulation releases will build on this methodology and have similar format, and because the description itself reveals the many complexities that arise between ``raw'' Roman data and calibrated images ready for science analysis.  The description of simulation outputs in Appendix~\ref{app:outputs} is useful background for those who plan to use the combined image data from future PIT data releases.

The input for this simulation was the OpenUniverse 2024 simulations described in Section~\ref{sec:simulations}, which produced data products including idealized Roman images in units of electrons per pixel per second. The 5 deg$^2$ simulation included the following additional processing:
\begin{itemize}
\item Calibration files, generated from {\tt solid-waffle} using the April 2023 Focal Plane Test (Section~\ref{ss:cal}).
\item Application of detector effects to make a simulated ``Level 1'' image (raw data, re-formatted to be readable in a science pipeline). This conforms to the Roman Level 1 data model (using {\tt romanisim} as wrapped into {\tt romanimpreprocess}; \S\ref{ss:l1}). Since Roman detectors are read non-destructively, each exposure consists of 8 ``resultants'' representing the accumulation of charge during the exposure.\footnote{See \url{https://roman-docs.stsci.edu/roman-instruments/the-wide-field-instrument/observing-with-the-wfi/wfi-multiaccum-ma-tables} for a detailed description.}
\item Level 1$\rightarrow 2$ processing: calibration, data quality assignment, and conversion of the 3D ($t, x, y$) into 2D ($x, y$) images using {\tt romanimpreprocess} (Section~\ref{ss:l2}).
\item Level $2\rightarrow 2.1$ processing: outlier rejection, destriping, using {\tt roman-hlis-l2-driver} (\S\ref{ss:l2.1}).
\item Level $2.1\rightarrow 3$ processing: image combination (resampling, uniformization of the PSF), using {\tt pyimcom} (Section~\ref{ss:coadd}).
\end{itemize}
Although the simulation updated the exposure time to the 107 sec recommended by the HLWAS Survey Definition Committee, the reliance on OpenUniverse2024 means that we could not update the tiling pattern. However, the changes are relatively minor, so this simulation is appropriate for testing data processing tools.

A graphical layout of the workflow is in Figure~\ref{fig:workflow}. Here we describe the details and configuration of each of these steps.

\subsection{Calibration reference files}
\label{ss:cal}

The calibration reference files are required both to simulate raw data and to carry out the data reduction steps. In the 5 deg$^2$ simulation, the same reference files were used for each; this is clearly idealized, but enables us to study errors in the reduction pipeline separately from the accuracy of the calibration files. See \citet{2020JATIS...6d6001M} for a discussion of the detector-related effects.

Input calibration files were constructed using {\tt solid-waffle} \citep{2020PASP..132a4501H, 2020PASP..132a4502C, 2020PASP..132g4504F}, commit {\tt 6b19bcc}, based on the April 2023 Focal Plane Test. The inputs were provided by the Detector Characterization Laboratory. 
The resulting calibration files and algorithms are described in detail at the PIT GitHub page.\footnote{\url{https://github.com/Roman-HLIS-Cosmology-PIT/romanimpreprocess/tree/main/runs/summer2025run}} We note that for the HLIS PIT processing of flight data, we plan to use a combination of calibration reference data obtained from {\tt solid-waffle} and from the SOC Reference File Pipeline. 

\subsection{Level 1 simulation}
\label{ss:l1}

\begin{table*}
\caption{\label{tab:effects}Non-ideal physical effects and their treatment in the simulation. Note that the calibration files are taken as ``truth,'' in the sense that the same files used to generate the simulations are used for the simulated data reductions (so {\em errors} in the calibration files are not simulated).}
\begin{tabular}{lcl}
\hline
\multicolumn3c{\bfseries Effects included in OpenUniverse 2024} \\[-2pt]
Pupil variation & & 1 pupil image per SCA \\[-2pt]
Geometric distortion & & Roman Project Cycle 9 model \\[-2pt]
Aberrations & & Roman Project Cycle 9 model (4 basis function variation across each SCA) \\[-2pt]
Charge diffusion & ~~~ & Single sech function based on lab data \citep{Macbeth2026} \\
\hline
\multicolumn3c{\bfseries Effects included in pre-processing to get to Level 1} \\[-2pt]
Cosmic rays & & Linear tracks ({\tt romanisim}) at rate of 5.5/cm$^2$/s \\[-2pt]
Bias and dark current & & Per-pixel from lab tests \\[-2pt]
Reset noise & & Per-pixel noise from lab tests \\[-2pt]
Sky background & & Zodiacal + thermal model ({\sc romanisim}) \\[-2pt]
Flat field & & P-flat from lab tests (no L-flat yet) \\[-2pt]
Inter-pixel capacitance & & $(\alpha_{\rm H}, \alpha_{\rm V}, \alpha_{\rm D})$ in $128\times 128$ superpixels (from flat correlations) \\[-2pt]
Gain & & $g$ in $128\times 128$ superpixels (from flat variance) \\[-2pt]
Classical non-linearity & & Per-pixel polynomial \\[-2pt]
Saturation & & Saturation table (limits of polynomial) \\[-2pt]
Uncorrelated read noise & & White noise per pixel \\[-2pt]
Correlated read noise & & $1/f$ bands per channel and common-mode (incl. reference output) \\[-2pt]
Up-the-ramp sampling & & Multi-accumulation table \\[-2pt]
Level 1 data model & & Conforms to {\tt roman\_datamodels} \\
\hline
\multicolumn3c{\bfseries Effects not yet included as of the 5 deg$^2$ run} \\[-2pt]
Field-dependent bandpass \\[-2pt]
Ice deposition \\[-2pt]
Optical ghosts \\[-2pt]
Vertical trailing pixel effect \\[-2pt]
Brighter-fatter effect \\[-2pt]
Count rate dependent nonlinearity \\[-2pt]
Persistence \\
\hline
\end{tabular}
\end{table*}

The Level 1 simulations were built with {\tt romanimpreprocess}, wrapping the SOC tool {\tt romanisim}. We used {\tt roman\_datamodels} v0.28.1, {\tt romanisim} v0.11.2, and {\tt romanimpreprocess} v0.1. The effects included are as described in Table~\ref{tab:effects}.

\begin{figure*}
\includegraphics[width=\textwidth]{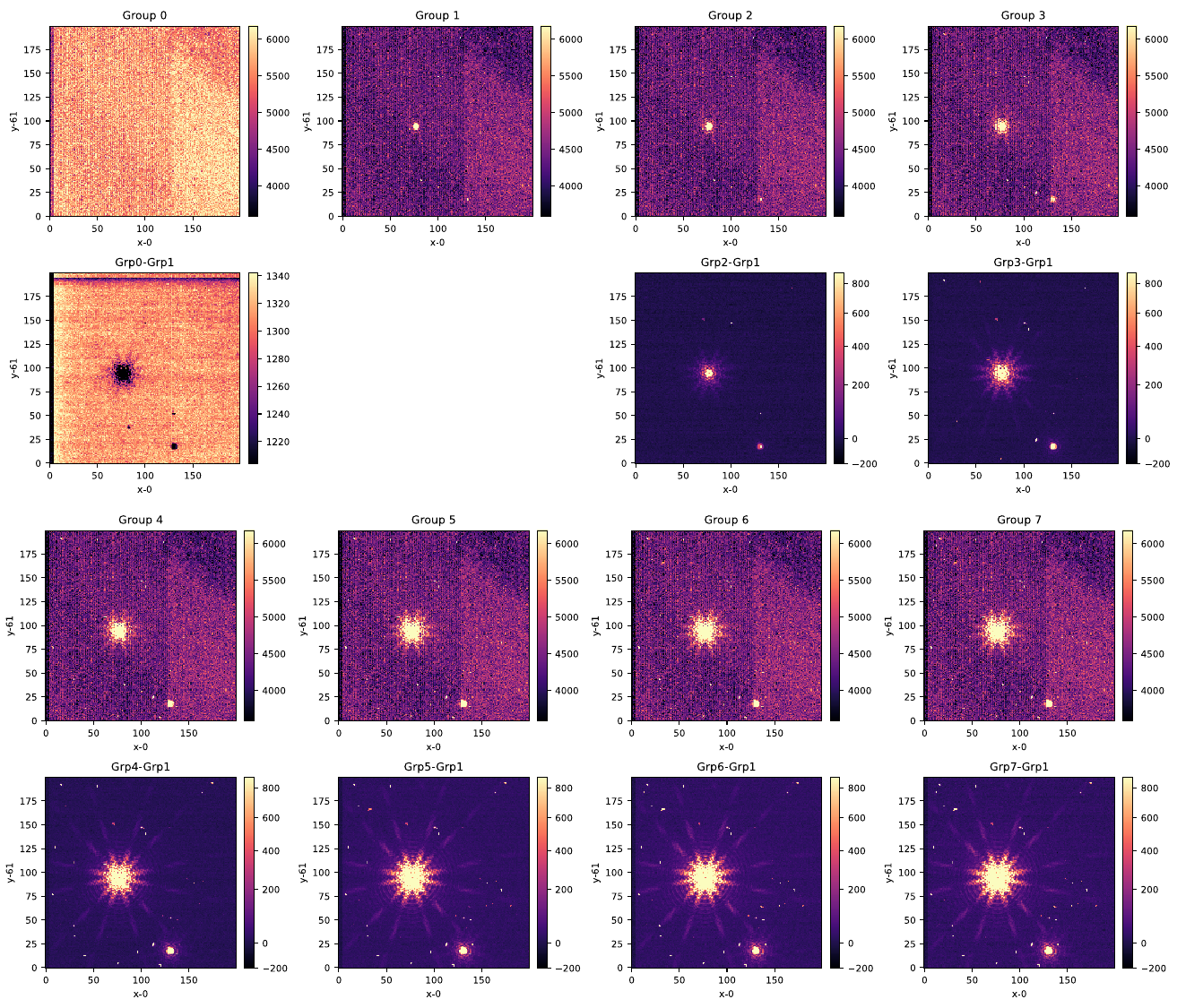}
\caption{\label{fig:L1}A $200\times 200$ pixel cutout of a simulated exposure (observation ID 1429, SCA 14, filter F184, region={\tt[61:261,0:200]}). There are 8 resultants (Groups 0-7) obtained over the course of a 107 sec exposure: signal from astronomical sources accumulates because the detector is not reset at every read. The figure shows both ``absolute'' resultants (1st and 3rd rows) and differences from resultant \#1 (2nd and 4th rows). The horizontal band near the top of {\tt Grp0-Grp1} (at $y=255$ or $y-61=194$) is a transient after reading the guide window. Two bright stars are easily visible. Note the steady accumulation of cosmic rays during the exposure.}
\end{figure*}

An example Level 1 file is shown in Fig.~\ref{fig:L1}.

\subsection{Exposure-level processing (Level 2)}
\label{ss:l2}

\begin{figure*}
\includegraphics[width=\textwidth]{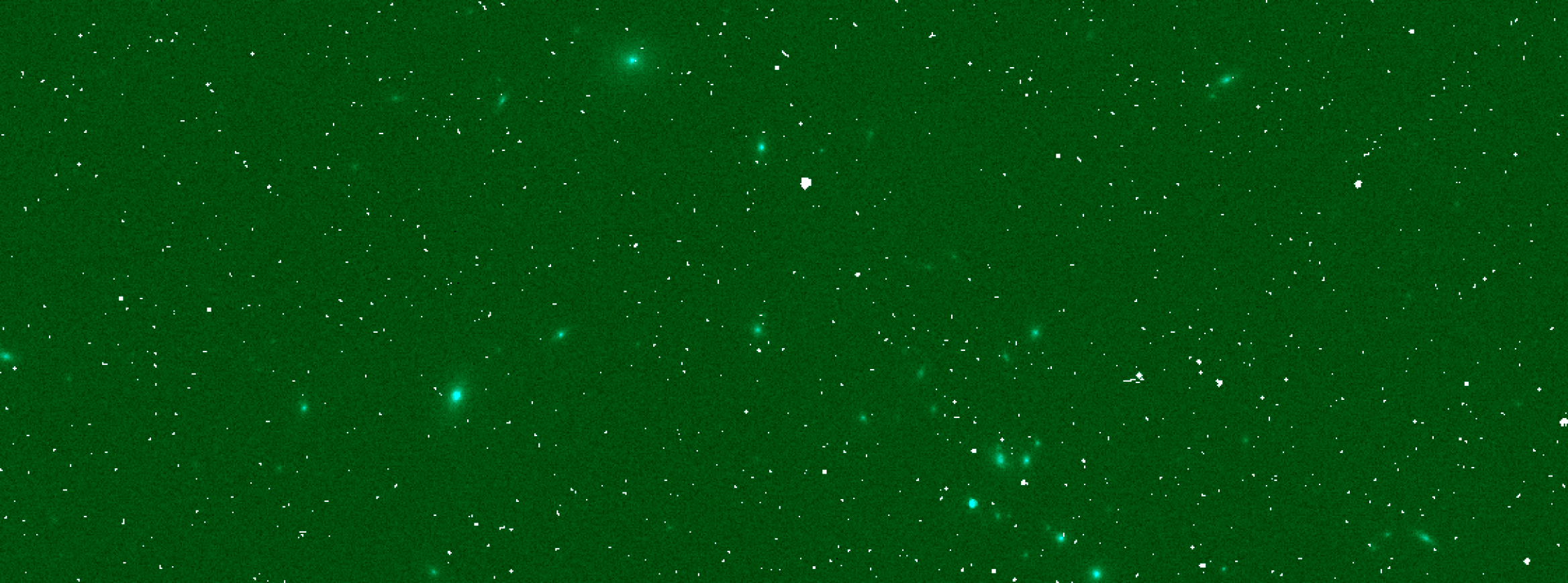}
\caption{\label{fig:L2example}A $1121\times 417$ pixel region near the center of simulated OBSID=14658, SCA=17 (F184 band). The cyan scale is a square root stretch from $-0.3$ to $3.0$ DN/s. Pixels with a data quality flag set are displayed in white.}
\end{figure*}

We next run the exposure-level processing, also using {\tt romanimpreprocess} v0.1. This calls some functions in {\tt stcal} v1.15.2. An example of a (part of) a Level 2 image is shown in Fig.~\ref{fig:L2example}.

Also at the Level 1$\rightarrow$2 stage, we generate noise fields of two types: ``background only'' noise fields (including read noise and its correlations, dark current, thermal, and sky background) and ``de-biasing fields'' (which also contain astronomical Poisson noise). The de-biasing fields have variance based on the measured flux, but their skewness and kurtosis is transformed from the Poisson distribution so that the fields can be used to de-bias Poisson noise (Gabe et al., in prep.).

These noise fields include the increase in variance relative to pure Poisson noise when weighting the various reads within a ramp (not just the first and last) is included. Furthermore, there are no changes in weights of the individual resultants (except when a pixel is pushed over the saturation boundary by a noise fluctuation). Level 2 noise fields are stored in an ancillary ASDF file.

\subsection{Multi-exposure reprocessing (Level 2.1)}
\label{ss:l2.1}

This part of the pipeline, run by {\tt roman\_hlis\_l2\_driver}, carries out steps that require access to multiple images:
\begin{list}{$\bullet$}{}
\item {\bfseries{\slshape Destriping.}} The images in each mosaic are de-striped, using the overlap of all the images in the mosaic to solve for a stripe parameter for each row of each SCA image via the conjugate gradient method \citep{Laliotis2026}. De-striping is also applied to the noise layers so that they are a faithful representation of noise correlations after all processing.
\item {\bfseries{\slshape Outlier flagging.}} For each image A, we generate the ${\rm A}-{\rm B}_i$ difference images (for available images ${\rm B}_i$). Outliers above a certain significance are masked.\footnote{The detailed algorithm is described in
\url{https://github.com/Roman-HLIS-Cosmology-PIT/roman-hlis-l2-driver/blob/main/docs/outlier.rst}.}
\end{list}

\subsection{Coaddition (Level 3)}
\label{ss:coadd}

Image coaddition was carried out using {\tt pyimcom} v1.1.0 \citep{Cao2025}, which implements the {\sc Imcom} image combination algorithm \citep{Rowe2011, Hirata2024, Yamamoto2024}. This is a linear method in which the input pixels $I_i$ (treated as a vector, flattening and concatenating the input images) are mapped into output pixels $H_\alpha$ ($\alpha$ denoting an output pixel) via:
\begin{equation}
    H_\alpha = \sum_i T_{\alpha i}I_i,
\end{equation}
where ${\bf T}$ is the coaddition matrix. {\tt pyimcom} optimizes the coaddition matrix so that the output image has a desired PSF, even in the presence of undersampling, varying input PSF, and missing pixels (which are excised from the input pixel vector). {\tt pyimcom} also reports a ``fidelity'' diagnostic indicating how close to the target PSF the algorithm was able to get.

Since the construction of ${\bf T}$ is the most time-consuming step of the pipeline, {\tt pyimcom} is capable of using the same coaddition matrix on multiple input images or ``layers.'' In addition to the Science Layer (index 0), we include grids of simulated objects and noise realizations.

\begin{figure*}
\includegraphics[width=\textwidth]{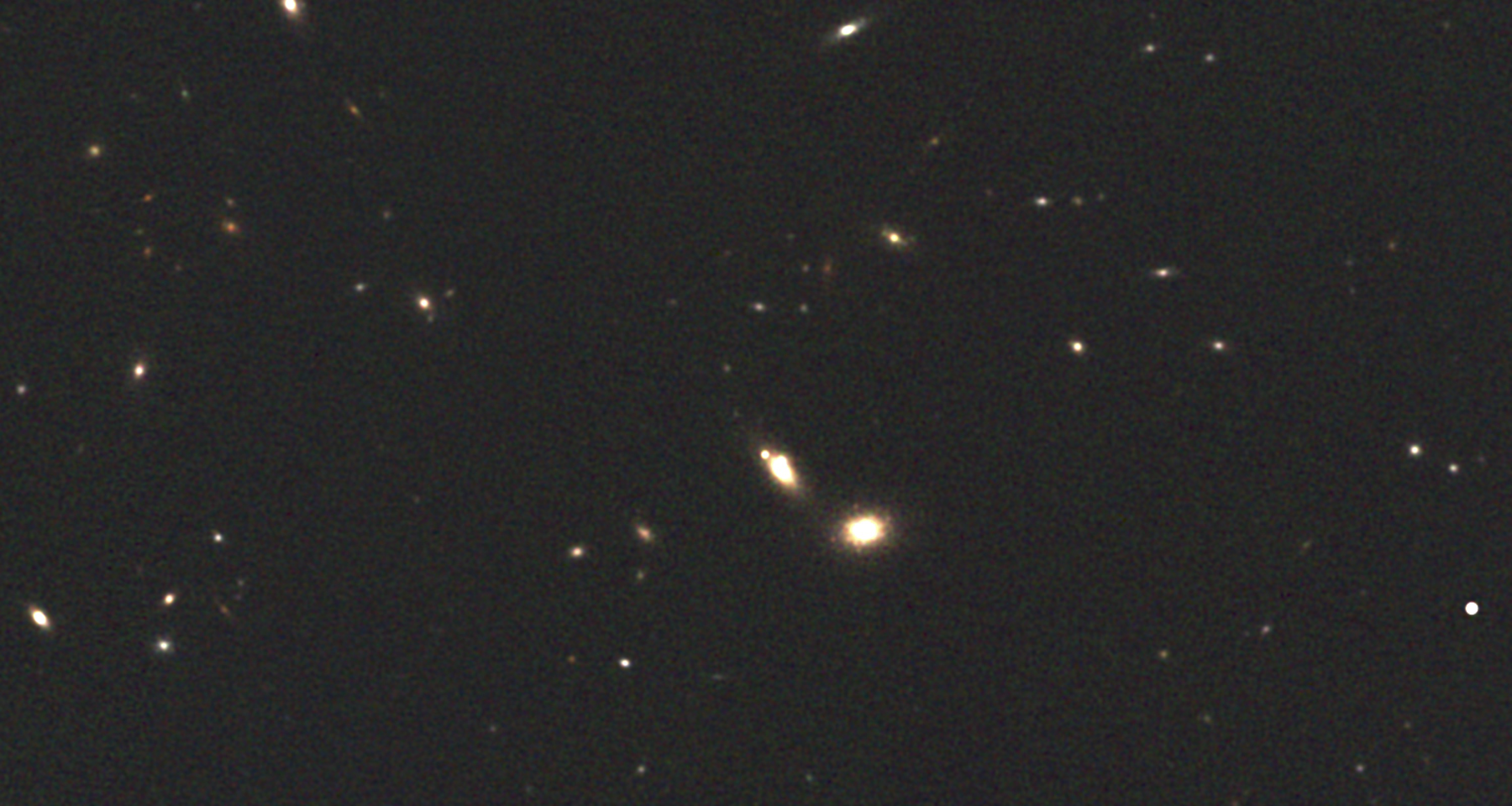}
\caption{\label{fig:2308}An example simulated {\tt pyimcom} coadd, from Mosaic 1 Block {\tt 23\_08}. The image is 1.23 arcmin wide, and is a composite of the Y (blue), J (green), and H (red).}
\end{figure*}

{\tt pyimcom} also outputs a diagnostic report for each mosaic, including a thumbnail image as well as scatter plots, maps, and other diagnostics from the simulated star and noise layers.

\section{Output files from the 5 square degree simulation}
\label{app:outputs}

Because of their large volume, we have not yet put these simulation products in a public archive, but we will make them available to interested users on reasonable request.  Inquiries should be directed to Chris Hirata.

\begin{figure*}
\centering{\bfseries The 4 mosaics}
\includegraphics[trim={0cm 8cm 0cm 7.75cm}, clip=true, width=\textwidth]{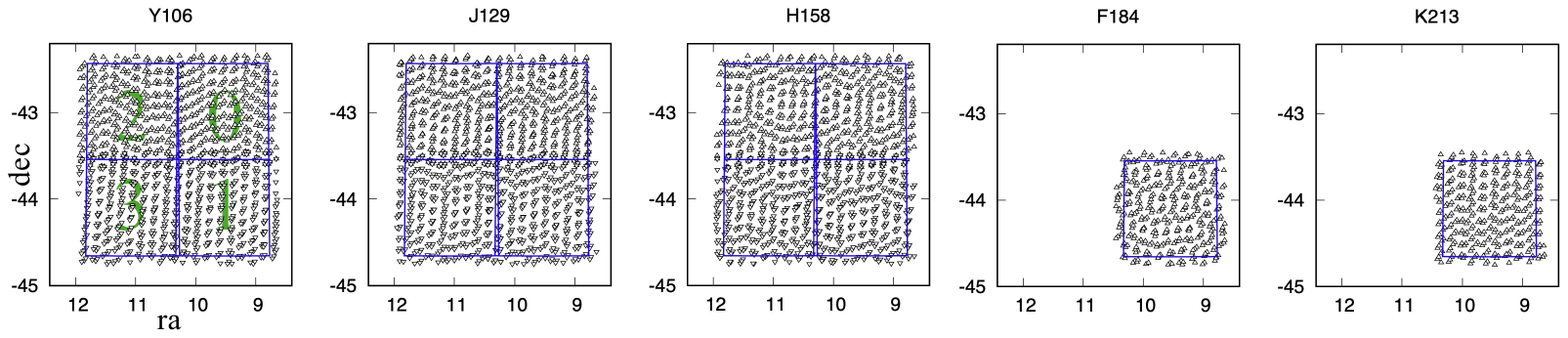}\\
\caption{\label{fig:structure}The PIT data release products will tile the survey footprint with ``mosaics'' (the unit of data processing). The 4 mosaics that comprise the 5 deg$^2$ run are shown here, labeled with green numbers. In the two reddest filters, only Mosaic 1 was simulated. Markers in the upper plot indicate the centers of each chip for the input observations. A mosaic is split into a $40\times 40$ grid of ``blocks,'' each block being stored in a separate file.}
\label{fig:file_structure}
\end{figure*}

The simulation is organized into 4 mosaics (each sharing a common sky projection center), and within each mosaic there is a grid of ``blocks'' (see Fig.~\ref{fig:structure}). There is one coadd file per output block. These are currently stored in compressed ({\tt.cpr.fits.gz}) format, which in Python $\ge3.12$ can be decompressed in memory and get a standard {\tt astropy.io.fits.HDUList} object via:
\begin{verbatim}
from pyimcom.compress import compressutils
fname = "im3x2-Y1_17_27.cpr.fits.gz"
with compressutils.ReadFile(fname) as f:
   x = f[0].data
   # anything you want here...
\end{verbatim}
In the future, these files will be stored in the new ASDF format for compatibility with Roman's archiving structure, but {\tt pyimcom} will continue to support the above interface so that the many existing tools requiring a {\tt astropy.io.fits.HDUList} will continue to run.

The file contents are shown in Table~\ref{tab:hdu}. The {\tt pyimcom} configuration is stored in the {\tt CONFIG} header and can be extracted from:
\begin{verbatim}
from pyimcom.compress.compressutils import\
    ReadFile, cfg_from_hdulist
with ReadFile(fout) as f:
    cfgdict = cfg_from_hdulist(f)
\end{verbatim}

\begin{table*}
\caption{\label{tab:hdu}The HDUs in a PyIMCOM output for this run. In the description, ``$n_{\rm exp}$'' is the number of exposures used to build the block. Calling HDUs by name is recommended as this will not change if different outputs are requested in a future run.}
\begin{tabular}{rclcccrcl}
\hline\hline
Index & & Name & & Type & & Dimension & & Format \\
\hline
0 & & {\tt PRIMARY} & & PrimaryHDU & & (2108, 2108, 28, 1) & & float32 \\[-2pt]
 & & \multicolumn7l{\slshape The block image (here: 28 layers, starting with the science layer and then including noise fields,} \\[-2pt]
 & & \multicolumn7l{\slshape injected objects, etc.).} \\
\hline
1 & & {\tt CONFIG} & & TableHDU & & * row $\times$ 1 col  & &  string (512 char) \\[-2pt]
 & & \multicolumn7l{\slshape The configuration used to generate the file.} \\
\hline
2 & & {\tt INDATA} & & BinTableHDU & & $n_{\rm exp}$ row $\times$ 6 col & & \\[-2pt]
 & & \multicolumn5l{\tt~~~~obsid} & & int32 \\[-2pt]
 & & \multicolumn5l{\tt~~~~sca} & & int16 \\[-2pt]
 & & \multicolumn5l{{\tt~~~~ra}, {\tt dec}, {\tt pa}~[degrees]} & & float64 \\[-2pt]
 & & \multicolumn5l{\tt~~~~valid} & & Boolean \\[-2pt]
 & & \multicolumn7l{\slshape Table of input observations used for this coadd.} \\
\hline
3 & & {\tt INWEIGHT} & & ImageHDU & & (62, 62, $n_{\rm exp}$, 1) & & float32 \\[-2pt]
 & & \multicolumn7l{\slshape Weights of the input maps (at postage stamp resolution).} \\
\hline
4 & & {\tt INWTFLAT} & & ImageHDU & & ($62n_{\rm exp}$, 62) & & float32 \\[-2pt]
& & \multicolumn7l{\slshape Alternate version of INWEIGHT but as a 2D image for display.} \\
\hline
5 & & {\tt FIDELITY} & & ImageHDU & & (2108, 2108, 1) & & int16 (rescales to uint16) \\[-2pt]
& & \multicolumn7l{\slshape The negative-log sum-squared difference between the true and target PSF, rescaled as given by} \\[-2pt]
& & \multicolumn7l{\slshape the UNIT keyword.} \\
\hline
6 & & {\tt SIGMA} & & ImageHDU & & (2108, 2108, 1) & & int16 \\[-2pt]
& & \multicolumn7l{\slshape The log noise relative to the input images by the UNIT keyword.} \\
\hline
7 & & {\tt INWTSUM} & & ImageHDU & & (2108, 2108, 1) & & int16 \\[-2pt]
& & \multicolumn7l{\slshape The sum of weights assigned to input images, rescaled as given by the UNIT keyword.} \\
\hline
8 & & {\tt EFFCOVER} & & ImageHDU & & (2108, 2108, 1) & & int16 (rescales to uint16) \\[-2pt]
& & \multicolumn7l{\slshape The log coverage map, rescaled as given by the UNIT keyword.} \\
\hline
9 & & {\tt OLDCFG} & & TableHDU & & * row $\times$ 1 col & & string (512 char) \\[-2pt]
& & \multicolumn7l{\slshape Configuration(s) used for previous iterations in PyIMCOM (applicable if iterative removal of} \\[-2pt]
& & \multicolumn7l{\slshape PSF wings is enabled, as is the case here).} \\
\hline
10 & & {\tt CPRESS} & & TableHDU & & * row $\times$ 1 col & & string (512 char) \\[-2pt]
& & \multicolumn7l{\slshape Compression information (if this was a previously compressed file).} \\
\hline\hline
\end{tabular}
\end{table*}

\subsection{Image layers}

There are 28 image layers, as described in Table~\ref{tab:layers}. Layer number {\tt layer\_index} can be accessed from the {\tt HDUList} via {\tt f[0].data[0, layer\_index, :, :]}. The choice of layers will evolve in the future; please check the release notes (or the CONFIG HDU) for future versions.
One can add these layers in different combinations, as desired. For example, to get a science image with a grid of artificial stars added in, one may compute
\begin{verbatim}
f[0].data[0, 0,:,:]+a*f[0].data[0, 2,:,:]
\end{verbatim}
where {\tt a} is the brightness of the stars (see discussion below for normalization).

\begin{table*}
\caption{\label{tab:layers}The image layers used for this {\sc PyImcom} run.}
\begin{tabular}{crl}
\multicolumn3c{\bfseries Astronomical scenes} \\
\hline
Simulated science & 0~ & {\tt SCI} \\
\hline
No noise \& detector effects &       1~ & {\tt truth,0.004906087669824225} \\
\hline
\multicolumn3c{\bfseries Grids of stars} \\
\hline
Noiseless &   2~ & {\tt gsstar14} \\
\hline
With background + self-Poisson noise & 3~ & {\tt nstar14,2e5,86,3} \\
\hline
\multicolumn3c{\bfseries Grids of galaxies} \\
\hline
 & 4~ & {\tt gsext14,seed=100} \\[-2pt]
Exponential profile, & 5~ & {\tt gsext14,seed=100,shear=0.02:0} \\[-2pt]
varying shapes \& sizes   &  6~ & {\tt gsext14,seed=100,shear=0:0.02} \\[-2pt]
(noshear + 4 shears)      & 7~ & {\tt gsext14,seed=100,shear=-0.02:0} \\[-2pt]
      & 8~ & {\tt gsext14,seed=100,shear=0:-0.02} \\
\hline
      & 9~ & {\tt gsext14,seed=100,shape=0:0} \\[-2pt]
Exponential profile,  & 10~ & {\tt gsext14,seed=100,shape=0:0,shear=0.02:0} \\[-2pt]
varying sizes, round  & 11~ & {\tt gsext14,seed=100,shape=0:0,shear=0:0.02} \\[-2pt]
 (noshear + 4 shears)     & 12~ & {\tt gsext14,seed=100,shape=0:0,shear=-0.02:0} \\[-2pt]
      & 13~ & {\tt gsext14,seed=100,shape=0:0,shear=0:-0.02} \\
\hline
     &  14~ & {\tt gsext14,seed=100,hlr=0.2,shape=0:0} \\[-2pt]
Exponential profile,  &  15~ & {\tt gsext14,seed=100,hlr=0.2,shape=0:0,shear=0.02:0} \\[-2pt]
round, same size  &  16~ & {\tt gsext14,seed=100,hlr=0.2,shape=0:0,shear=0:0.02} \\[-2pt]
 (noshear + 4 shears)  &  17~ & {\tt gsext14,seed=100,hlr=0.2,shape=0:0,shear=-0.02:0} \\[-2pt]
     &  18~ & {\tt gsext14,seed=100,hlr=0.2,shape=0:0,shear=0:-0.02} \\
\hline
\multicolumn3c{\bfseries Noise fields} \\
\hline
Uncorrelated unit Gaussians  & 19~ & {\tt whitenoise10} \\
       \hline
      & 20~ & {\tt noise,Rz4PbrS2C1} \\[-2pt]
Simulated noise  & 21~ & {\tt noise,Rz4PbrS2C2} \\[-2pt]
(instrumental + sky only)  & 22~ & {\tt noise,Rz4PbrS2C3} \\[-2pt]
      & 23~ & {\tt noise,Rz4PbrS2C4} \\
       \hline
Debiasing noise fields  & 24~ & {\tt noise,Rz4OS2C5} \\[-2pt]
(includes instrumental + sky + object Poisson & 25~ & {\tt noise,Rz4OS2C6} \\[-2pt]
in SCI layer; same variance, & 26~ & {\tt noise,Rz4OS2C7} \\[-2pt]
skewness \& kurtosis are modified for debiasing) & ~~~~27~ & {\tt noise,Rz4OS2C8} \\
\hline
\end{tabular}
\end{table*}

\ppar{Astronomical scenes}
The science layer is the intensity of the sky in units of flattened, linearized digital numbers per second (DN$_{\rm lin,flat}$/s), and smoothed to a constant target PSF, which is a Gaussian with FWHM = 0.240 arcsec (Y106, J129, H158, F184) or 0.270 arcsec (K213).

The PIT coadds will be released in instrumental units, since we anticipate that the absolute zero point in SI units will continue to be updated with the latest calibration information even after {\sc PyIMCOM} has been run.
The relation between the intensity in the science layer $I_{\rm SCI}$ (units: DN$_{\rm lin,flat}$/s) and specific intensity $I_\nu$ (units: W/m$^2$/sr/Hz) is
\begin{equation}
I_{\rm SCI} = \frac{s_{\rm in}^2}{h_{\rm P} g_{\rm ref}} \int_0^\infty A_{\rm eff}(\nu) I_\nu\,\frac{d\nu}{\nu},
\end{equation}
where $A_{\rm eff}(\nu)$ is the effective area curve (for a pixel with a flat field value of 1.0); $s_{\rm in} = 0.11\,{\rm arcsec} = 5.3329\times 10^{-7}\,{\rm rad}$ is the reference native pixel size; $h_{\rm P} = 6.62607015\times 10^{-34}\,{\rm J/Hz}$ is Planck's constant; and $g_{\rm ref} = 1.458\, {\rm e/DN}$ is the reference gain. These conversions are shown in Table~\ref{tab:conversions}.

\begin{table}
\caption{\label{tab:conversions}Unit conversions for the science layer.  A surface brightness $S$ produces one DN$_{\rm lin,flat}$ data number per second. }
\begin{tabular}{cccc}
\hline\hline
Filter &  \multicolumn3c{1 DN$_{\rm lin,flat}$/s in the following units} \\
\hline
&  MJy/sr & $\text{\textmu Jy}$/arcsec$^2$ & mag$_{\rm AB}$/arcsec$^2$ \\
Symbol &  $S_{\rm a}$ & $S_{\rm b}$ & $S_{\rm c}$ \\
\hline
Y106 & 0.4849 & 11.396 & 21.258  \\
J129 & 0.4777 & 11.228 & 21.274  \\
H158 & 0.4628 & 10.878 & 21.309  \\
F184 & 0.7018 & 16.496 & 20.857  \\
K213 & 0.7299 & 17.155 & 20.814  \\
\hline\hline
\end{tabular}
\end{table}

The ``SCI'' layer ({\tt layer\_index = 0}) is processed through the full instrument simulation; the ``truth'' layer ({\tt layer\_index = 1}) has no noise or instrumental artifacts, and is fed directly from the OpenUniverse 2024 simulation to PyIMCOM.

Both images are sky subtracted (though we have noticed some oversubtraction of the sky around bright objects and are working on a fix).

\ppar{Grids of stars}
There are two layers of grids of stars. These are both on HEALPix resolution order 14. We include one layer of noiseless stars ({\tt layer\_index = 2}), drawn with a flat SED (in Jy), and with a flux producing a total of 1 in a flattened input image. That is, to inject a noiseless star of magnitude {\tt magAB} into a science image, one computes
\begin{equation}
[{\tt layer~0}] +
\frac{10^{-0.4(m_{\rm AB} - S_{\rm c})}}{0.11^2}[{\tt layer~2}],
\end{equation}
where the conversion $S_{\rm c}$ is from Table~\ref{tab:conversions} and 0.11 is a reference pixel scale in arcsec.

There is also a layer of stars including self-Poisson noise. This layer is in electrons, with an equivalent background of 86.0 e/pix/exposure and total brightness of $2.0\times 10^5$ e/exposure. Its primary purpose was to see what a PSF star might look like after propagating through the pipeline.

\ppar{Grids of galaxies}
There are $3\times 5=15$ galaxy grid layers:
\begin{list}{$\bullet$}{}
\item Layer 4 contains exponential profile galaxies with random shapes and sizes. Each object has a shape $(g_1,g_2)$ drawn randomly within the disc of radius 0.5 centered on the origin, and a half-light radius generated uniformly in log-space between 0.125 and 0.5 arcsec. (Here radius is defined in an area-conserving sense, i.e., $r=\sqrt{ab}$ where $a$ and $b$ are the semi-major axes.)
\item Layers 5--8 are similar to layer 4, but with a 2\% shear applied (in the East-West, NE-SW, North-South, and NW-SE directions respectively).
\item Layers 9--13 are similar to layers 4--8, except with the intrinsic shape turned off ($g_1=g_2=0$).
\item Layers 14--18 are similar to layers 9--13, except with the size variance also turned off (so objects are identical, with 0.2 arcsec half-light radii).
\end{list}

\ppar{Noise fields}
There are 9 noise fields:
\begin{list}{$\bullet$}{}
\item One field where the input image is an uncorrelated unit Gaussian ({\tt layer\_index = 19}). This is mostly used as a diagnostic for PyIMCOM to understand noise correlations introduced by the image combination process.
\item 4 noise fields including instrument read noise (uncorrelated and $1/f$ components) and sky Poisson noise (but no source Poisson noise). These fields are propagated through {\tt imdestripe} and PyIMCOM. They have the same units as the science layer. They are useful for (i) simulated photometric errors for background-limited objects; and (ii) as noise realizations for Metadetection \citep{Sheldon2020}.
\item 4 noise fields including the source Poisson noise from the science layer, with higher-order moments used for noise bias mitigation.
They have the same units as the science layer.
\end{list}

\begin{figure*}
\includegraphics[clip,trim=8cm 0 8cm 0,angle=-90,width=\textwidth]{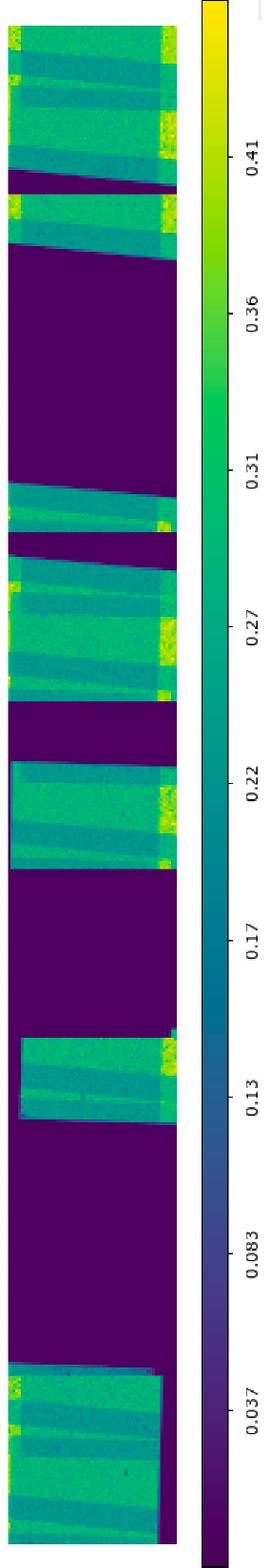}
\caption{\label{fig:inwtflat}The {\tt INWTFLAT} image from {\tt im3x2-Y1\_17\_27.cpr.fits.gz}, as displayed in {\sc ds9}. This consists of 9 tiled $62\times 62$ panels, showing the contribution from obsid/sca (7130, 1) (first row in the {\tt INDATA} HDU) on the left through (16233, 5) (last row) on the right.}
\end{figure*}

\subsection{Input data}

The table of input observations is provided in the {\tt INDATA} Table HDU. There is one row for each input observation; these contain the {\tt obsid} and {\tt sca}, which map {\sc PyImcom}'s internal representation for that block to the global list of observations. (For flight data, we will also provide a mapping from the integer {\tt obsid} used in PIT processing to the SOC file name, which is organized by program.)

The relative contribution from each input observation is in the {\tt INWEIGHT} HDU (if you want this as a cube). To save space, these are stored at ``postage stamp'' resolution (in this case: 1 pixel every $1\frac23$ arcsec). So to get the mean contribution of each of the exposures to this block, one writes:
\begin{verbatim}
>>> np.mean(f["INWEIGHT"].data[0, :, :, :],
      axis=(1, 2))

    array([0.23644762, 0.00990652, 0.11928247,
      0.0004898 , 0.16353652, 0.21831648,
      0.06312312, 0.09395601, 0.2473336 ],
      dtype=float32)
\end{verbatim}
In this case, there are 9 input observations. The numbers add up to slightly more than 1 because of how {\sc PyIMCOM} handles the normalization of the PSF. For ease of 2D display, this information is also included in the {\tt INWTFLAT} HDU (Fig.~\ref{fig:inwtflat}).

\subsection{Output diagnostic maps}

There are additional HDUs with diagnostics at the full output pixel resolution. These are:
\begin{list}{$\bullet$}{}
\item {\tt FIDELITY}: The fractional leakage, which describes how different the as-realized coadded PSF is from the target Gaussian ($U_\alpha/C$ in the notation of \citealt{Cao2025}).
\item {\tt SIGMA}: The noise amplification factor $\Sigma_\alpha = \sum_i T_{\alpha i}^2$; this is smaller when more input exposures are used, or if the target PSF is larger (so that more input pixels are averaged down to produce the output).
\item {\tt INWTSUM}: The sum of weights assigned to the input images, $\sum_i T_{\alpha i}$ (normally close to 1).
\item {\tt EFFCOVER}: The effective number of exposures contributing to that pixel (\cite{Cao2025}, Eq.~10).
\end{list}
Each one is stored on a logarithmic scale, as given by the {\tt UNIT} keyword in the corresponding HDU. One can extract the full data as an array via:
\begin{verbatim}
from pyimcom.compress.compressutils\
      import ReadFile
from pyimcom.diagnostics.outimage_utils\
      import helper
f = ReadFile("im3x2-Y1_17_27.cpr.fits.gz")
fhdu = f["EFFCOVER"]
10 ** (fhdu.data * helper.HDU_to_bels(fhdu))

    array([[[3.98988153, ..., 2.98126101],
            ...,
            [3.99834256, ..., 2.99598752]]])
\end{verbatim}
We anticipate that these maps will be used mostly in an empirical sense, to select pixels that pass quality cuts for each user's science case; for example, more demanding users may apply tighter cuts on the fidelity.

\subsection{Truth catalogs}
\label{ss:truth}

\begin{table*}
\caption{\label{tab:truth}Columns in the {\tt *\_TruthCat.fits} files, {\tt TRUTH14} extension HDU. Shape information $(g_1,g_2)$ is post-shearing.}
\begin{tabular}{lclcl}
\hline\hline
Name & & Type & & Description\\
\hline
\multicolumn5c{HEALPix grid information} \\
\hline
{\tt Block} & & string (5 char) & & Block name, format: {\tt"**\_**"} \\[-2pt]
{\tt Layer} & & string (160 char) & & Name of last layer called at this resolution \\[-2pt]
{\tt Res\_hpix} & & int64 & & HEALPix resolution \\[-2pt]
{\tt ra\_hpix}, {\tt dec\_hpix} & & float64 & & Object celestial coordinates (deg) \\[-2pt]
{\tt pa\_hpix} & & float64 & & Position angle (deg); 0 for +Y=North, 90 for +Y=East \\[-2pt]
{\tt ipix} & & int64 & & HEALPix index (ring numbering) \\[-2pt]
{\tt ibx}, {\tt iby} & & int16 & & Block x and y indices \\[-2pt]
{\tt x}, {\tt y} & & float64 & & x- and y-coordinates in block \\[-2pt]
{\tt xi}, {\tt yi} & & int32 & & x- and y-coordinates of nearest output pixel \\[-2pt]
{\tt dx}, {\tt dy} & & float64 & & fractional pixel offset ({\tt dx=x-xi}; range $-0.5...+0.5$) \\
\hline
\multicolumn5c{Object catalog information} \\
\hline
{\tt sersic\_r\_L18} & & float64 & & half light radius in arcsec, layer 18 \\[-2pt]
{\tt g1\_L18}, {\tt g2\_L18} & & float64 & & $g_1$ and $g_2$ shapes, layer 18 \\[-2pt]
\multicolumn5c{...} \\[-2pt]
{\tt sersic\_r\_L4} & & float64 & & half light radius in arcsec, layer 4 \\[-2pt]
{\tt g1\_L4}, {\tt g2\_L4} & & float64 & & $g_1$ and $g_2$ shapes, layer 4 \\
\hline\hline
\end{tabular}
\end{table*}

Each mosaic has a {\tt *\_TruthCat.fits} file with ``truth'' for the grids of simulated objects. Multiple sets of objects on the same grid (but different layers) are in the same row of the table for ease of matching. The columns in this table are described in Table~\ref{tab:truth}.

\bibliography{hlis}{}
\bibliographystyle{aasjournalv7}



\end{document}